%% file: main.tex
\documentclass[conference]{IEEEtran}
\IEEEoverridecommandlockouts

\usepackage{amsmath,amssymb,amsfonts}
\usepackage{mathtools}
\usepackage{graphicx}
\usepackage{textcomp}
\usepackage{xcolor}
\usepackage{subfig}
\usepackage{bm}
\usepackage{pifont}
\usepackage{booktabs}
\usepackage{pifont}
\usepackage{multirow}
\allowdisplaybreaks[4]

\usepackage{comment}
\usepackage{algpseudocode}
\usepackage{xcolor}
\usepackage{multirow}
\usepackage{times}
\usepackage{epsfig}
\usepackage{amsthm}
\usepackage{siunitx}
\usepackage{graphics} 
\usepackage{graphicx}
\usepackage{float}
\usepackage{booktabs}
\usepackage{algorithm}
\usepackage{cite}
\usepackage{tabularx}
\usepackage[font=small]{caption}
\usepackage{cellspace}
\usepackage{makecell}
\usepackage{subcaption}

\usepackage{enumitem}
\setlist[itemize]{align=parleft,left=0pt}

\usepackage{tikz-cd}

\newcommand{\fulldisplay}{\displayindent=0pt \displaywidth=\columnwidth}

\definecolor{lightviolet}{rgb}{0.722, 0.549, 0.867}
\definecolor{lightred}{rgb}{1.0, 0.388, 0.388}
\usepackage[pagebackref=false,breaklinks=true,colorlinks=true,bookmarks=false,linkcolor=lightred,citecolor=cyan,urlcolor=lightviolet]{hyperref}

\theoremstyle{definition}
\newtheorem{definition}{Definition}[section]
\newtheorem{example}[definition]{Example}
 
\theoremstyle{plain}
\newtheorem{theorem}[definition]{Theorem}
\newtheorem{proposition}[definition]{Proposition}
\newtheorem{lemma}[definition]{Lemma}
\newtheorem{corollary}[definition]{Corollary}

\newtheorem{remark}[definition]{Remark}

\title{\LARGE \bf
Relative States and Relative Systems Theory: \\
Compatibility, Equivariance, and Canonicity
}

\author{Mingle Zhao$^{1}$, Tianxiao Gao$^{1}$, Maani Ghaffari$^{2}$, and Hui Kong$^{1}$ \\ [3pt]
$^{1}$University of Macau, $^{2}$University of Michigan
}

\begin{document}


\maketitle



\begin{abstract}
Ubiquitous problems in control and robotics reduce to a common structure: systems whose relative configurations must be described, estimated, or regulated. Observer and controller errors, relative navigation, and inter-agent variables are all instances, yet they are typically introduced in ad-hoc, task-specific ways. This work proposes a unified and foundational framework of {\emph{relative states and relative systems theory}} on smooth manifolds, introducing critical notions, constructions, and theoretical results regarding the geometry, symmetry, and canonicity intrinsic to relative structures. The theory develops the compatibility structure induced by relative geometry, transports it by equivariance, and characterizes canonicity on homogeneous spaces by stabilizer compatibilities, whereby classical geometric errors are induced as special cases rather than postulated. As an instantiation, the theory is applied to relative navigation under Galilean symmetry: a canonical state representation yields non-inertial kinematics, kinematics systems, and inertial navigation systems as symmetry-intrinsic relative systems, with improved linearity and consistency over conventional formulations. The results highlight the intrinsic role of relative structure and symmetry as a unifying principle.
\end{abstract}


\section{Introduction}
\label{sec:intro}

Relative configurations and relative motions are pervasive structures in control, robotics, navigation, and multiple agents: whenever the quantity of interest is defined relative to another, rather than individually, the problem is intrinsically relative. Estimation or control errors, inertial navigation and kinematics relative to moving bodies \cite{savage2000strapdown, groves2013principles, brossard2021associating, zhao2024FMCW-LIO, he2024legged, tao2026equivariant}, rendezvous and docking among robots \cite{aghili2016robust, shalaby2024multi, serrano2025equivariant}, motion capture using wearable devices \cite{yi2024physical}, multi-robot coordination and articulated manipulation all take relative coordinates, relative transformations, and induced relative kinematics as fundamental modeling objects.

From a systems viewpoint, this perspective is broader still: in observer and controller design, the error variable compares true state to estimate, actual configuration to desired one, or one trajectory to another. An error state is thus a special case of a relative state, and error kinematics is a special case of relative kinematics, so that error formulation, relative navigation, estimation, and control share a common structure.

This structure has become explicit in geometric observer and filter design. Symmetry-preserving observers and invariant errors yield constructive designs with trajectory-independent or autonomous error dynamics \cite{bonnabel2008symmetry, mahony2013observers, barrau2016invariant, mahony2020equivariant}; invariant extended Kalman filter (InEKF) obtains improved consistency and, for group-affine systems, exact log-linearity of invariant error with local stability \cite{barrau2016invariant}; equivariant systems theory and equivariant filter (EqF)/regulator (EqR) constructions generalize this viewpoint to homogeneous spaces, where state, input, and output organized compatibly with symmetry allow filtering/tracking directly on an intrinsic invariant error \cite{mahony2020equivariant, mahony2022observer, van2022equivariant, hampsey2023exploiting, hampsey2023tracking}.

Despite these advances, the relative structure is still chosen problem by problem; what a relative state and a corresponding relative system between two heterogeneous spaces are in general, and how symmetry organizes admissible comparisons, lack a unified theory. Motivated by this gap, this work initiates a unified and foundational framework of {\emph{relative states and relative systems theory}} (Section~\ref{sec:relative_states_systems_theory_part_i}). Its primitive is the relative state map with bipartite regularity; its fibers, the compatibility sets, partition the paired state spaces and encode the comparison. Equivariance transports this compatibility geometry; on homogeneous spaces, invariant extension of a base slice and existence of a canonical relative state map are characterized by stabilizer invariance and stabilizer compatibilities, respectively, with the map then unique and explicit. The natural invariant errors on Lie groups and the intrinsic EqF/EqR errors on homogeneous spaces are thereby induced as canonical relative state maps rather than postulated, and relative kinematics are induced by pushing paired kinematics through the map. The guiding principle is that symmetry defines states and systems.

The relative states and relative systems theory is instantiated in relative navigation under Galilean symmetry (Section~\ref{sec:relative_navigation}): the canonical state representation on matrix Lie groups induces non-inertial kinematics and inertial navigation as symmetry-intrinsic relative systems, with improved linearity, consistency, and integration accuracy over conventional formulations.


\section{Notations and Preliminaries}
\label{sec:notation}

In this work, scalars are denoted by light italic lowercase letters (e.g., $t$), vectors are denoted by bold italic lowercase letters (e.g., ${\bm{t}}$), and matrices are denoted by bold uppercase letters (e.g., ${\mathbf{T}}$ and ${\bm{\mathcal{T}}}$). Manifolds are represented with light calligraphic uppercase letters (e.g., ${\mathcal{M}}$ and ${{\mathcal{SG}}(3)}$), groups are represented with upright regular uppercase letters (e.g., ${\mathrm{G}}$ and ${{\mathrm{SG}}(3)}$), and corresponding Lie algebras are represented with light Fraktur lowercase letters (e.g., ${\mathfrak{g}}$ and ${{\mathfrak{sg}}(3)}$).

A smooth action ${\theta} : {\mathrm{G}} \times {\mathcal{M}} \to {\mathcal{M}}$ induces a smooth diffeomorphism ${{\theta}_{\mathrm{X}}} : {\mathcal{M}} \to {\mathcal{M}} , {{\theta}_{\mathrm{X}}} \coloneqq {\theta} ( {\mathrm{X}} , {\cdot} )$ and a smooth orbit map ${{\theta}_{\mathcal{X}}} : {\mathrm{G}} \to {\mathcal{M}} , {{\theta}_{\mathcal{X}}} \coloneqq {\theta} ( {\cdot} , {\mathcal{X}} )$. The {\emph{diagonal action}} induced by actions $( {\theta} , {\eta} )$ is ${\delta} : {\mathrm{G}} \times ( {\mathcal{M}} \times {\mathcal{N}} ) \to {\mathcal{M}} \times {\mathcal{N}}$, ${{\delta}_{\mathrm{X}}} \coloneqq {{\theta}_{\mathrm{X}}} \times {{\eta}_{\mathrm{X}}}$. ${\operatorname{Stab}_{\theta}} ( {\mathcal{X}} )$ is the stabilizer of ${\mathcal{X}} \in {\mathcal{M}}$ under ${\theta}$. $\ker {\theta} \coloneqq \{ {\mathrm{S}} \in {\mathrm{G}} \mid {\theta}_{\mathrm{S}} ( {\mathcal{X}} ) = {\mathcal{X}} , \text{for all } {\mathcal{X}} \in {\mathcal{M}} \} = \bigcap_{{\mathcal{X}} \in {\mathcal{M}}} {\operatorname{Stab}_{\theta}} ( {\mathcal{X}} )$ is the kernel of ${\theta}$, a closed normal subgroup of ${\mathrm{G}}$, written $\ker {\theta} \trianglelefteq {\mathrm{G}}$. If ${\theta}$ is transitive, the orbit map ${{\theta}_{\mathcal{X}}}$ is a surjective submersion inducing the equivariant diffeomorphism ${\mathrm{G}} / {\operatorname{Stab}_{\theta}} ( {\mathcal{X}} ) \simeq {\mathcal{M}}$ for a left action, or ${\operatorname{Stab}_{\theta}} ( {\mathcal{X}} ) \backslash {\mathrm{G}} \simeq {\mathcal{M}}$ for a right action; surjective submersions admit smooth local sections, and smoothness descends along them \cite{lee2012smooth}. When ${\mathcal{G}}$ denotes the ${\mathrm{G}}$-torsor under the chosen translation with base point ${\mathrm{I}}$, points of ${\mathcal{G}}$ are identified with group elements; products and inverses of points of ${\mathcal{G}}$ are understood under this identification. All actions appearing in a common construction are taken as all left or all right actions, termed {\emph{homolateral}}. ${\mathfrak{X}} ( {\mathcal{M}} )$ denotes the set of all smooth vector fields on ${\mathcal{M}}$. All manifolds in this work are nonempty, finite-dimensional, smooth, Hausdorff, and second countable, without boundary. The {\emph{wedge}} map ${( \cdot )}^{\wedge} : {{\mathbb{R}}^{n}} \rightarrow {\mathfrak{g}}$ and the {\emph{vee}} map ${( \cdot )}^{\vee} : {\mathfrak{g}} \rightarrow {{\mathbb{R}}^{n}}$ denote the linear maps between the $n$-dimensional Lie algebra ${\mathfrak{g}}$ and its corresponding vector space ${{\mathbb{R}}^{n}}$ \cite{murray2017mathematical_manipulation}.

Regarding reference frames, specific frames are indicated by light italic lowercase letters, which are typically expressed as subscripts in the lower right corner and a superscript in the upper left corner of 3D vectors (e.g., $^{c}{\bm{t}}_{a b}$), or as subscripts in the lower right corner of relative transformations (e.g., ${\mathbf{T}}_{a b}$). Specifically, $^{c}{\bm{t}}_{a b} \in {{\mathbb{R}}^{3}}$ represents a 3D physical vector ${\bm{t}}$ of frame $b$ with respect to frame $a$ and is expressed in frame $c$. ${\mathbf{T}}_{a b}$ represents the relative transformation of frame $b$ with respect to frame $a$. The world frame is $w$, while $a$ and $b$ represent two arbitrary frames. For kinematic states, ${\bm{\mathcal{R}}}$, ${\bm{v}}$, and ${\bm{p}}$ are the rotation, velocity, and position states, respectively. Kinematic states represent relative motions between two frames rather than between two particles. ${{\bm{\mathcal{R}}}_{a b}}$ is the rotation matrix of frame $b$ with respect to frame $a$. For a 3D kinematic vector of frame $b$ with respect to frame $a$, it can be expressed in any frame, yet it has a natural frame to be expressed. For example, the linear velocity of frame $b$ with respect to frame $a$ is inherently observed in frame $a$, i.e., ${^{a}{\bm{v}}_{a b}}$, but it can also be represented in any other frame $c$, i.e., ${^{c}{\bm{v}}_{a b}}$. ${^{w}{\bm{g}}_{w b}}$ is the gravitational acceleration at the position of the origin of frame $b$ and is expressed in the world frame $w$. Furthermore, ${\bm{\omega}}$, ${\bm{a}}$, and ${\bm{f}}$ represent angular velocity, linear acceleration, and specific force. They are typically represented as body-centric kinematic quantities of a specific frame (e.g., frame $b$) with respect to the inertial frame $i$ and are expressed or measured in the body frame itself, i.e., ${^{b}{\bm{\omega}}_{i b}}$, ${^{b}{\bm{a}}_{i b}}$, and ${^{b}{\bm{f}}_{i b}}$. In addition, ${[ \cdot ]_{\times}}$ denotes the 3$\times$3 skew-symmetric matrix of a 3D vector.

    \begin{remark}[Notation for Special Galilean Groups ${{\mathrm{SG}}(n)}$ \cite{zhao2025equivariant_non_inertial_workshop}]
    \label{rem:notation_for_SGn}
        We denote the special Galilean group in $n$ spatial dimensions by ${{\mathrm{SG}}(n)}$; accordingly, ${{\mathcal{SG}}(n)}$ and ${{\mathfrak{sg}}(n)}$ denote its torsor manifold and Lie algebra, respectively. The notations ${\mathrm{SGal}(n)}$ and ${\mathrm{Gal}(n)}$ are avoided here to preclude any clash or confusion with the standard notation ${\mathrm{Gal}} ( \cdot )$ for Galois groups.
    \end{remark}


\section{Relative States and Relative Systems Theory \\ Part I}
\label{sec:relative_states_systems_theory_part_i}

In this section, a foundational theory is proposed for {\emph{relative states}} and {\emph{relative systems}} between smooth manifolds, building on the seminal constructions in \cite{nijmeijer1985partial, grizzle1985structure, pappas2000hierarchically, tabuada2004bisimilar, tabuada2005quotients, bonnabel2008symmetry, bonnabel2009non, mahony2013observers, mahony2020equivariant}. The goal is to abstract the basic ingredients of comparison between heterogeneous spaces, so that errors in estimation and control, relative navigation, and related structures can be understood within a unified framework. The notions of relative systems and relative kinematics are introduced at a preliminary level, while a more complete theory is left for future work.

\subsection{Relative State Maps}
\label{subsec:rsm}

    \begin{definition}[Relative State Map]
    \label{def:relative_state_map}
        Let ${\mathcal{A}}$, ${\mathcal{B}}$, ${\mathcal{C}}$ be finite-dimensional smooth manifolds. A smooth map $r : {\mathcal{A}} \times {\mathcal{B}} \to {\mathcal{C}}$ is termed a ${\mathcal{C}}$-valued {\emph{relative state map}} between ${\mathcal{A}}$ and ${\mathcal{B}}$ if
        \begin{enumerate}[label={\textup{(\roman*)}}]
            \item for each ${{\mathcal{X}}_{a}} \in {\mathcal{A}}$, the partial map $r_{{\mathcal{X}}_{a}} : {\mathcal{B}} \to {\mathcal{C}}$, $r_{{\mathcal{X}}_{a}} ( {{\mathcal{X}}_{b}} ) \coloneqq r ( {{\mathcal{X}}_{a}} , {{\mathcal{X}}_{b}} )$, is a submersion;
            
            \item for each ${{\mathcal{X}}_{b}} \in {\mathcal{B}}$, the partial map $r_{{\mathcal{X}}_{b}} : {\mathcal{A}} \to {\mathcal{C}}$, $r_{{\mathcal{X}}_{b}} ( {{\mathcal{X}}_{a}} ) \coloneqq r ( {{\mathcal{X}}_{a}} , {{\mathcal{X}}_{b}} )$, is a submersion.
        \end{enumerate}
        Here ${\mathcal{C}}$ is termed the {\emph{relative state space}} of $r$, and $r ( {{\mathcal{X}}_{a}} , {{\mathcal{X}}_{b}} ) \in {\mathcal{C}}$ is termed the {\emph{relative state}} between ${{\mathcal{X}}_{a}}$ and ${{\mathcal{X}}_{b}}$ under $r$.
    \end{definition}

The partial submersion conditions impose {\emph{bipartite regularity}}: each original state generates each infinitesimal variation of the relative state, so that $\dim {\mathcal{C}} \leq \min \{ \dim {\mathcal{A}} , \dim {\mathcal{B}} \}$.

    \begin{remark}[Effective Relative State Space]
    \label{rem:effective_codomain_C}
        The codomain ${\mathcal{C}}$ should be chosen to represent the intended relative state space. If $r$ is not onto ${\mathcal{C}}$, by bipartite submersions in Definition~\ref{def:relative_state_map}, ${\mathcal{C}}$ can be replaced by the open submanifold ${\operatorname{im} r \subseteq {\mathcal{C}}}$ as the {\emph{effective relative state space}} of $r$. A relative state map $r$ is termed {\emph{onto its effective relative state space}} if ${\mathcal{C}} = {\operatorname{im} r}$.
    \end{remark}
    
    \begin{definition}[Faithful Relative State Map]
    \label{def:faithful_relative_state_map}
        A relative state map $r : {\mathcal{A}} \times {\mathcal{B}} \to {\mathcal{C}}$ (Definition~\ref{def:relative_state_map}) is termed
        \begin{enumerate}[label={\textup{(\alph*)}}]
            \item {\emph{${\mathcal{A}}$-faithful}}: for each ${{\mathcal{X}}_{b}} \in {\mathcal{B}}$, the partial map $r_{{\mathcal{X}}_{b}} : {\mathcal{A}} \to {\mathcal{C}}$ is a diffeomorphism;

            \item {\emph{${\mathcal{B}}$-faithful}}: for each ${{\mathcal{X}}_{a}} \in {\mathcal{A}}$, the partial map $r_{{\mathcal{X}}_{a}} : {\mathcal{B}} \to {\mathcal{C}}$ is a diffeomorphism;
            
            \item {\emph{bi-faithful}}: $r$ is both ${\mathcal{A}}$-faithful and ${\mathcal{B}}$-faithful.
        \end{enumerate}
    \end{definition}
    
    \begin{example}[${{\mathcal{SO}}(3)}$ Rotation and ${{\mathcal{S}}^{2}}$ Bearing]
    \label{ex:SO3_S2_bearing}
        Consider ${\mathcal{A}} = {{\mathcal{SO}}(3)}$, ${\mathcal{B}} = {{\mathcal{S}}^{2}}$, and $r : {{\mathcal{SO}}(3)} \times {{\mathcal{S}}^{2}} \to {\mathcal{C}}$. Define $r ( {\bm{\mathcal{R}}} , {\bm{\eta}} ) \coloneqq {{\bm{\mathcal{R}}}^{\top}} {\bm{\eta}}$, ${\bm{\mathcal{R}}} \in {{\mathcal{SO}}(3)}$, ${\bm{\eta}} \in {{\mathcal{S}}^{2}}$. If one takes ${\mathcal{C}} = {{\mathbb{R}}^{3}}$, then $r_{\bm{\mathcal{R}}} : {{\mathcal{S}}^{2}} \to {{\mathbb{R}}^{3}}$ is not a submersion since $\dim {{\mathcal{S}}^{2}} = 2 < 3 = \dim {{\mathbb{R}}^{3}}$, so condition~\textup{(i)} in Definition~\ref{def:relative_state_map} fails. Since $\| {{\bm{\mathcal{R}}}^{\top}} {\bm{\eta}} \| \equiv \| {\bm{\eta}} \|$, the image of $r$ lies in ${{\mathcal{S}}^{2}}$. Taking ${\mathcal{C}} = {{\mathcal{S}}^{2}}$,
        \begin{itemize}
            \item for each ${\bm{\mathcal{R}}} \in {{\mathcal{SO}}(3)}$, $r_{\bm{\mathcal{R}}} : {{\mathcal{S}}^{2}} \to {{\mathcal{S}}^{2}} , {\bm{\eta}} \mapsto {{\bm{\mathcal{R}}}^{\top}} {\bm{\eta}}$, is a diffeomorphism with inverse ${\bm{\beta}} \mapsto {\bm{\mathcal{R}}} {\bm{\beta}}$, ${\bm{\beta}} \in {{\mathcal{S}}^{2}}$;
            
            \item for each ${\bm{\eta}} \in {{\mathcal{S}}^{2}}$, $r_{\bm{\eta}} : {{\mathcal{SO}}(3)} \to {{\mathcal{S}}^{2}} , {\bm{\mathcal{R}}} \mapsto {{\bm{\mathcal{R}}}^{\top}} {\bm{\eta}}$, is a submersion with $r_{\bm{\eta}}^{-1} ( \{ {\bm{\beta}} \} ) = \{ {\bm{\mathcal{R}}} \in {{\mathcal{SO}}(3)} \mid {\bm{\mathcal{R}}} {\bm{\beta}} = {\bm{\eta}} \}$.
        \end{itemize}
        Thus, $r$ is a ${\mathcal{B}}$-faithful relative state map but not ${\mathcal{A}}$-faithful; the fiber $r_{\bm{\eta}}^{-1} ( \{ {\bm{\beta}} \} )$ is a coset of the stabilizer of ${\bm{\beta}}$, and is thereby diffeomorphic to ${{\mathcal{SO}}(2)}$, corresponding to the rotational freedom that leaves the mapped bearing ${{\bm{\mathcal{R}}}^{\top}} {\bm{\eta}}$ unchanged.
    \end{example}
    
A relative state becomes operational once designated as the target relation (zero relative error, agreement, reference state, etc.). Its preimage under $r$ encodes the relative geometry.
    
    \begin{definition}[Pointed Relative State Map and Compatibility Set]
    \label{def:pointed_relative_state_map_and_compatibility_set}
        Let $r : {\mathcal{A}} \times {\mathcal{B}} \to {\mathcal{C}}$ be a relative state map (Definition~\ref{def:relative_state_map}). A {\emph{pointed relative state map}} is a tuple $( r , {{\mathring{\mathcal{X}}}_{c}} )$, where the distinguished element ${{\mathring{\mathcal{X}}}_{c}} \in {\operatorname{im} r} \subseteq {\mathcal{C}}$, chosen and fixed, is termed the {\emph{base point}} on ${\mathcal{C}}$; the set
        \begin{equation*}
            {{\mathcal{P}}_{r}} \left( {{\mathring{\mathcal{X}}}_{c}} \right) \coloneqq \left\{ \left( {{\mathcal{X}}_{a}} , {{\mathcal{X}}_{b}} \right) \in {\mathcal{A}} \times {\mathcal{B}} \mid r \left( {{\mathcal{X}}_{a}} , {{\mathcal{X}}_{b}} \right) = {{\mathring{\mathcal{X}}}_{c}} \right\}
        \end{equation*}
        is termed the {\emph{compatibility set}} of $r$ over ${{\mathring{\mathcal{X}}}_{c}}$; a pair $( {{\mathcal{X}}_{a}} , {{\mathcal{X}}_{b}} )$ is termed {\emph{compatible}} under $( r , {{\mathring{\mathcal{X}}}_{c}} )$ if $( {{\mathcal{X}}_{a}} , {{\mathcal{X}}_{b}} ) \in {{{\mathcal{P}}_{r}} ( {{\mathring{\mathcal{X}}}_{c}} )}$.
    \end{definition}
    
Consequently, according to Definition~\ref{def:pointed_relative_state_map_and_compatibility_set}, for each ${{\mathcal{X}}_{c}} \in {\operatorname{im} r} \subseteq {\mathcal{C}}$, the tuple $( r , {{\mathcal{X}}_{c}} )$ is a pointed relative state map with the corresponding compatibility set ${{\mathcal{P}}_{r}} ( {{\mathcal{X}}_{c}} )$. Furthermore, the collection of all these compatibility sets forms a partition of the space ${\mathcal{A}} \times {\mathcal{B}}$ under a specific relative state map $r$.
    
    \begin{definition}[Compatibility Partition]
    \label{def:compatibility_partition}
        Let $r : {\mathcal{A}} \times {\mathcal{B}} \to {\mathcal{C}}$ be a relative state map (Definition~\ref{def:relative_state_map}). The collection
        \begin{equation*}
            {{\mathfrak{P}}_{r}} \coloneqq \left\{ {{\mathcal{P}}_{r}} \left( {{\mathcal{X}}_{c}} \right) \mid {{\mathcal{X}}_{c}} \in {\operatorname{im} r} \subseteq {\mathcal{C}} \right\}
        \end{equation*}
        is termed the {\emph{compatibility partition}} of $r$ on ${\mathcal{A}} \times {\mathcal{B}}$, where ${{\mathcal{P}}_{r}} ( {{\mathcal{X}}_{c}} )$ is the compatibility set of $r$ over ${{\mathcal{X}}_{c}}$ (Definition~\ref{def:pointed_relative_state_map_and_compatibility_set}). For two compatibility partitions ${{\mathfrak{P}}_{r}}$ and ${{\mathfrak{P}}_{\bar{r}}}$, ${{\mathfrak{P}}_{r}}$ is termed a {\emph{refinement}} of ${{\mathfrak{P}}_{\bar{r}}}$, written ${{\mathfrak{P}}_{r}} \preceq {{\mathfrak{P}}_{\bar{r}}}$, if for each ${\mathcal{P}} \in {{\mathfrak{P}}_{r}}$, there exists ${\bar{\mathcal{P}}} \in {{\mathfrak{P}}_{\bar{r}}}$ such that ${\mathcal{P}} \subseteq {\bar{\mathcal{P}}}$; ${{\mathfrak{P}}_{\bar{r}}}$ is then termed a {\emph{coarsening}} of ${{\mathfrak{P}}_{r}}$, written ${{\mathfrak{P}}_{\bar{r}}} \succeq {{\mathfrak{P}}_{r}}$. In particular, ${{\mathfrak{P}}_{r}}$ and ${{\mathfrak{P}}_{\bar{r}}}$ are termed {\emph{coincident}}, written ${{\mathfrak{P}}_{r}} = {{\mathfrak{P}}_{\bar{r}}}$, if ${{\mathfrak{P}}_{r}} \preceq {{\mathfrak{P}}_{\bar{r}}}$ and ${{\mathfrak{P}}_{r}} \succeq {{\mathfrak{P}}_{\bar{r}}}$; they are termed {\emph{noncoincident}}, written ${{\mathfrak{P}}_{r}} \neq {{\mathfrak{P}}_{\bar{r}}}$, if ${{\mathfrak{P}}_{r}} \npreceq {{\mathfrak{P}}_{\bar{r}}}$ or ${{\mathfrak{P}}_{r}} \nsucceq {{\mathfrak{P}}_{\bar{r}}}$. Moreover, ${{\mathfrak{P}}_{r}}$ and ${{\mathfrak{P}}_{\bar{r}}}$ are termed {\emph{comparable}}, written ${{\mathfrak{P}}_{r}} \nparallel {{\mathfrak{P}}_{\bar{r}}}$, if ${{\mathfrak{P}}_{r}} \preceq {{\mathfrak{P}}_{\bar{r}}}$ or ${{\mathfrak{P}}_{r}} \succeq {{\mathfrak{P}}_{\bar{r}}}$; they are termed {\emph{incomparable}}, written ${{\mathfrak{P}}_{r}} \parallel {{\mathfrak{P}}_{\bar{r}}}$, if ${{\mathfrak{P}}_{r}} \npreceq {{\mathfrak{P}}_{\bar{r}}}$ and ${{\mathfrak{P}}_{r}} \nsucceq {{\mathfrak{P}}_{\bar{r}}}$. A refinement (or a coarsening) is termed {\emph{strict}}, written ${{\mathfrak{P}}_{r}} \prec {{\mathfrak{P}}_{\bar{r}}}$ (or ${{\mathfrak{P}}_{\bar{r}}} \succ {{\mathfrak{P}}_{r}}$), if ${{\mathfrak{P}}_{r}} \preceq {{\mathfrak{P}}_{\bar{r}}}$ and ${{\mathfrak{P}}_{r}} \neq {{\mathfrak{P}}_{\bar{r}}}$. These relations apply to the fiber partition ${{\mathfrak{P}}_{h}}$ of each map $h$.
    \end{definition}

The compatibility partition captures and records the full relative indistinguishability of paired states. Significantly, compatibility is not merely a set-level relation, but a geometric object encoding relative geometry, with tangent structures providing local geometry for vector fields and induced kinematics.

    \begin{lemma}[Compatibility set is an embedded submanifold]
    \label{lem:compatibility_set_submanifold}
        Let $( r , {{\mathring{\mathcal{X}}}_{c}} )$ be a pointed relative state map (Definition~\ref{def:pointed_relative_state_map_and_compatibility_set}). Then $r$ is a submersion, and the compatibility set ${{\mathcal{P}}_{r}} ( {{\mathring{\mathcal{X}}}_{c}} )$ of $r$ over ${{\mathring{\mathcal{X}}}_{c}}$ is a nonempty closed embedded submanifold of ${\mathcal{A}} \times {\mathcal{B}}$ of dimension $\dim {\mathcal{A}} + \dim {\mathcal{B}} - \dim {\mathcal{C}}$.
    \end{lemma}
    \begin{proof}
        Let $( {{\mathcal{X}}_{a}} , {{\mathcal{X}}_{b}} ) \in {\mathcal{A}} \times {\mathcal{B}}$. The differential of $r$ at $( {{\mathcal{X}}_{a}} , {{\mathcal{X}}_{b}} )$ is ${{\operatorname{d}} r}_{( {{\mathcal{X}}_{a}} , {{\mathcal{X}}_{b}} )} [ ( {v_a} , {v_b} ) ] = {{\operatorname{d}} ( r_{{\mathcal{X}}_{b}} )}_{{\mathcal{X}}_{a}} [ {v_a} ] + {{\operatorname{d}} ( r_{{\mathcal{X}}_{a}} )}_{{\mathcal{X}}_{b}} [ {v_b} ]$, where ${v_a} \in {\operatorname{T}}_{{\mathcal{X}}_{a}} {\mathcal{A}}$ and ${v_b} \in {\operatorname{T}}_{{\mathcal{X}}_{b}} {\mathcal{B}}$. By Definition~\ref{def:relative_state_map}, $r_{{\mathcal{X}}_{a}} : {\mathcal{B}} \to {\mathcal{C}}$ is a submersion. Thus, ${{\operatorname{d}} ( r_{{\mathcal{X}}_{a}} )}_{{\mathcal{X}}_{b}}$ is surjective onto ${\operatorname{T}}_{r ( {{\mathcal{X}}_{a}} , {{\mathcal{X}}_{b}} )} {\mathcal{C}}$. Therefore, ${{\operatorname{d}} r}_{( {{\mathcal{X}}_{a}} , {{\mathcal{X}}_{b}} )} : {\operatorname{T}}_{{\mathcal{X}}_{a}} {\mathcal{A}} \oplus {\operatorname{T}}_{{\mathcal{X}}_{b}} {\mathcal{B}} \to {\operatorname{T}}_{r ( {{\mathcal{X}}_{a}} , {{\mathcal{X}}_{b}} )} {\mathcal{C}}$ is surjective; $r$ is a submersion. Since ${{\mathring{\mathcal{X}}}_{c}} \in {\operatorname{im} r}$, ${{\mathcal{P}}_{r}} ( {{\mathring{\mathcal{X}}}_{c}} ) = r^{-1} ( \{ {{\mathring{\mathcal{X}}}_{c}} \} )$ is a nonempty regular level set of $r$, closed by continuity of $r$. The preimage theorem gives the result.
    \end{proof}
    
    \begin{proposition}[Differential kernel of relative state map characterizes compatibility tangent]
    \label{prop:differential_kernel_of_relative_state_map_characterizes_compatibility_tangent}
        Let $( r , {{\mathring{\mathcal{X}}}_{c}} )$ be a pointed relative state map (Definition~\ref{def:pointed_relative_state_map_and_compatibility_set}). The tangent space to the compatibility set ${{\mathcal{P}}_{r}} ( {{\mathring{\mathcal{X}}}_{c}} )$ at each compatible pair $( {{\mathcal{X}}_{a}} , {{\mathcal{X}}_{b}} ) \in {{\mathcal{P}}_{r}} ( {{\mathring{\mathcal{X}}}_{c}} )$, termed the {\emph{compatibility tangent space}} under $( r , {{\mathring{\mathcal{X}}}_{c}} )$ at $( {{\mathcal{X}}_{a}} , {{\mathcal{X}}_{b}} )$, is given by
        \begin{equation}
            {{\operatorname{T}}_{ \left( {{\mathcal{X}}_{a}} , {{\mathcal{X}}_{b}} \right) }} {{\mathcal{P}}_{r}} \left( {{\mathring{\mathcal{X}}}_{c}} \right) = {\ker {{\operatorname{d}} r}_{\left( {{\mathcal{X}}_{a}} , {{\mathcal{X}}_{b}} \right)}} ;
        \end{equation}
        and the smooth vector subbundle $\ker {\operatorname{d}} r \subseteq {{\operatorname{T}} ( {\mathcal{A}} \times {\mathcal{B}} )}$, whose fiber over each pair $( {{\mathcal{X}}_{a}} , {{\mathcal{X}}_{b}} ) \in {\mathcal{A}} \times {\mathcal{B}}$ is $\ker {{\operatorname{d}} r}_{( {{\mathcal{X}}_{a}} , {{\mathcal{X}}_{b}} )}$, is termed the {\emph{compatibility tangent bundle}} of $r$, and its restriction to ${{{\mathcal{P}}_{r}} ( {{\mathring{\mathcal{X}}}_{c}} )}$ is given by ${\ker {\operatorname{d}} r}|_{ {{\mathcal{P}}_{r}} ( {{\mathring{\mathcal{X}}}_{c}} ) } = {{\operatorname{T}} {{\mathcal{P}}_{r}}} ( {{\mathring{\mathcal{X}}}_{c}} )$.
    \end{proposition}
    \begin{proof}
        By Lemma~\ref{lem:compatibility_set_submanifold}, ${{\mathcal{P}}_{r}} ( {{\mathring{\mathcal{X}}}_{c}} ) = r^{-1} ( \{ {{\mathring{\mathcal{X}}}_{c}} \} )$ is a nonempty regular level set of the submersion $r$. The tangent space characterization follows from the preimage theorem. Since $r$ is a submersion, ${\operatorname{d}} r$ has constant rank, so its kernel is a smooth vector subbundle of ${{\operatorname{T}} ( {\mathcal{A}} \times {\mathcal{B}} )}$; the restriction identity follows pointwise from the tangent space characterization.
    \end{proof}
    
    \begin{proposition}[Quotient by compatibility tangent space characterizes relative state tangent]
    \label{prop:quotient_by_compatibility_tangent_space_characterizes_relative_state_tangent}
        Let $( r , {{\mathring{\mathcal{X}}}_{c}} )$ be a pointed relative state map (Definition~\ref{def:pointed_relative_state_map_and_compatibility_set}). For each compatible pair $( {{\mathcal{X}}_{a}} , {{\mathcal{X}}_{b}} ) \in {{\mathcal{P}}_{r}} ( {{\mathring{\mathcal{X}}}_{c}} )$, the tangent space to the relative state space ${\mathcal{C}}$ at the base point ${{\mathring{\mathcal{X}}}_{c}}$, termed the {\emph{relative-state tangent space}} under $( r , {{\mathring{\mathcal{X}}}_{c}} )$ at ${{\mathring{\mathcal{X}}}_{c}}$, is given by
        \begin{equation}
            {{\operatorname{T}}_{{\mathring{\mathcal{X}}}_{c}}} {\mathcal{C}} \simeq {\frac{{{\operatorname{T}}_{\left( {{\mathcal{X}}_{a}} , {{\mathcal{X}}_{b}} \right)}} \left( {\mathcal{A}} \times {\mathcal{B}} \right)}{\ker {{\operatorname{d}} r}_{\left( {{\mathcal{X}}_{a}} , {{\mathcal{X}}_{b}} \right)}}} = {\frac{{{\operatorname{T}}_{\left( {{\mathcal{X}}_{a}} , {{\mathcal{X}}_{b}} \right)}} \left( {\mathcal{A}} \times {\mathcal{B}} \right)}{{{\operatorname{T}}_{\left( {{\mathcal{X}}_{a}} , {{\mathcal{X}}_{b}} \right)}} {{\mathcal{P}}_{r}} \left( {{\mathring{\mathcal{X}}}_{c}} \right)}} ;
        \end{equation}
        and the tangent bundle ${\operatorname{T}} ( {\operatorname{im} r} ) \subseteq {{\operatorname{T}} {\mathcal{C}}}$, whose fiber over each ${{\mathcal{X}}_{c}} \in {\operatorname{im} r}$ is ${{\operatorname{T}}_{{\mathcal{X}}_{c}}} {\mathcal{C}}$, is termed the {\emph{relative-state tangent bundle}} of $r$, and it is given by the restriction ${\operatorname{T}} ( {\operatorname{im} r} ) = {{\operatorname{T}} {\mathcal{C}}} |_{{\operatorname{im} r}}$.
    \end{proposition}
    \begin{proof}
        By Lemma~\ref{lem:compatibility_set_submanifold}, $r$ is a submersion, so ${{\operatorname{d}} r}_{( {{\mathcal{X}}_{a}} , {{\mathcal{X}}_{b}} )}$ is surjective. The first isomorphism theorem gives the canonical linear isomorphism between ${{\operatorname{T}}_{{\mathring{\mathcal{X}}}_{c}}} {\mathcal{C}}$ and the quotient of ${{\operatorname{T}}_{( {{\mathcal{X}}_{a}} , {{\mathcal{X}}_{b}} )}} ( {\mathcal{A}} \times {\mathcal{B}} )$ by $\ker {{\operatorname{d}} r}_{( {{\mathcal{X}}_{a}} , {{\mathcal{X}}_{b}} )}$, while Proposition~\ref{prop:differential_kernel_of_relative_state_map_characterizes_compatibility_tangent} identifies this kernel with the compatibility tangent space. Since $r$ is a submersion by Lemma~\ref{lem:compatibility_set_submanifold} and submersions are open maps, ${\operatorname{im} r}$ is an open submanifold of ${\mathcal{C}}$, so that ${\operatorname{T}} ( {\operatorname{im} r} ) = {{\operatorname{T}} {\mathcal{C}}} |_{{\operatorname{im} r}}$ under the canonical identification.
    \end{proof}

The integral leaves of ${\ker {\operatorname{d}} r}$ are the connected components of compatibility sets; the compatibility partition retains entire fibers, including identifications between components.

    \begin{corollary}[Compatibility tangent bundle is involutive]
    \label{coro:compatibility_tangent_bundle_is_involutive}
        Let $r : {\mathcal{A}} \times {\mathcal{B}} \to {\mathcal{C}}$ be a relative state map (Definition~\ref{def:relative_state_map}). The compatibility tangent bundle ${\ker {\operatorname{d}} r}$ of $r$ (Proposition~\ref{prop:differential_kernel_of_relative_state_map_characterizes_compatibility_tangent}) is involutive, that is, for each pair of vector fields $U , V \in {{\mathfrak{X}} ( {\mathcal{A}} \times {\mathcal{B}} )}$ with $U ( {{\mathcal{X}}_{a}} , {{\mathcal{X}}_{b}} ) , V ( {{\mathcal{X}}_{a}} , {{\mathcal{X}}_{b}} ) \in {\ker {{\operatorname{d}} r}_{( {{\mathcal{X}}_{a}} , {{\mathcal{X}}_{b}} )}}$ for all $( {{\mathcal{X}}_{a}} , {{\mathcal{X}}_{b}} ) \in {\mathcal{A}} \times {\mathcal{B}}$,
        \begin{equation*}
            \left[ U , V \right] \left( {{\mathcal{X}}_{a}} , {{\mathcal{X}}_{b}} \right) \in \ker {{\operatorname{d}} r}_{\left( {{\mathcal{X}}_{a}} , {{\mathcal{X}}_{b}} \right)} , \quad \text{for all } \left( {{\mathcal{X}}_{a}} , {{\mathcal{X}}_{b}} \right) \in {\mathcal{A}} \times {\mathcal{B}} ,
        \end{equation*}
        where $[ {\cdot} , {\cdot} ]$ denotes the Lie bracket of vector fields.
    \end{corollary}
    \begin{proof}
        By hypothesis and Proposition~\ref{prop:differential_kernel_of_relative_state_map_characterizes_compatibility_tangent}, $U$ and $V$ are $r$-related to the zero vector field on ${\mathcal{C}}$, that is, ${{\operatorname{d}} r} \circ U = 0$ and ${{\operatorname{d}} r} \circ V = 0$ on ${\mathcal{A}} \times {\mathcal{B}}$. By naturality of the Lie bracket, $[ U , V ]$ is $r$-related to $[ 0 , 0 ] = 0$; hence ${{\operatorname{d}} r} \circ [ U , V ] = 0$. Thus, the vector fields with values in ${\ker {\operatorname{d}} r}$ form a Lie subalgebra.
    \end{proof}
    
    \begin{corollary}[Compatibility projections characterize relative state map]
    \label{coro:compatibility_projections_characterize_relative_state_map}
        Let $r : {\mathcal{A}} \times {\mathcal{B}} \to {\mathcal{C}}$ be a smooth submersion. Then $r$ is a relative state map (Definition~\ref{def:relative_state_map}) if and only if the canonical projections restricted to $r^{-1} ( \{ {{\mathring{\mathcal{X}}}_{c}} \} )$ are submersions for all ${{\mathring{\mathcal{X}}}_{c}} \in {\operatorname{im} r}$; and then these canonical projections, ${{\pi}_{{\mathcal{A}}}} |_{ {{\mathcal{P}}_{r}} ( {{\mathring{\mathcal{X}}}_{c}} ) } : {{\mathcal{P}}_{r}} ( {{\mathring{\mathcal{X}}}_{c}} ) \to {\mathcal{A}}$ and ${{\pi}_{{\mathcal{B}}}} |_{ {{\mathcal{P}}_{r}} ( {{\mathring{\mathcal{X}}}_{c}} ) } : {{\mathcal{P}}_{r}} ( {{\mathring{\mathcal{X}}}_{c}} ) \to {\mathcal{B}}$, are termed the {\emph{compatibility projections}} from ${{\mathcal{P}}_{r}} ( {{\mathring{\mathcal{X}}}_{c}} )$ to ${\mathcal{A}}$ and ${\mathcal{B}}$ under $( r , {{\mathring{\mathcal{X}}}_{c}} )$ (Definition~\ref{def:pointed_relative_state_map_and_compatibility_set}), whose images are open submanifolds of ${\mathcal{A}}$ and ${\mathcal{B}}$, respectively.
    \end{corollary}
    \begin{proof}
        The proof is given for the ${\mathcal{A}}$-projection; the ${\mathcal{B}}$-projection is analogous. At each $( {{\mathcal{X}}_{a}} , {{\mathcal{X}}_{b}} ) \in {\mathcal{A}} \times {\mathcal{B}}$, the level set of $r$ has tangent space $\ker {{\operatorname{d}} r}_{( {{\mathcal{X}}_{a}} , {{\mathcal{X}}_{b}} )}$ by the preimage theorem.
        {\emph{Necessity}}. By Definition~\ref{def:relative_state_map}, each ${v_a} \in {\operatorname{T}}_{{\mathcal{X}}_{a}} {\mathcal{A}}$ admits ${v_b} \in {\operatorname{T}}_{{\mathcal{X}}_{b}} {\mathcal{B}}$ such that ${{\operatorname{d}} ( r_{{\mathcal{X}}_{a}} )}_{{\mathcal{X}}_{b}} [ {v_b} ] = - {{\operatorname{d}} ( r_{{\mathcal{X}}_{b}} )}_{{\mathcal{X}}_{a}} [ {v_a} ]$, that is, $( {v_a} , {v_b} ) \in \ker {{\operatorname{d}} r}_{( {{\mathcal{X}}_{a}} , {{\mathcal{X}}_{b}} )}$.
        {\emph{Sufficiency}}. Each ${v_a}$ admits such ${v_b}$, so ${{\operatorname{d}} ( r_{{\mathcal{X}}_{a}} )}_{{\mathcal{X}}_{b}}$ is surjective as ${{\operatorname{d}} r}_{( {{\mathcal{X}}_{a}} , {{\mathcal{X}}_{b}} )}$ is.
        Finally, the images are open since submersions are open maps.
    \end{proof}
    
Crucially, faithfulness actually represents the unique global correspondence, endowing compatibility with graph structures.

    \begin{theorem}[Faithfulness induces reciprocal map and compatibility graph]
    \label{thm:faithfulness_induces_reciprocal_map_compatibility_graph}
        Let $r : {\mathcal{A}} \times {\mathcal{B}} \to {\mathcal{C}}$ be a relative state map (Definition~\ref{def:relative_state_map}) with $r$ ${\mathcal{B}}$-faithful (Definition~\ref{def:faithful_relative_state_map}). There exists a unique smooth map ${\Phi} : {\mathcal{A}} \times {\mathcal{C}} \to {\mathcal{B}}$, termed the ${\mathcal{B}}$-valued {\emph{reciprocal map}} of $r$ between ${\mathcal{A}}$ and ${\mathcal{C}}$, such that
        \begin{equation}
            r \left( {{\mathcal{X}}_{a}} , {\Phi} \left( {{\mathcal{X}}_{a}} , {{\mathcal{X}}_{c}} \right) \right) = {{\mathcal{X}}_{c}} , \quad \text{for all } \left( {{\mathcal{X}}_{a}} , {{\mathcal{X}}_{c}} \right) \in {\mathcal{A}} \times {\mathcal{C}} ;
        \end{equation}
        ${\Phi}$ is a surjective submersion and is itself a ${\mathcal{C}}$-faithful relative state map, given by ${\Phi} ( {{\mathcal{X}}_{a}} , {{\mathcal{X}}_{c}} ) = r_{{{\mathcal{X}}_{a}}}^{-1} ( {{\mathcal{X}}_{c}} )$, whose reciprocal map is $r$, that is, ${\Phi} ( {{\mathcal{X}}_{a}} , r ( {{\mathcal{X}}_{a}} , {{\mathcal{X}}_{b}} ) ) = {{\mathcal{X}}_{b}}$ for all $( {{\mathcal{X}}_{a}} , {{\mathcal{X}}_{b}} ) \in {\mathcal{A}} \times {\mathcal{B}}$, with compatibility sets ${{\mathcal{P}}_{\Phi}} ( {{\mathcal{X}}_{b}} ) , {{\mathcal{X}}_{b}} \in {\mathcal{B}}$ (Definition~\ref{def:pointed_relative_state_map_and_compatibility_set}) and the compatibility partition ${{\mathfrak{P}}_{\Phi}}$ (Definition~\ref{def:compatibility_partition}). For each ${{\mathring{\mathcal{X}}}_{c}} \in {\mathcal{C}}$, $( r , {{\mathring{\mathcal{X}}}_{c}} )$ is a pointed relative state map, and
        \begin{enumerate}[label={\textup{(\roman*)}}]
            \item the partial map ${\Phi}_{{\mathring{\mathcal{X}}}_{c}} : {\mathcal{A}} \to {\mathcal{B}}$, termed the {\emph{compatibility map}} from ${\mathcal{A}}$ to ${\mathcal{B}}$ under $( r , {{\mathring{\mathcal{X}}}_{c}} )$, is the unique smooth map such that $r ( {{\mathcal{X}}_{a}} , {\Phi}_{{\mathring{\mathcal{X}}}_{c}} ( {{\mathcal{X}}_{a}} ) ) = {{\mathring{\mathcal{X}}}_{c}}$ for all ${{\mathcal{X}}_{a}} \in {\mathcal{A}}$, and is a submersion, given by ${\Phi}_{{\mathring{\mathcal{X}}}_{c}} ( {{\mathcal{X}}_{a}} ) = r_{{{\mathcal{X}}_{a}}}^{-1} ( {{\mathring{\mathcal{X}}}_{c}} )$;
            
            \item the compatibility set ${{\mathcal{P}}_{r}} ( {{\mathring{\mathcal{X}}}_{c}} )$ is the graph of ${\Phi}_{{\mathring{\mathcal{X}}}_{c}}$, also termed the {\emph{compatibility graph}} under $( r , {{\mathring{\mathcal{X}}}_{c}} )$, that is,
            \begin{equation*}
            \fulldisplay
                {{\mathcal{P}}_{r}} \left( {{\mathring{\mathcal{X}}}_{c}} \right) = {\operatorname{graph}} \left( {\Phi}_{{\mathring{\mathcal{X}}}_{c}} \right) \coloneqq \left\{ \left( {{\mathcal{X}}_{a}} , {\Phi}_{{\mathring{\mathcal{X}}}_{c}} \left( {{\mathcal{X}}_{a}} \right) \right) \mid {{\mathcal{X}}_{a}} \in {\mathcal{A}} \right\} ;
            \end{equation*}
            
            \item the compatibility projection ${{\pi}_{{\mathcal{A}}}} |_{ {{\mathcal{P}}_{r}} ( {{\mathring{\mathcal{X}}}_{c}} ) }$ from ${{\mathcal{P}}_{r}} ( {{\mathring{\mathcal{X}}}_{c}} )$ to ${\mathcal{A}}$ under $( r , {{\mathring{\mathcal{X}}}_{c}} )$ (Corollary~\ref{coro:compatibility_projections_characterize_relative_state_map}) is a diffeomorphism, so that ${\Phi}_{{\mathring{\mathcal{X}}}_{c}} = {{\pi}_{{\mathcal{B}}}} |_{ {{\mathcal{P}}_{r}} ( {{\mathring{\mathcal{X}}}_{c}} ) } \circ ( {{\pi}_{{\mathcal{A}}}} |_{ {{\mathcal{P}}_{r}} ( {{\mathring{\mathcal{X}}}_{c}} ) } )^{-1}$.
        \end{enumerate}
        The ${\mathcal{A}}$-faithful case is analogous, yielding the unique reciprocal map ${\Psi} : {\mathcal{B}} \times {\mathcal{C}} \to {\mathcal{A}} , {\Psi} ( {{\mathcal{X}}_{b}} , {{\mathcal{X}}_{c}} ) = {r_{{{\mathcal{X}}_{b}}}^{-1} ( {{\mathcal{X}}_{c}} )}$, and the compatibility map ${\Psi}_{{\mathring{\mathcal{X}}}_{c}} : {\mathcal{B}} \to {\mathcal{A}} , {\Psi}_{{\mathring{\mathcal{X}}}_{c}} ( {{\mathcal{X}}_{b}} ) = {r_{{{\mathcal{X}}_{b}}}^{-1} ( {{\mathring{\mathcal{X}}}_{c}} )}$.
    \end{theorem}
    \begin{proof}
        By Definition~\ref{def:faithful_relative_state_map}, each $r_{{\mathcal{X}}_{a}} : {\mathcal{B}} \to {\mathcal{C}}$ is a diffeomorphism, so ${\operatorname{im} r} = {\mathcal{C}}$ and ${\Phi} ( {{\mathcal{X}}_{a}} , {{\mathcal{X}}_{c}} ) \coloneqq r_{{\mathcal{X}}_{a}}^{-1} ( {{\mathcal{X}}_{c}} )$ uniquely satisfies the stated identity. Since ${{\operatorname{d}} ( r_{{\mathcal{X}}_{a}} )}_{{\mathcal{X}}_{b}}$ is invertible, the implicit function theorem gives local smooth solutions agreeing with ${\Phi}$ by uniqueness; hence ${\Phi}$ is smooth. The partial maps ${\Phi}_{{\mathcal{X}}_{a}} = r_{{\mathcal{X}}_{a}}^{-1}$ are diffeomorphisms, so ${\Phi}$ is a surjective submersion. Fix ${{\mathring{\mathcal{X}}}_{c}} \in {\mathcal{C}}$. The unique solution ${{\mathcal{X}}_{b}} = r_{{\mathcal{X}}_{a}}^{-1} ( {{\mathring{\mathcal{X}}}_{c}} )$ gives the map in~\textup{(i)} and the graph identity in~\textup{(ii)}. Since ${\mathcal{B}}$-faithfulness implies $\dim {\mathcal{B}} = \dim {\mathcal{C}}$, Lemma~\ref{lem:compatibility_set_submanifold} gives $\dim {{\mathcal{P}}_{r}} ( {{\mathring{\mathcal{X}}}_{c}} ) = \dim {\mathcal{A}}$. By Corollary~\ref{coro:compatibility_projections_characterize_relative_state_map}, ${{\pi}_{{\mathcal{A}}}} |_{ {{\mathcal{P}}_{r}} ( {{\mathring{\mathcal{X}}}_{c}} ) }$ is a submersion and, by equal dimensions, a local diffeomorphism; being bijective by~\textup{(ii)}, a diffeomorphism, giving~\textup{(iii)}. Thus ${\Phi}_{{\mathring{\mathcal{X}}}_{c}} = {{\pi}_{{\mathcal{B}}}} |_{ {{\mathcal{P}}_{r}} ( {{\mathring{\mathcal{X}}}_{c}} ) } \circ ( {{\pi}_{{\mathcal{A}}}} |_{ {{\mathcal{P}}_{r}} ( {{\mathring{\mathcal{X}}}_{c}} ) } )^{-1}$ is a smooth submersion by Corollary~\ref{coro:compatibility_projections_characterize_relative_state_map}, completing~\textup{(i)}. Thus ${\Phi}$ is a ${\mathcal{C}}$-faithful relative state map. The ${\mathcal{A}}$-faithful case follows analogously, giving ${\Psi} ( {{\mathcal{X}}_{b}} , {{\mathcal{X}}_{c}} ) = {r_{{{\mathcal{X}}_{b}}}^{-1} ( {{\mathcal{X}}_{c}} )}$ and ${\Psi}_{{\mathring{\mathcal{X}}}_{c}} ( {{\mathcal{X}}_{b}} ) = {r_{{{\mathcal{X}}_{b}}}^{-1} ( {{\mathring{\mathcal{X}}}_{c}} )}$.
    \end{proof}
    
    \begin{proposition}[Differential of compatibility map characterizes compatibility tangent]
    \label{prop:differential_of_compatibility_map_characterizes_compatibility_tangent}
        Let $( r , {{\mathring{\mathcal{X}}}_{c}} )$ be a pointed relative state map (Definition~\ref{def:pointed_relative_state_map_and_compatibility_set}) with $r$ ${\mathcal{B}}$-faithful (Definition~\ref{def:faithful_relative_state_map}). The compatibility tangent space ${{\operatorname{T}}_{ ( {{\mathcal{X}}_{a}} , {{\mathcal{X}}_{b}} ) }} {{\mathcal{P}}_{r}} ( {{\mathring{\mathcal{X}}}_{c}} )$ under $( r , {{\mathring{\mathcal{X}}}_{c}} )$ at each compatible pair $( {{\mathcal{X}}_{a}} , {{\mathcal{X}}_{b}} ) \in {{\mathcal{P}}_{r}} ( {{\mathring{\mathcal{X}}}_{c}} )$ (Proposition~\ref{prop:differential_kernel_of_relative_state_map_characterizes_compatibility_tangent}) is the graph of the differential of the compatibility map ${\Phi}_{{\mathring{\mathcal{X}}}_{c}}$ at ${{\mathcal{X}}_{a}}$ (Theorem~\ref{thm:faithfulness_induces_reciprocal_map_compatibility_graph}), that is,
        \begin{equation*}
        \begin{aligned}
            {{\operatorname{T}}_{ \left( {{\mathcal{X}}_{a}} , {{\mathcal{X}}_{b}} \right) }} {{\mathcal{P}}_{r}} \left( {{\mathring{\mathcal{X}}}_{c}} \right) &= {\operatorname{graph}} \left( {{\operatorname{d}} \left( {\Phi}_{{\mathring{\mathcal{X}}}_{c}} \right)}_{{\mathcal{X}}_{a}} \right) \\
            &\coloneqq \left\{ \left( {v_a} , {{\operatorname{d}} \left( {\Phi}_{{\mathring{\mathcal{X}}}_{c}} \right)}_{{\mathcal{X}}_{a}} \left[ {v_a} \right] \right) \mid {v_a} \! \in \! {\operatorname{T}}_{{\mathcal{X}}_{a}} {\mathcal{A}} \right\} ,
        \end{aligned}
        \end{equation*}
        where the differential of ${\Phi}_{{\mathring{\mathcal{X}}}_{c}}$ at ${{\mathcal{X}}_{a}}$ is given by
        \begin{equation}
        \label{eq:differential_of_compatibility_map}
            {{\operatorname{d}} \left( {\Phi}_{{\mathring{\mathcal{X}}}_{c}} \right)}_{{\mathcal{X}}_{a}} = - \left( {{\operatorname{d}} \left( r_{{\mathcal{X}}_{a}} \right)}_{{\mathcal{X}}_{b}} \right)^{-1} \circ {{\operatorname{d}} \left( r_{{\mathcal{X}}_{b}} \right)}_{{\mathcal{X}}_{a}} ;
        \end{equation}
        and ${{\operatorname{T}} {{\mathcal{P}}_{r}}} ( {{\mathring{\mathcal{X}}}_{c}} )$ is the graph of ${\operatorname{d}} ( {\Phi}_{{\mathring{\mathcal{X}}}_{c}} )$, that is, ${\operatorname{T}} {{\mathcal{P}}_{r}} ( {{\mathring{\mathcal{X}}}_{c}} ) = {\operatorname{graph}} ( {\operatorname{d}} ( {\Phi}_{{\mathring{\mathcal{X}}}_{c}} ) )$. The ${\mathcal{A}}$-faithful case is analogous, yielding the graphs and ${{\operatorname{d}} ( {\Psi}_{{\mathring{\mathcal{X}}}_{c}} )}_{{\mathcal{X}}_{b}} = - ( {{\operatorname{d}} ( r_{{\mathcal{X}}_{b}} )}_{{\mathcal{X}}_{a}} )^{-1} \circ {{\operatorname{d}} ( r_{{\mathcal{X}}_{a}} )}_{{\mathcal{X}}_{b}}$.
    \end{proposition}
    \begin{proof}
        By Theorem~\ref{thm:faithfulness_induces_reciprocal_map_compatibility_graph}, $r ( {{\mathcal{X}}_{a}} , {\Phi}_{{\mathring{\mathcal{X}}}_{c}} ( {{\mathcal{X}}_{a}} ) ) = {{\mathring{\mathcal{X}}}_{c}}$ for all ${{\mathcal{X}}_{a}} \in {\mathcal{A}}$; differentiating at ${{\mathcal{X}}_{a}}$ and splitting ${{\operatorname{d}} r}$ into its partial differentials, as in the proof of Lemma~\ref{lem:compatibility_set_submanifold}, gives ${{\operatorname{d}} ( r_{{\mathcal{X}}_{b}} )}_{{\mathcal{X}}_{a}} [ {v_a} ] + {{\operatorname{d}} ( r_{{\mathcal{X}}_{a}} )}_{{\mathcal{X}}_{b}} [ {{\operatorname{d}} ( {\Phi}_{{\mathring{\mathcal{X}}}_{c}} )}_{{\mathcal{X}}_{a}} [ {v_a} ] ] = 0$ for all ${v_a} \in {\operatorname{T}}_{{\mathcal{X}}_{a}} {\mathcal{A}}$. Since $r_{{\mathcal{X}}_{a}}$ is a diffeomorphism by ${\mathcal{B}}$-faithfulness, ${{\operatorname{d}} ( r_{{\mathcal{X}}_{a}} )}_{{\mathcal{X}}_{b}}$ is a linear isomorphism, yielding the differential identity. By Proposition~\ref{prop:differential_kernel_of_relative_state_map_characterizes_compatibility_tangent}, $( {v_a} , {v_b} )$ belongs to the compatibility tangent space if and only if ${{\operatorname{d}} ( r_{{\mathcal{X}}_{b}} )}_{{\mathcal{X}}_{a}} [ {v_a} ] + {{\operatorname{d}} ( r_{{\mathcal{X}}_{a}} )}_{{\mathcal{X}}_{b}} [ {v_b} ] = 0$, that is, if and only if ${v_b} = {{\operatorname{d}} ( {\Phi}_{{\mathring{\mathcal{X}}}_{c}} )}_{{\mathcal{X}}_{a}} [ {v_a} ]$, yielding the graph identity. Under the canonical identification ${\operatorname{T}} ( {\mathcal{A}} \times {\mathcal{B}} ) \simeq {\operatorname{T}} {\mathcal{A}} \times {\operatorname{T}} {\mathcal{B}}$, collecting these graphs gives the tangent bundle identity. The ${\mathcal{A}}$-faithful case follows analogously, giving the graphs and ${{\operatorname{d}} ( {\Psi}_{{\mathring{\mathcal{X}}}_{c}} )}_{{\mathcal{X}}_{b}} = - ( {{\operatorname{d}} ( r_{{\mathcal{X}}_{b}} )}_{{\mathcal{X}}_{a}} )^{-1} \circ {{\operatorname{d}} ( r_{{\mathcal{X}}_{a}} )}_{{\mathcal{X}}_{b}}$.
    \end{proof}
    
    \begin{corollary}[Bi-faithfulness induces inverse compatibility maps and inverse differentials]
    \label{coro:bi_faithfulness_induces_inverse_compatibility_maps_and_diff}
        Let $( r , {{\mathring{\mathcal{X}}}_{c}} )$ be a pointed relative state map (Definition~\ref{def:pointed_relative_state_map_and_compatibility_set}) with $r$ bi-faithful (Definition~\ref{def:faithful_relative_state_map}). The compatibility maps ${\Psi}_{{\mathring{\mathcal{X}}}_{c}} : {\mathcal{B}} \to {\mathcal{A}}$ and ${\Phi}_{{\mathring{\mathcal{X}}}_{c}} : {\mathcal{A}} \to {\mathcal{B}}$ under $( r , {{\mathring{\mathcal{X}}}_{c}} )$ (Theorem~\ref{thm:faithfulness_induces_reciprocal_map_compatibility_graph}), and their differentials ${{\operatorname{d}} ( {\Psi}_{{\mathring{\mathcal{X}}}_{c}} )}_{{\mathcal{X}}_{b}} : {\operatorname{T}}_{{\mathcal{X}}_{b}} {\mathcal{B}} \to {\operatorname{T}}_{{\mathcal{X}}_{a}} {\mathcal{A}}$ and ${{\operatorname{d}} ( {\Phi}_{{\mathring{\mathcal{X}}}_{c}} )}_{{\mathcal{X}}_{a}} : {\operatorname{T}}_{{\mathcal{X}}_{a}} {\mathcal{A}} \to {\operatorname{T}}_{{\mathcal{X}}_{b}} {\mathcal{B}}$ at each compatible pair $( {{\mathcal{X}}_{a}} , {{\mathcal{X}}_{b}} ) \in {{\mathcal{P}}_{r}} ( {{\mathring{\mathcal{X}}}_{c}} )$ (Proposition~\ref{prop:differential_of_compatibility_map_characterizes_compatibility_tangent}), are inverse diffeomorphisms and inverse linear isomorphisms, respectively.
    \end{corollary}
    \begin{proof}
        For each ${{\mathcal{X}}_{a}} \in {\mathcal{A}}$, both pairs $( {{\mathcal{X}}_{a}} , {\Phi}_{{\mathring{\mathcal{X}}}_{c}} ( {{\mathcal{X}}_{a}} ) )$ and $( {\Psi}_{{\mathring{\mathcal{X}}}_{c}} ( {\Phi}_{{\mathring{\mathcal{X}}}_{c}} ( {{\mathcal{X}}_{a}} ) ) , {\Phi}_{{\mathring{\mathcal{X}}}_{c}} ( {{\mathcal{X}}_{a}} ) )$ are compatible by Theorem~\ref{thm:faithfulness_induces_reciprocal_map_compatibility_graph}. As $r_{{\Phi}_{{\mathring{\mathcal{X}}}_{c}} ( {{\mathcal{X}}_{a}} )} : {\mathcal{A}} \to {\mathcal{C}}$ is injective by ${\mathcal{A}}$-faithfulness, ${\Psi}_{{\mathring{\mathcal{X}}}_{c}} ( {\Phi}_{{\mathring{\mathcal{X}}}_{c}} ( {{\mathcal{X}}_{a}} ) ) = {{\mathcal{X}}_{a}}$. The identity ${\Phi}_{{\mathring{\mathcal{X}}}_{c}} ( {\Psi}_{{\mathring{\mathcal{X}}}_{c}} ( {{\mathcal{X}}_{b}} ) ) = {{\mathcal{X}}_{b}}$ is analogous. Smoothness follows from Theorem~\ref{thm:faithfulness_induces_reciprocal_map_compatibility_graph}; hence ${\Psi}_{{\mathring{\mathcal{X}}}_{c}} = {\Phi}_{{\mathring{\mathcal{X}}}_{c}}^{-1}$. By Proposition~\ref{prop:differential_of_compatibility_map_characterizes_compatibility_tangent}, the differential identity is the chain rule applied to ${\Psi}_{{\mathring{\mathcal{X}}}_{c}} \circ {\Phi}_{{\mathring{\mathcal{X}}}_{c}} = {\operatorname{id}}_{\mathcal{A}}$ and ${\Phi}_{{\mathring{\mathcal{X}}}_{c}} \circ {\Psi}_{{\mathring{\mathcal{X}}}_{c}} = {\operatorname{id}}_{\mathcal{B}}$; consequently, ${{\operatorname{d}} ( {\Psi}_{{\mathring{\mathcal{X}}}_{c}} )}_{{\mathcal{X}}_{b}} = {( {{\operatorname{d}} ( {\Phi}_{{\mathring{\mathcal{X}}}_{c}} )}_{{\mathcal{X}}_{a}} )}^{-1}$.
    \end{proof}
    
Compatibility sets encode intrinsic relative geometry: their partition of ${\mathcal{A}} \times {\mathcal{B}}$ determines which paired states are indistinguishable and which remain distinguishable; in other words, it specifies which relative information is ultimately perceived.

    \begin{theorem}[Compatibility partitions characterize relative state map factorization]
    \label{thm:compatibility_partitions_characterize_relative_state_map_factorization}
        Let $r : {\mathcal{A}} \times {\mathcal{B}} \to {\mathcal{C}}$ and ${\bar{r}} : {\mathcal{A}} \times {\mathcal{B}} \to {\bar{\mathcal{C}}}$ be relative state maps (Definition~\ref{def:relative_state_map}), onto their effective relative state spaces (Remark~\ref{rem:effective_codomain_C}), with compatibility sets ${{\mathcal{P}}_{r}} ( {{\mathcal{X}}_{c}} ) , {{\mathcal{X}}_{c}} \in {\mathcal{C}}$, and ${{\mathcal{P}}_{\bar{r}}} ( {{\mathcal{X}}_{\bar{c}}} ) , {{\mathcal{X}}_{\bar{c}}} \in {\bar{\mathcal{C}}}$ (Definition~\ref{def:pointed_relative_state_map_and_compatibility_set}), and compatibility partitions ${{\mathfrak{P}}_{r}}$ and ${{\mathfrak{P}}_{\bar{r}}}$ (Definition~\ref{def:compatibility_partition}). Then
        \begin{enumerate}[label={\textup{(\roman*)}}]
            \item there exists a {\emph{smooth factorization}} ${\bar{r}} = q \circ r$ with {\emph{factor}} $q : {\mathcal{C}} \to {\bar{\mathcal{C}}}$ if and only if ${\bar{r}} ( {{\mathcal{P}}_{r}} ( {{\mathcal{X}}_{c}} ) )$ is a singleton for all ${{\mathcal{X}}_{c}} \in {\mathcal{C}}$, equivalently, ${{\mathfrak{P}}_{r}} \preceq {{\mathfrak{P}}_{\bar{r}}}$. That is, each compatibility set of ${\bar{r}}$ is a union of corresponding compatibility sets of $r$:
            \begin{equation*}
                {{\mathcal{P}}_{\bar{r}}} \left( {{\mathcal{X}}_{\bar{c}}} \right) = \bigcup_{ q \left( {{\mathcal{X}}_{c}} \right) = {{\mathcal{X}}_{\bar{c}}} } {{\mathcal{P}}_{r}} \left( {{\mathcal{X}}_{c}} \right) , \quad \text{for all } {{\mathcal{X}}_{\bar{c}}} \in {\bar{\mathcal{C}}} ;
            \end{equation*}
            and $q$ is then unique and is a surjective submersion;
            
            \item $q$ in~\textup{(i)} is a diffeomorphism if and only if $r ( {{\mathcal{P}}_{\bar{r}}} ( {{\mathcal{X}}_{\bar{c}}} ) )$ is a singleton for all ${{\mathcal{X}}_{\bar{c}}} \in {\bar{\mathcal{C}}}$, equivalently, ${{\mathfrak{P}}_{r}} = {{\mathfrak{P}}_{\bar{r}}}$. That is, each compatibility set of ${\bar{r}}$ is a single corresponding compatibility set of $r$ (and vice versa):
            \begin{equation*}
                {{\mathcal{P}}_{\bar{r}}} \left( {{\mathcal{X}}_{\bar{c}}} \right) = {{\mathcal{P}}_{r}} \left( q^{-1} \left( {{\mathcal{X}}_{\bar{c}}} \right) \right) , \quad \text{for all } {{\mathcal{X}}_{\bar{c}}} \in {\bar{\mathcal{C}}} ;
            \end{equation*}
            
            \item for each smooth map $q : {\mathcal{C}} \to {\bar{\mathcal{C}}}$, the composition $q \circ r$ is a relative state map if and only if $q$ is a submersion, equivalently, $q \circ r$ is a submersion; and its effective relative state space is then ${\operatorname{im} q}$, with ${{\mathfrak{P}}_{r}} \preceq {{\mathfrak{P}}_{q \circ r}}$;
            
            \item for each smooth map $h : {\mathcal{A}} \times {\mathcal{B}} \to {\mathcal{M}}$, not necessarily a relative state map, there exists a unique smooth map $q : {\mathcal{C}} \to {\mathcal{M}}$ such that $h = q \circ r$ if and only if $h ( {{\mathcal{P}}_{r}} ( {{\mathcal{X}}_{c}} ) )$ is a singleton for all ${{\mathcal{X}}_{c}} \in {\mathcal{C}}$, equivalently, ${{\mathfrak{P}}_{r}} \preceq {{\mathfrak{P}}_{h}}$.
        \end{enumerate}
    \end{theorem}
    \begin{proof}
        \textup{(i)} Under ${\bar{r}} = q \circ r$, ${\bar{r}} ( {{\mathcal{P}}_{r}} ( {{\mathcal{X}}_{c}} ) ) = q ( \{ {{\mathcal{X}}_{c}} \} )$, giving refinement. Conversely, refinement makes ${\bar{r}}$ constant on each compatibility set, so $\{ q ( {{\mathcal{X}}_{c}} ) \} \coloneqq {\bar{r}} ( {{\mathcal{P}}_{r}} ( {{\mathcal{X}}_{c}} ) )$ defines $q$ with ${\bar{r}} = q \circ r$, unique as $r$ is onto. Smooth local sections ${\sigma}$ of the surjective submersion $r$ (Lemma~\ref{lem:compatibility_set_submanifold}) give locally $q = {\bar{r}} \circ {\sigma}$, so $q$ is smooth. It is a submersion as ${{\operatorname{d}} {\bar{r}}} = {{\operatorname{d}} q} \circ {{\operatorname{d}} r}$ is surjective and $r$ is onto, and is onto since ${\bar{r}}$ is. Taking fibers gives the union identity.
        \textup{(ii)} Under~\textup{(i)}, $r ( {{\mathcal{P}}_{\bar{r}}} ( {{\mathcal{X}}_{\bar{c}}} ) ) = q^{-1} ( \{ {{\mathcal{X}}_{\bar{c}}} \} )$ as $r$ is onto. Since $q$ is onto, the singleton condition is equivalent to injectivity of $q$, and to coincidence by the union identity. A bijective submersion is a diffeomorphism, giving the stated fiber identity.
        \textup{(iii)} If $q$ is a submersion, the partial maps of $q \circ r$ are submersion compositions. Conversely, if $q \circ r$ is a relative state map, or merely a submersion, then $q$ is a submersion as in~\textup{(i)}. ${\operatorname{im}} ( q \circ r ) = q ( {\mathcal{C}} )$ as $r$ is onto, and~\textup{(i)} gives refinement.
        \textup{(iv)} The construction of $q$ then follows~\textup{(i)}.
    \end{proof}
    
    \begin{proposition}[Same-side faithfulness precludes strict refinement]
    \label{prop:same_side_faithfulness_precludes_strict_refinement}
        Let $r : {\mathcal{A}} \times {\mathcal{B}} \to {\mathcal{C}}$ and ${\bar{r}} : {\mathcal{A}} \times {\mathcal{B}} \to {\bar{\mathcal{C}}}$ be relative state maps (Definition~\ref{def:relative_state_map}) with $r$ and ${\bar{r}}$ both ${\mathcal{A}}$-faithful or both ${\mathcal{B}}$-faithful (Definition~\ref{def:faithful_relative_state_map}), with compatibility partitions ${{\mathfrak{P}}_{r}}$ and ${{\mathfrak{P}}_{\bar{r}}}$ (Definition~\ref{def:compatibility_partition}). Then ${{\mathfrak{P}}_{r}}$ and ${{\mathfrak{P}}_{\bar{r}}}$ are coincident, that is, ${{\mathfrak{P}}_{r}} = {{\mathfrak{P}}_{\bar{r}}}$, if and only if ${\bar{r}} ( {{\mathcal{P}}_{r}} ( {{\mathcal{X}}_{c}} ) )$ is a singleton for all ${{\mathcal{X}}_{c}} \in {\mathcal{C}}$ (or $r ( {{\mathcal{P}}_{\bar{r}}} ( {{\mathcal{X}}_{\bar{c}}} ) )$ is a singleton for all ${{\mathcal{X}}_{\bar{c}}} \in {\bar{\mathcal{C}}}$), equivalently, ${{\mathfrak{P}}_{r}} \preceq {{\mathfrak{P}}_{\bar{r}}}$ (or ${{\mathfrak{P}}_{r}} \succeq {{\mathfrak{P}}_{\bar{r}}}$); and then there exists a unique diffeomorphism $q : {\mathcal{C}} \to {\bar{\mathcal{C}}}$ such that ${\bar{r}} = q \circ r$ (Theorem~\ref{thm:compatibility_partitions_characterize_relative_state_map_factorization}). That is, ${{\mathfrak{P}}_{r}}$ and ${{\mathfrak{P}}_{\bar{r}}}$ can only be coincident or incomparable; there is no strict refinement.
    \end{proposition}
    \begin{proof}
        The proof is given for the ${\mathcal{B}}$-faithful case; the ${\mathcal{A}}$-faithful case is analogous.
        {\emph{Necessity}}. Coincidence gives both singleton conditions.
        {\emph{Sufficiency}}. By Theorem~\ref{thm:compatibility_partitions_characterize_relative_state_map_factorization}, for each ${{\mathcal{X}}_{a}} \in {\mathcal{A}}$, ${\bar{r}}_{{\mathcal{X}}_{a}} = q \circ r_{{\mathcal{X}}_{a}}$, so $q = {\bar{r}}_{{\mathcal{X}}_{a}} \circ r_{{\mathcal{X}}_{a}}^{-1}$ is a diffeomorphism, giving coincidence. Interchanging $r$ and ${\bar{r}}$ excludes strict refinement.
        {\emph{Uniqueness}}. Surjectivity of $r$ determines $q$.
    \end{proof}
    
    \begin{remark}[Compatibility Partition and Relative Information]
    \label{rem:compatibility_partition_and_relative_info}
        Theorem~\ref{thm:compatibility_partitions_characterize_relative_state_map_factorization} shows that a factorization ${\bar{r}} = q \circ r$ cannot generate new distinctions: a noninjective factor induces a strict coarsening of the compatibility partition and merges compatibility sets, while a diffeomorphic factor preserves the compatibility partition and is merely a reparameterization. Yet, nonfactorization means that some paired states have the same $r$-value but different ${\bar{r}}$-values; thus, no function of $r$ alone can recover ${\bar{r}}$ globally. The obstruction is the relative information discarded by $r$, not its parameterization. Bidirectional nonfactorization makes the compatibility partitions incomparable: each relative state map retains some relative information discarded by the other. Changing the compatibility partition alters what the relative state map encodes and what information it retains, not only how it is expressed.
    \end{remark}
    
Hence, the compatibility partition ${{\mathfrak{P}}_{r}}$ records relative indistinguishability and represents relative comparison itself, while $r$ is merely its parameterization by ${\operatorname{im} r}$: relative state maps here, symmetries and paired kinematics below, are compatible with and descend to ${\operatorname{im} r}$ exactly when they respect ${{\mathfrak{P}}_{r}}$.
\subsection{Equivariant Relative State Maps}
\label{subsec:eqrsm}

Symmetry plays a constructive role, coherently transporting relative states with their tangent and compatibility structures.

    \begin{definition}[Equivariant Relative State Map]
    \label{def:equivariant_relative_state_map}
        Let ${\mathrm{G}}$ be a Lie group with smooth actions ${\alpha} : {\mathrm{G}} \times {\mathcal{A}} \to {\mathcal{A}}$, ${\beta} : {\mathrm{G}} \times {\mathcal{B}} \to {\mathcal{B}}$, and ${\gamma} : {\mathrm{G}} \times {\mathcal{C}} \to {\mathcal{C}}$. A relative state map $r : {\mathcal{A}} \times {\mathcal{B}} \to {\mathcal{C}}$ (Definition~\ref{def:relative_state_map}) is termed {\emph{equivariant}} under $( {\alpha} , {\beta} , {\gamma} )$ if
        \begin{equation}
        \label{eq:equivariant_relative_state_map}
            r \circ {{\delta}_{\mathrm{X}}} = {{\gamma}_{\mathrm{X}}} \circ r , \quad \text{for all } {\mathrm{X}} \in {\mathrm{G}} ,
        \end{equation}
        where ${{\delta}_{\mathrm{X}}} \coloneqq {{\alpha}_{\mathrm{X}}} \times {{\beta}_{\mathrm{X}}}$ is the diagonal action of ${\alpha}$ and ${\beta}$; $r$ is termed {\emph{invariant}} under $( {\alpha} , {\beta} )$ if $r \circ {{\delta}_{\mathrm{X}}} = r$ for all ${\mathrm{X}} \in {\mathrm{G}}$, equivalently, if \eqref{eq:equivariant_relative_state_map} holds with ${\gamma}$ trivial on the right side.
    \end{definition}
    
    \begin{lemma}[Equivariance transports compatibility set and preserves compatibility partition]
    \label{lem:equivariance_transports_compatibility_set_and_preserves_compatibility_partition}
        Let $( r , {{\mathring{\mathcal{X}}}_{c}} )$ be a pointed relative state map (Definition~\ref{def:pointed_relative_state_map_and_compatibility_set}) with the compatibility partition ${{\mathfrak{P}}_{r}}$ (Definition~\ref{def:compatibility_partition}) and with $r$ equivariant under $( {\alpha} , {\beta} , {\gamma} )$ (Definition~\ref{def:equivariant_relative_state_map}). For each ${\mathrm{X}} \in {\mathrm{G}}$, ${\gamma}_{\mathrm{X}} ( {\operatorname{im} r} ) = {\operatorname{im} r}$, and $( r , {\gamma}_{\mathrm{X}} ( {{\mathring{\mathcal{X}}}_{c}} ) )$ is again a pointed relative state map, termed the {\emph{transported pointed relative state map}}, with the {\emph{transported base point}} ${\gamma}_{\mathrm{X}} ( {{\mathring{\mathcal{X}}}_{c}} )$ and the {\emph{transported compatibility set}} ${{\mathcal{P}}_{r}} ( {\gamma}_{\mathrm{X}} ( {{\mathring{\mathcal{X}}}_{c}} ) ) = {\delta}_{\mathrm{X}} ( {{\mathcal{P}}_{r}} ( {{\mathring{\mathcal{X}}}_{c}} ) )$. Moreover, ${{\mathcal{P}}_{r}} ( {{\mathring{\mathcal{X}}}_{c}} )$ is preserved exactly by ${\operatorname{Stab}_{\gamma}} ( {{\mathring{\mathcal{X}}}_{c}} )$, that is, ${\delta}_{\mathrm{X}} ( {{\mathcal{P}}_{r}} ( {{\mathring{\mathcal{X}}}_{c}} ) ) = {{\mathcal{P}}_{r}} ( {{\mathring{\mathcal{X}}}_{c}} )$ if and only if ${\mathrm{X}} \in {\operatorname{Stab}_{\gamma}} ( {{\mathring{\mathcal{X}}}_{c}} )$; if ${\operatorname{Stab}_{\gamma}} ( {{\mathring{\mathcal{X}}}_{c}} ) = {\mathrm{G}}$, then ${{\mathcal{P}}_{r}} ( {{\mathring{\mathcal{X}}}_{c}} )$ is an invariant embedded submanifold of ${\mathcal{A}} \times {\mathcal{B}}$ under ${\delta}$ (Lemma~\ref{lem:compatibility_set_submanifold}), including the invariant case. Furthermore, ${{\mathfrak{P}}_{r}}$ is preserved by ${\mathrm{G}}$, that is, ${\delta}_{\mathrm{X}} ( {{\mathfrak{P}}_{r}} ) = {{\mathfrak{P}}_{r}}$ for all ${\mathrm{X}} \in {\mathrm{G}}$, where ${\delta}_{\mathrm{X}} ( {{\mathfrak{P}}_{r}} ) \coloneqq \{ {\delta}_{\mathrm{X}} ( {\mathcal{P}} ) \mid {\mathcal{P}} \in {{\mathfrak{P}}_{r}} \}$ is the elementwise image.
    \end{lemma}
    \begin{proof}
        Let $( {{\mathcal{X}}_{a}} , {{\mathcal{X}}_{b}} ) \in {{\mathcal{P}}_{r}} ( {{\mathring{\mathcal{X}}}_{c}} )$. By Definition~\ref{def:equivariant_relative_state_map}, equivariance gives $r ( {\delta}_{\mathrm{X}} ( {{\mathcal{X}}_{a}} , {{\mathcal{X}}_{b}} ) ) = {\gamma}_{\mathrm{X}} ( r ( {{\mathcal{X}}_{a}} , {{\mathcal{X}}_{b}} ) ) = {\gamma}_{\mathrm{X}} ( {{\mathring{\mathcal{X}}}_{c}} ) \in {\operatorname{im} r}$, so ${\delta}_{\mathrm{X}} ( {{\mathcal{P}}_{r}} ( {{\mathring{\mathcal{X}}}_{c}} ) ) \subseteq {{\mathcal{P}}_{r}} ( {\gamma}_{\mathrm{X}} ( {{\mathring{\mathcal{X}}}_{c}} ) )$. Applying the same inclusion to ${{\mathrm{X}}^{-1}}$ and ${\gamma}_{\mathrm{X}} ( {{\mathring{\mathcal{X}}}_{c}} )$, using ${\gamma}_{{\mathrm{X}}^{-1}} ( {\gamma}_{\mathrm{X}} ( {{\mathring{\mathcal{X}}}_{c}} ) ) = {{\mathring{\mathcal{X}}}_{c}}$, gives ${\delta}_{{\mathrm{X}}^{-1}} ( {{\mathcal{P}}_{r}} ( {\gamma}_{\mathrm{X}} ( {{\mathring{\mathcal{X}}}_{c}} ) ) ) \subseteq {{\mathcal{P}}_{r}} ( {{\mathring{\mathcal{X}}}_{c}} )$; applying ${\delta}_{\mathrm{X}}$ and the action axioms yields the reverse inclusion. Surjectivity of ${\delta}_{\mathrm{X}}$ also gives ${\gamma}_{\mathrm{X}} ( {\operatorname{im} r} ) = {\operatorname{im} r}$. For ${\mathrm{X}} \in {\operatorname{Stab}_{\gamma}} ( {{\mathring{\mathcal{X}}}_{c}} )$, the transport reduces to ${\delta}_{\mathrm{X}} ( {{\mathcal{P}}_{r}} ( {{\mathring{\mathcal{X}}}_{c}} ) ) = {{\mathcal{P}}_{r}} ( {{\mathring{\mathcal{X}}}_{c}} )$; ${\operatorname{Stab}_{\gamma}} ( {{\mathring{\mathcal{X}}}_{c}} ) = {\mathrm{G}}$ covers the invariant case. Varying the relative state yields the partition identity. By nonemptiness, the compatibility set is preserved setwise iff its corresponding relative state is preserved.
    \end{proof}

    \begin{proposition}[Equivariance transports compatibility tangent space and preserves compatibility tangent bundle]
    \label{prop:equivariance_transports_compatibility_tangent_space_and_preserves_compatibility_tangent_bundle}
        Let $( r , {{\mathring{\mathcal{X}}}_{c}} )$ be a pointed relative state map (Definition~\ref{def:pointed_relative_state_map_and_compatibility_set}) with $r$ equivariant under $( {\alpha} , {\beta} , {\gamma} )$ (Definition~\ref{def:equivariant_relative_state_map}). For each ${\mathrm{X}} \in {\mathrm{G}}$ and each compatible pair $( {{\mathcal{X}}_{a}} , {{\mathcal{X}}_{b}} ) \in {{\mathcal{P}}_{r}} ( {{\mathring{\mathcal{X}}}_{c}} )$, the {\emph{transported compatibility tangent space}} under $( r , {\gamma}_{\mathrm{X}} ( {{\mathring{\mathcal{X}}}_{c}} ) )$ (Lemma~\ref{lem:equivariance_transports_compatibility_set_and_preserves_compatibility_partition}) at ${\delta}_{\mathrm{X}} ( {{\mathcal{X}}_{a}} , {{\mathcal{X}}_{b}} )$ (Proposition~\ref{prop:differential_kernel_of_relative_state_map_characterizes_compatibility_tangent}) is given by
        \begin{equation}
            \ker {{\operatorname{d}} r}_{{\delta}_{\mathrm{X}} \left( {{\mathcal{X}}_{a}} , {{\mathcal{X}}_{b}} \right)} = {{\operatorname{d}} \left( {\delta}_{\mathrm{X}} \right)}_{\left( {{\mathcal{X}}_{a}} , {{\mathcal{X}}_{b}} \right)} \left[ \ker {{\operatorname{d}} r}_{\left( {{\mathcal{X}}_{a}} , {{\mathcal{X}}_{b}} \right)} \right] ;
        \end{equation}
        and the compatibility tangent bundle ${\ker {\operatorname{d}} r}$ is preserved by ${\mathrm{G}}$, that is, ${\operatorname{d}} ( {\delta}_{\mathrm{X}} ) [ {\ker {\operatorname{d}} r} ] = {\ker {\operatorname{d}} r}$ for all ${\mathrm{X}} \in {\mathrm{G}}$; and the pushforward $U \mapsto {\operatorname{d}} ( {\delta}_{\mathrm{X}} ) \circ U \circ {\delta}_{{\mathrm{X}}^{-1}}$ restricts to a Lie algebra automorphism of the vector fields with values in $\ker {\operatorname{d}} r$.
    \end{proposition}
    \begin{proof}
        By Definition~\ref{def:equivariant_relative_state_map}, differentiating $r \circ {\delta}_{\mathrm{X}} = {\gamma}_{\mathrm{X}} \circ r$ at each $( {{\mathcal{X}}_{a}} , {{\mathcal{X}}_{b}} ) \in {\mathcal{A}} \times {\mathcal{B}}$ gives ${{\operatorname{d}} r}_{{\delta}_{\mathrm{X}} ( {{\mathcal{X}}_{a}} , {{\mathcal{X}}_{b}} )} \circ {{\operatorname{d}} ( {\delta}_{\mathrm{X}} )}_{( {{\mathcal{X}}_{a}} , {{\mathcal{X}}_{b}} )} = {{\operatorname{d}} ( {\gamma}_{\mathrm{X}} )}_{r ( {{\mathcal{X}}_{a}} , {{\mathcal{X}}_{b}} )} \circ {{\operatorname{d}} r}_{( {{\mathcal{X}}_{a}} , {{\mathcal{X}}_{b}} )}$. As ${\delta}_{\mathrm{X}}$ and ${\gamma}_{\mathrm{X}}$ are diffeomorphisms, their differentials are isomorphisms. The identity yields one kernel inclusion; applying ${{\mathrm{X}}^{-1}}$ gives the reverse. As the pair is arbitrary, this gives the bundle identity. By Corollary~\ref{coro:compatibility_tangent_bundle_is_involutive}, the vector fields with values in $\ker {\operatorname{d}} r$ form a Lie subalgebra, preserved by the pushforward and its inverse. Naturality of the Lie bracket gives the stated Lie algebra automorphism.
    \end{proof}
    
    \begin{proposition}[Equivariance transports relative-state tangent space and preserves relative-state tangent bundle]
    \label{prop:equivariance_transports_relative_state_tangent_space_and_preserves_relative_state_tangent_bundle}
        Let $( r , {{\mathring{\mathcal{X}}}_{c}} )$ be a pointed relative state map (Definition~\ref{def:pointed_relative_state_map_and_compatibility_set}) with $r$ equivariant under $( {\alpha} , {\beta} , {\gamma} )$ (Definition~\ref{def:equivariant_relative_state_map}). For each ${\mathrm{X}} \in {\mathrm{G}}$ and each compatible pair $( {{\mathcal{X}}_{a}} , {{\mathcal{X}}_{b}} ) \in {{\mathcal{P}}_{r}} ( {{\mathring{\mathcal{X}}}_{c}} )$, the {\emph{transported relative-state tangent space}} under $( r , {\gamma}_{\mathrm{X}} ( {{\mathring{\mathcal{X}}}_{c}} ) )$ (Lemma~\ref{lem:equivariance_transports_compatibility_set_and_preserves_compatibility_partition}) at ${\gamma}_{\mathrm{X}} ( {{\mathring{\mathcal{X}}}_{c}} )$ (Proposition~\ref{prop:quotient_by_compatibility_tangent_space_characterizes_relative_state_tangent}) is given by
        \begin{equation}
            {{\operatorname{T}}_{{\gamma}_{\mathrm{X}} \left( {{\mathring{\mathcal{X}}}_{c}} \right)}} {\mathcal{C}} = {{\operatorname{d}} \left( {\gamma}_{\mathrm{X}} \right)}_{{\mathring{\mathcal{X}}}_{c}} \left[ {{\operatorname{T}}_{{\mathring{\mathcal{X}}}_{c}}} {\mathcal{C}} \right] \simeq {\frac{{{\operatorname{T}}_{{\delta}_{\mathrm{X}} \left( {{\mathcal{X}}_{a}} , {{\mathcal{X}}_{b}} \right)}} \left( {\mathcal{A}} \times {\mathcal{B}} \right)}{{{\operatorname{T}}_{{\delta}_{\mathrm{X}} \left( {{\mathcal{X}}_{a}} , {{\mathcal{X}}_{b}} \right)}} {{\mathcal{P}}_{r}} \left( {\gamma}_{\mathrm{X}} \left( {{\mathring{\mathcal{X}}}_{c}} \right) \right)}} ,
        \end{equation}
        where the transport of quotients induced by ${{\operatorname{d}} ( {\delta}_{\mathrm{X}} )}_{( {{\mathcal{X}}_{a}} , {{\mathcal{X}}_{b}} )}$ is identified with ${{\operatorname{d}} ( {\gamma}_{\mathrm{X}} )}_{{\mathring{\mathcal{X}}}_{c}}$ under Proposition~\ref{prop:quotient_by_compatibility_tangent_space_characterizes_relative_state_tangent}; and the relative-state tangent bundle ${\operatorname{T}} ( {\operatorname{im} r} )$ is preserved by ${\mathrm{G}}$, that is, ${\operatorname{d}} ( {\gamma}_{\mathrm{X}} ) [ {\operatorname{T}} ( {\operatorname{im} r} ) ] = {\operatorname{T}} ( {\operatorname{im} r} )$ for all ${\mathrm{X}} \in {\mathrm{G}}$.
    \end{proposition}
    \begin{proof}
        By Proposition~\ref{prop:equivariance_transports_compatibility_tangent_space_and_preserves_compatibility_tangent_bundle}, ${{\operatorname{d}} ( {\delta}_{\mathrm{X}} )}_{( {{\mathcal{X}}_{a}} , {{\mathcal{X}}_{b}} )}$ descends to an isomorphism of the quotient spaces. Differentiating $r \circ {\delta}_{\mathrm{X}} = {\gamma}_{\mathrm{X}} \circ r$ identifies this quotient isomorphism with ${{\operatorname{d}} ( {\gamma}_{\mathrm{X}} )}_{{\mathring{\mathcal{X}}}_{c}}$, and Proposition~\ref{prop:quotient_by_compatibility_tangent_space_characterizes_relative_state_tangent} gives the tangent identity. As $r$ is a submersion, ${\operatorname{d}} r [ {\operatorname{T}} ( {\mathcal{A}} \times {\mathcal{B}} ) ] = {\operatorname{T}} ( {\operatorname{im} r} )$; the same differential identity and bijectivity of ${\operatorname{d}} ( {\delta}_{\mathrm{X}} )$ give the bundle identity.
    \end{proof}
    
    \begin{proposition}[Equivariance transports compatibility map and compatibility graph]
    \label{prop:equivariance_transports_compatibility_map_and_compatibility_graph}
        Let $( r , {{\mathring{\mathcal{X}}}_{c}} )$ be a pointed relative state map (Definition~\ref{def:pointed_relative_state_map_and_compatibility_set}) with $r$ ${\mathcal{B}}$-faithful (Definition~\ref{def:faithful_relative_state_map}) and equivariant under $( {\alpha} , {\beta} , {\gamma} )$ (Definition~\ref{def:equivariant_relative_state_map}). The reciprocal map ${\Phi} : {\mathcal{A}} \times {\mathcal{C}} \to {\mathcal{B}}$ (Theorem~\ref{thm:faithfulness_induces_reciprocal_map_compatibility_graph}) is an equivariant relative state map under $( {\alpha} , {\gamma} , {\beta} )$, that is,
        \begin{equation}
            {\Phi} \circ \left( {\alpha}_{\mathrm{X}} \times {\gamma}_{\mathrm{X}} \right) = {\beta}_{\mathrm{X}} \circ {\Phi} , \quad \text{for all } {\mathrm{X}} \in {\mathrm{G}} .
        \end{equation}
        For each ${\mathrm{X}} \in {\mathrm{G}}$, the {\emph{transported compatibility map}} from ${\mathcal{A}}$ to ${\mathcal{B}}$ under $( r , {\gamma}_{\mathrm{X}} ( {{\mathring{\mathcal{X}}}_{c}} ) )$ (Lemma~\ref{lem:equivariance_transports_compatibility_set_and_preserves_compatibility_partition}) is given by
        \begin{equation}
            {\Phi}_{{\gamma}_{\mathrm{X}} \left( {{\mathring{\mathcal{X}}}_{c}} \right)} = {\beta}_{\mathrm{X}} \circ {\Phi}_{{\mathring{\mathcal{X}}}_{c}} \circ {\alpha}_{{\mathrm{X}}^{-1}} ;
        \end{equation}
        the {\emph{transported compatibility graph}} under $( r , {\gamma}_{\mathrm{X}} ( {{\mathring{\mathcal{X}}}_{c}} ) )$ is given by ${\operatorname{graph}} ( {\Phi}_{{\gamma}_{\mathrm{X}} ( {{\mathring{\mathcal{X}}}_{c}} )} ) = {\delta}_{\mathrm{X}} ( {\operatorname{graph}} ( {\Phi}_{{\mathring{\mathcal{X}}}_{c}} ) )$. Moreover, ${\Phi}_{{\mathring{\mathcal{X}}}_{c}}$ is ${\operatorname{Stab}_{\gamma}} ( {{\mathring{\mathcal{X}}}_{c}} )$-equivariant, that is, ${\Phi}_{{\mathring{\mathcal{X}}}_{c}} \circ {\alpha}_{\mathrm{X}} = {\beta}_{\mathrm{X}} \circ {\Phi}_{{\mathring{\mathcal{X}}}_{c}}$ for all ${\mathrm{X}} \in {\operatorname{Stab}_{\gamma}} ( {{\mathring{\mathcal{X}}}_{c}} )$; if ${\operatorname{Stab}_{\gamma}} ( {{\mathring{\mathcal{X}}}_{c}} ) = {\mathrm{G}}$, then ${\Phi}_{{\mathring{\mathcal{X}}}_{c}}$ is equivariant under $( {\alpha} , {\beta} )$, including the invariant case. The ${\mathcal{A}}$-faithful case is analogous, yielding ${\Psi} \circ ( {\beta}_{\mathrm{X}} \times {\gamma}_{\mathrm{X}} ) = {\alpha}_{\mathrm{X}} \circ {\Psi}$ for all ${\mathrm{X}} \in {\mathrm{G}}$ and ${\Psi}_{{\gamma}_{\mathrm{X}} ( {{\mathring{\mathcal{X}}}_{c}} )} = {\alpha}_{\mathrm{X}} \circ {\Psi}_{{\mathring{\mathcal{X}}}_{c}} \circ {\beta}_{{\mathrm{X}}^{-1}}$.
    \end{proposition}
    \begin{proof}
        By Theorem~\ref{thm:faithfulness_induces_reciprocal_map_compatibility_graph}, equivariance and the reciprocal identity give $r ( {\alpha}_{\mathrm{X}} ( {{\mathcal{X}}_{a}} ) , {\beta}_{\mathrm{X}} ( {\Phi} ( {{\mathcal{X}}_{a}} , {{\mathcal{X}}_{c}} ) ) ) = {\gamma}_{\mathrm{X}} ( {{\mathcal{X}}_{c}} )$. Uniqueness in Theorem~\ref{thm:faithfulness_induces_reciprocal_map_compatibility_graph} thus gives ${\Phi} ( {\alpha}_{\mathrm{X}} ( {{\mathcal{X}}_{a}} ) , {\gamma}_{\mathrm{X}} ( {{\mathcal{X}}_{c}} ) ) = {\beta}_{\mathrm{X}} ( {\Phi} ( {{\mathcal{X}}_{a}} , {{\mathcal{X}}_{c}} ) )$. Setting ${{\mathcal{X}}_{c}} = {{\mathring{\mathcal{X}}}_{c}}$ gives ${\Phi}_{{\gamma}_{\mathrm{X}} ( {{\mathring{\mathcal{X}}}_{c}} )} ( {\alpha}_{\mathrm{X}} ( {{\mathcal{X}}_{a}} ) ) = {\beta}_{\mathrm{X}} ( {\Phi}_{{\mathring{\mathcal{X}}}_{c}} ( {{\mathcal{X}}_{a}} ) )$ for all ${{\mathcal{X}}_{a}} \in {\mathcal{A}}$; substituting ${\alpha}_{{\mathrm{X}}^{-1}}$ gives the transported compatibility map, and taking graphs gives the transported compatibility graph by Lemma~\ref{lem:equivariance_transports_compatibility_set_and_preserves_compatibility_partition}. For ${\mathrm{X}} \in {\operatorname{Stab}_{\gamma}} ( {{\mathring{\mathcal{X}}}_{c}} )$, ${\Phi}_{{\mathring{\mathcal{X}}}_{c}} \circ {\alpha}_{\mathrm{X}} = {\beta}_{\mathrm{X}} \circ {\Phi}_{{\mathring{\mathcal{X}}}_{c}}$; if ${{\mathring{\mathcal{X}}}_{c}}$ is fixed by ${\gamma}$, then ${\operatorname{Stab}_{\gamma}} ( {{\mathring{\mathcal{X}}}_{c}} ) = {\mathrm{G}}$, covering the invariant case. The ${\mathcal{A}}$-faithful case follows analogously, giving ${\Psi} \circ ( {\beta}_{\mathrm{X}} \times {\gamma}_{\mathrm{X}} ) = {\alpha}_{\mathrm{X}} \circ {\Psi}$ for all ${\mathrm{X}} \in {\mathrm{G}}$ and ${\Psi}_{{\gamma}_{\mathrm{X}} ( {{\mathring{\mathcal{X}}}_{c}} )} = {\alpha}_{\mathrm{X}} \circ {\Psi}_{{\mathring{\mathcal{X}}}_{c}} \circ {\beta}_{{\mathrm{X}}^{-1}}$.
    \end{proof}

    \begin{corollary}[Equivariance transports differential of compatibility map and its graph]
    \label{coro:equivariance_transports_differential_of_compatibility_map_and_its_graph}
        Let $( r , {{\mathring{\mathcal{X}}}_{c}} )$ be a pointed relative state map (Definition~\ref{def:pointed_relative_state_map_and_compatibility_set}) with $r$ ${\mathcal{B}}$-faithful (Definition~\ref{def:faithful_relative_state_map}) and equivariant under $( {\alpha} , {\beta} , {\gamma} )$ (Definition~\ref{def:equivariant_relative_state_map}). For each ${\mathrm{X}} \in {\mathrm{G}}$ and each compatible pair $( {{\mathcal{X}}_{a}} , {{\mathcal{X}}_{b}} ) \in {{\mathcal{P}}_{r}} ( {{\mathring{\mathcal{X}}}_{c}} )$, the {\emph{transported graph}} of the differential of the compatibility map ${\Phi}_{{\gamma}_{\mathrm{X}} ( {{\mathring{\mathcal{X}}}_{c}} )}$ at ${{\alpha}_{\mathrm{X}} ( {{\mathcal{X}}_{a}} )}$ (Proposition~\ref{prop:differential_of_compatibility_map_characterizes_compatibility_tangent}) is given by
        \begin{equation*}
        \begin{aligned}
            &{\operatorname{graph}} \left( {{\operatorname{d}} \left( {\Phi}_{{\gamma}_{\mathrm{X}} \left( {{\mathring{\mathcal{X}}}_{c}} \right)} \right)}_{{\alpha}_{\mathrm{X}} \left( {{\mathcal{X}}_{a}} \right)} \right) \\
            &\quad \quad \quad \quad = {{\operatorname{d}} \left( {\delta}_{\mathrm{X}} \right)}_{\left( {{\mathcal{X}}_{a}} , {{\mathcal{X}}_{b}} \right)} \left[ {\operatorname{graph}} \left( {{\operatorname{d}} \left( {\Phi}_{{\mathring{\mathcal{X}}}_{c}} \right)}_{{\mathcal{X}}_{a}} \right) \right] ,
        \end{aligned}
        \end{equation*}
        where the {\emph{transported differential}} is given by
        \begin{equation}
            {{\operatorname{d}} \left( {\Phi}_{{\gamma}_{\mathrm{X}} \left( {{\mathring{\mathcal{X}}}_{c}} \right)} \right)}_{{\alpha}_{\mathrm{X}} \left( {{\mathcal{X}}_{a}} \right)} = {{\operatorname{d}} \left( {\beta}_{\mathrm{X}} \right)}_{{\mathcal{X}}_{b}} \circ {{\operatorname{d}} \left( {\Phi}_{{\mathring{\mathcal{X}}}_{c}} \right)}_{{\mathcal{X}}_{a}} \circ \left( {{\operatorname{d}} \left( {\alpha}_{\mathrm{X}} \right)}_{{\mathcal{X}}_{a}} \right)^{-1} ;
        \end{equation}
        and ${\operatorname{graph}} ( {\operatorname{d}} ( {\Phi}_{{\gamma}_{\mathrm{X}} ( {{\mathring{\mathcal{X}}}_{c}} )} ) ) = {\operatorname{d}} ( {\delta}_{\mathrm{X}} ) [ {\operatorname{graph}} ( {\operatorname{d}} ( {\Phi}_{{\mathring{\mathcal{X}}}_{c}} ) ) ]$. The ${\mathcal{A}}$-faithful case is analogous, yielding the transported graphs and ${{\operatorname{d}} ( {\Psi}_{{\gamma}_{\mathrm{X}} ( {{\mathring{\mathcal{X}}}_{c}} )} )}_{{\beta}_{\mathrm{X}} ( {{\mathcal{X}}_{b}} )} = {{\operatorname{d}} ( {\alpha}_{\mathrm{X}} )}_{{\mathcal{X}}_{a}} \circ {{\operatorname{d}} ( {\Psi}_{{\mathring{\mathcal{X}}}_{c}} )}_{{\mathcal{X}}_{b}} \circ ( {{\operatorname{d}} ( {\beta}_{\mathrm{X}} )}_{{\mathcal{X}}_{b}} )^{-1}$.
    \end{corollary}
    \begin{proof}
        Propositions~\ref{prop:differential_of_compatibility_map_characterizes_compatibility_tangent} and~\ref{prop:equivariance_transports_compatibility_tangent_space_and_preserves_compatibility_tangent_bundle} give the graph transport. Proposition~\ref{prop:equivariance_transports_compatibility_map_and_compatibility_graph} gives the differential identity; varying the compatible pair gives the bundle transport. The ${\mathcal{A}}$-faithful case is analogous, giving the transported graphs and ${{\operatorname{d}} ( {\Psi}_{{\gamma}_{\mathrm{X}} ( {{\mathring{\mathcal{X}}}_{c}} )} )}_{{\beta}_{\mathrm{X}} ( {{\mathcal{X}}_{b}} )} = {{\operatorname{d}} ( {\alpha}_{\mathrm{X}} )}_{{\mathcal{X}}_{a}} \circ {{\operatorname{d}} ( {\Psi}_{{\mathring{\mathcal{X}}}_{c}} )}_{{\mathcal{X}}_{b}} \circ ( {{\operatorname{d}} ( {\beta}_{\mathrm{X}} )}_{{\mathcal{X}}_{b}} )^{-1}$.
    \end{proof}
    
    \begin{remark}[Equivariance Diagram]
    \label{rem:equivariance_diagram}
        Definition~\ref{def:equivariant_relative_state_map} and its differential version state that the following diagram
        \begin{equation*}
        \begin{tikzcd}[row sep=scriptsize, column sep=scriptsize]
            & {{\operatorname{T}} \left( {\mathcal{A}} \times {\mathcal{B}} \right)} \arrow [ rr , "{{\operatorname{d}} \left( {\delta}_{\mathrm{X}} \right)}" ] \arrow [ dd , "{{\operatorname{d}} r}"'{pos=0.35} ] \arrow [ dl , "{{\tau}_{{\mathcal{A}} \times {\mathcal{B}}}}"' ] & & {{\operatorname{T}} \left( {\mathcal{A}} \times {\mathcal{B}} \right)} \arrow [ dd , "{{\operatorname{d}} r}" ] \arrow [ dl , "{{\tau}_{{\mathcal{A}} \times {\mathcal{B}}}}" ] \\
            {\mathcal{A}} \times {\mathcal{B}} \arrow [ rr , crossing over , "{{\delta}_{\mathrm{X}}}"{pos=0.65} ] \arrow [ dd , "r"' ] & & {\mathcal{A}} \times {\mathcal{B}} & \\
            & {{\operatorname{T}} {\mathcal{C}}} \arrow [ rr , "{{\operatorname{d}} \left( {\gamma}_{\mathrm{X}} \right)}"'{pos=0.35} ] \arrow [ dl , "{{\tau}_{{\mathcal{C}}}}"' ] & & {{\operatorname{T}} {\mathcal{C}}} \arrow [ dl , "{{\tau}_{{\mathcal{C}}}}" ] \\
            {\mathcal{C}} \arrow [ rr , "{{\gamma}_{\mathrm{X}}}"' ] & & {\mathcal{C}} \arrow [ from=uu , crossing over , "r"{pos=0.35} ] &
        \end{tikzcd}
        \end{equation*}
        commutes for all ${\mathrm{X}} \in {\mathrm{G}}$, where ${\tau}_{{\mathcal{M}}} : {{\operatorname{T}} {\mathcal{M}}} \to {\mathcal{M}}$ is the tangent bundle projection. The front square is the equivariance $r \circ {{\delta}_{\mathrm{X}}} = {{\gamma}_{\mathrm{X}}} \circ r$ in Definition~\ref{def:equivariant_relative_state_map}, the rear square is its differential ${{\operatorname{d}} r} \circ {{\operatorname{d}} ( {\delta}_{\mathrm{X}} )} = {{\operatorname{d}} ( {\gamma}_{\mathrm{X}} )} \circ {{\operatorname{d}} r}$, and each differential covers its underlying map through the corresponding tangent bundle projections. Taking fibers of $r$ in the front square yields Lemma~\ref{lem:equivariance_transports_compatibility_set_and_preserves_compatibility_partition}: ${{\mathcal{P}}_{r}} ( {\gamma}_{\mathrm{X}} ( {{\mathring{\mathcal{X}}}_{c}} ) ) = {\delta}_{\mathrm{X}} ( {{\mathcal{P}}_{r}} ( {{\mathring{\mathcal{X}}}_{c}} ) )$; if ${{\mathring{\mathcal{X}}}_{c}}$ is fixed by ${\gamma}$, that is, ${\operatorname{Stab}_{\gamma}} ( {{\mathring{\mathcal{X}}}_{c}} ) = {\mathrm{G}}$, then ${{\mathcal{P}}_{r}} ( {{\mathring{\mathcal{X}}}_{c}} )$ is invariant under ${\delta}$. Restricting the rear square to the compatibility tangent bundle yields Proposition~\ref{prop:equivariance_transports_compatibility_tangent_space_and_preserves_compatibility_tangent_bundle}, whereas passing to the corresponding quotient spaces yields Proposition~\ref{prop:equivariance_transports_relative_state_tangent_space_and_preserves_relative_state_tangent_bundle}. Moreover, collecting the fibers gives preservation of the compatibility partition in Lemma~\ref{lem:equivariance_transports_compatibility_set_and_preserves_compatibility_partition}. Under faithfulness, partial inversion gives the reciprocal and compatibility map identities in Proposition~\ref{prop:equivariance_transports_compatibility_map_and_compatibility_graph}, whose differential gives Corollary~\ref{coro:equivariance_transports_differential_of_compatibility_map_and_its_graph}.
    \end{remark}
    
The preceding results assume an action ${\gamma}$; the compatibility partition determines whether such an equivariant action exists.

    \begin{theorem}[Preservation of compatibility partition characterizes the unique equivariant action]
    \label{thm:preservation_of_compatibility_partition_characterizes_unique_equivariant_action}
        Let ${\mathrm{G}}$ be a Lie group with smooth actions ${\alpha} : {\mathrm{G}} \times {\mathcal{A}} \to {\mathcal{A}}$ and ${\beta} : {\mathrm{G}} \times {\mathcal{B}} \to {\mathcal{B}}$. Let $r : {\mathcal{A}} \times {\mathcal{B}} \to {\mathcal{C}}$ be a relative state map (Definition~\ref{def:relative_state_map}), onto its effective relative state space (Remark~\ref{rem:effective_codomain_C}), with the compatibility partition ${{\mathfrak{P}}_{r}}$ (Definition~\ref{def:compatibility_partition}). There exists a smooth action ${\gamma} : {\mathrm{G}} \times {\mathcal{C}} \to {\mathcal{C}}$ such that $r$ is equivariant under $( {\alpha} , {\beta} , {\gamma} )$ (Definition~\ref{def:equivariant_relative_state_map}) if and only if ${\delta}_{\mathrm{X}} ( {{\mathfrak{P}}_{r}} ) = {{\mathfrak{P}}_{r}}$ for all ${\mathrm{X}} \in {\mathrm{G}}$ (equivalently, ${{\mathfrak{P}}_{r \circ {\delta}_{\mathrm{X}}}} = {{\mathfrak{P}}_{r}}$ for all ${\mathrm{X}} \in {\mathrm{G}}$); and ${\gamma}$ is then unique and is given by
        \begin{equation}
            \left\{ {\gamma}_{\mathrm{X}} \left( {{\mathcal{X}}_{c}} \right) \right\} = r \left( {\delta}_{\mathrm{X}} \left( {{\mathcal{P}}_{r}} \left( {{\mathcal{X}}_{c}} \right) \right) \right) ,
        \end{equation}
        for all ${\mathrm{X}} \in {\mathrm{G}}$, ${{\mathcal{X}}_{c}} \in {\mathcal{C}}$. For such ${\gamma}$ and another relative state map ${\bar{r}} : {\mathcal{A}} \times {\mathcal{B}} \to {\bar{\mathcal{C}}}$ equivariant under $( {\alpha} , {\beta} , {\bar{\gamma}} )$, the factor $q$ in each smooth factorization ${\bar{r}} = q \circ r$ (Theorem~\ref{thm:compatibility_partitions_characterize_relative_state_map_factorization}) is equivariant under $( {\gamma} , {\bar{\gamma}} )$, that is, $q \circ {\gamma}_{\mathrm{X}} = {\bar{\gamma}}_{\mathrm{X}} \circ q$ for all ${\mathrm{X}} \in {\mathrm{G}}$.
    \end{theorem}
    \begin{proof}
        The proof is given for the left-action case; the right-action case is analogous under the mirrored composition. The two partition conditions are equivalent as ${{\mathfrak{P}}_{r \circ {\delta}_{\mathrm{X}}}} = {\delta}_{{\mathrm{X}}^{-1}} ( {{\mathfrak{P}}_{r}} )$.
        {\emph{Necessity}}. Lemma~\ref{lem:equivariance_transports_compatibility_set_and_preserves_compatibility_partition} gives the preservation of the compatibility partition.
        {\emph{Sufficiency}}. The partition preservation makes $r ( {\delta}_{\mathrm{X}} ( {{\mathcal{P}}_{r}} ( {{\mathcal{X}}_{c}} ) ) )$ a singleton, defining ${\gamma}$ with ${\gamma}_{\mathrm{X}} \circ r = r \circ {\delta}_{\mathrm{X}}$. Smooth local sections ${\sigma}$ of $r$ give locally ${\gamma} = r \circ {\delta} \circ ( {\operatorname{id}}_{\mathrm{G}} \times {\sigma} )$, proving smoothness. Surjectivity gives the action axioms.
        {\emph{Uniqueness}}. Equivariance determines ${\gamma}$.
        Finally, $q \circ {\gamma}_{\mathrm{X}} \circ r = {\bar{\gamma}}_{\mathrm{X}} \circ q \circ r$, and surjectivity of $r$ gives the equivariance of $q$.
    \end{proof}
    
{\looseness=-1
Equivariance permutes compatibility sets but preserves the compatibility partition, whereas invariance fixes each setwise, so that each compatibility set is a union of diagonal orbits. Also, completeness reduces each such union to a single diagonal orbit, and infinitesimal completeness reduces each compatibility tangent space to the tangent space to a diagonal orbit.
\par}

    \begin{definition}[Complete Relative State Map]
    \label{def:complete_relative_state_map}
        Let ${\mathrm{G}}$ be a Lie group with identity ${\mathrm{I}}$, Lie algebra ${\mathfrak{g}}$, and smooth actions ${\alpha} : {\mathrm{G}} \times {\mathcal{A}} \to {\mathcal{A}}$ and ${\beta} : {\mathrm{G}} \times {\mathcal{B}} \to {\mathcal{B}}$. A relative state map $r : {\mathcal{A}} \times {\mathcal{B}} \to {\mathcal{C}}$ (Definition~\ref{def:relative_state_map}) with the compatibility partition ${{\mathfrak{P}}_{r}}$ (Definition~\ref{def:compatibility_partition}) is termed
        \begin{enumerate}[label={\textup{(\alph*)}}]
            \item {\emph{complete}} under $( {\alpha} , {\beta} )$: ${{\mathfrak{P}}_{r}}$ is the collection of all {\emph{diagonal orbits}} under the diagonal action ${\delta}$, that is,
            \begin{equation*}
                {{\mathfrak{P}}_{r}} = \left\{ \left\{ {{\delta}_{\mathrm{X}}} \left( {{\mathcal{X}}_{a}} , {{\mathcal{X}}_{b}} \right) \mid {\mathrm{X}} \in {\mathrm{G}} \right\} \mid \left( {{\mathcal{X}}_{a}} , {{\mathcal{X}}_{b}} \right) \in {\mathcal{A}} \times {\mathcal{B}} \right\} ;
            \end{equation*}

            \item {\emph{infinitesimally complete}} under $( {\alpha} , {\beta} )$: for each $( {{\mathcal{X}}_{a}} , {{\mathcal{X}}_{b}} ) \in {\mathcal{A}} \times {\mathcal{B}}$, the fiber of the compatibility tangent bundle ${\ker {\operatorname{d}} r}$ over $( {{\mathcal{X}}_{a}} , {{\mathcal{X}}_{b}} )$ (Proposition~\ref{prop:differential_kernel_of_relative_state_map_characterizes_compatibility_tangent}) is the image of the {\emph{infinitesimal diagonal action}} ${{\operatorname{d}} ( {{\delta}_{( {{\mathcal{X}}_{a}} , {{\mathcal{X}}_{b}} )}} )}_{\mathrm{I}} : {\mathfrak{g}} \to {{\operatorname{T}}_{( {{\mathcal{X}}_{a}} , {{\mathcal{X}}_{b}} )}} ( {\mathcal{A}} \times {\mathcal{B}} )$ at $( {{\mathcal{X}}_{a}} , {{\mathcal{X}}_{b}} )$, that is,
            \begin{equation*}
                {\ker {{\operatorname{d}} r}_{\left( {{\mathcal{X}}_{a}} , {{\mathcal{X}}_{b}} \right)}} = {{\operatorname{d}} \left( {{\delta}_{\left( {{\mathcal{X}}_{a}} , {{\mathcal{X}}_{b}} \right)}} \right)}_{\mathrm{I}} \left[ {\mathfrak{g}} \right] .
            \end{equation*}
        \end{enumerate}
    \end{definition}
    
Completeness is extremal invariance: a complete relative state map is a complete joint invariant of paired states \cite{olver2001joint}. Infinitesimally, the diagonal action generates the whole compatibility tangent bundle ${\ker {\operatorname{d}} r}$ under completeness. Furthermore, within a class of relative state maps, such as the invariant ones (Definition~\ref{def:equivariant_relative_state_map}), refinement orders them by the relative information they retain (Theorem~\ref{thm:compatibility_partitions_characterize_relative_state_map_factorization} and Remark~\ref{rem:compatibility_partition_and_relative_info}).

    \begin{definition}[Finest and Coarsest Relative State Map]
    \label{def:finest_and_coarsest_relative_state_map}
        A relative state map $r : {\mathcal{A}} \times {\mathcal{B}} \to {\mathcal{C}}$ (Definition~\ref{def:relative_state_map}) in a class of relative state maps between ${\mathcal{A}}$ and ${\mathcal{B}}$ is termed {\emph{finest}} (or {\emph{coarsest}}) in the class if the compatibility partition ${{\mathfrak{P}}_{r}}$ (Definition~\ref{def:compatibility_partition}) is a refinement (or a coarsening) of that of each relative state map in the class, that is, ${{\mathfrak{P}}_{r}} \preceq {{\mathfrak{P}}_{\bar{r}}}$ (or ${{\mathfrak{P}}_{r}} \succeq {{\mathfrak{P}}_{\bar{r}}}$) for all ${\bar{r}} : {\mathcal{A}} \times {\mathcal{B}} \to {\bar{\mathcal{C}}}$ in the class.
    \end{definition}
    
    \begin{proposition}[Infinitesimal completeness and transitivity on components characterize completeness]
    \label{prop:infinitesimal_completeness_and_transitivity_on_components_characterize_completeness}
        Let $r : {\mathcal{A}} \times {\mathcal{B}} \to {\mathcal{C}}$ be a relative state map (Definition~\ref{def:relative_state_map}) with the compatibility partition ${{\mathfrak{P}}_{r}}$ (Definition~\ref{def:compatibility_partition}). Then
        \begin{enumerate}[label={\textup{(\roman*)}}]
            \item $r$ is infinitesimally complete under $( {\alpha} , {\beta} )$ (Definition \ref{def:complete_relative_state_map}) if and only if the connected components of the compatibility sets of $r$ are the orbits of the identity component of ${\mathrm{G}}$ under the diagonal action ${\delta}$;

            \item $r$ is complete under $( {\alpha} , {\beta} )$ if and only if $r$ is invariant under $( {\alpha} , {\beta} )$ (Definition~\ref{def:equivariant_relative_state_map}) and infinitesimally complete under $( {\alpha} , {\beta} )$, and, for each pair of connected components of a common compatibility set, there exists ${\mathrm{X}} \in {\mathrm{G}}$ such that ${{\delta}_{\mathrm{X}}}$ maps one onto the other; for connected ${\mathrm{G}}$, if and only if $r$ is infinitesimally complete under $( {\alpha} , {\beta} )$ with each compatibility set connected;
            
            \item if there exists ${\bar{r}}$ complete under $( {\alpha} , {\beta} )$, then $r$ is complete under $( {\alpha} , {\beta} )$ if and only if $r$ is finest in the class of relative state maps invariant under $( {\alpha} , {\beta} )$ (Definition~\ref{def:finest_and_coarsest_relative_state_map}).
        \end{enumerate}
    \end{proposition}
    \begin{proof}
        \textup{(i)} Let $( {{\mathcal{X}}_{a}} , {{\mathcal{X}}_{b}} ) \in {\mathcal{A}} \times {\mathcal{B}}$. The orbit map at each ${{\delta}_{\mathrm{X}}} ( {{\mathcal{X}}_{a}} , {{\mathcal{X}}_{b}} )$ is ${{\delta}_{( {{\mathcal{X}}_{a}} , {{\mathcal{X}}_{b}} )}}$ composed with a translation of ${\mathrm{G}}$, so, under infinitesimal completeness, the image of ${{\operatorname{d}} ( {{\delta}_{( {{\mathcal{X}}_{a}} , {{\mathcal{X}}_{b}} )}} )}_{\mathrm{X}}$ is $\ker {{\operatorname{d}} r}_{{{\delta}_{\mathrm{X}}} ( {{\mathcal{X}}_{a}} , {{\mathcal{X}}_{b}} )}$ for all ${\mathrm{X}} \in {\mathrm{G}}$. Hence $r \circ {{\delta}_{( {{\mathcal{X}}_{a}} , {{\mathcal{X}}_{b}} )}}$ has zero differential and is constant on the identity component of ${\mathrm{G}}$, on which ${{\delta}_{( {{\mathcal{X}}_{a}} , {{\mathcal{X}}_{b}} )}}$ is thus a submersion into the compatibility set ${{\mathcal{P}}_{r}} ( r ( {{\mathcal{X}}_{a}} , {{\mathcal{X}}_{b}} ) )$ (Proposition~\ref{prop:differential_kernel_of_relative_state_map_characterizes_compatibility_tangent}), hence an open map. The orbits of the identity component thus partition each compatibility set into connected, open, hence closed, subsets, which are its connected components. Conversely, the identity component then acts smoothly and transitively on each such component, an open submanifold of a compatibility set (Lemma~\ref{lem:compatibility_set_submanifold}), so each orbit map of this action is a surjective submersion onto that component, and Proposition~\ref{prop:differential_kernel_of_relative_state_map_characterizes_compatibility_tangent} gives infinitesimal completeness.
        \textup{(ii)} Completeness makes $r$ constant on each diagonal orbit, giving invariance; ${\delta}$ then restricts to a smooth, transitive action on each compatibility set (Lemma~\ref{lem:compatibility_set_submanifold}), whose orbit maps are surjective submersions, giving infinitesimal completeness (Proposition~\ref{prop:differential_kernel_of_relative_state_map_characterizes_compatibility_tangent}); and each ${{\delta}_{\mathrm{X}}}$ is a homeomorphism of each compatibility set, so transitivity gives the condition on its connected components. Conversely, by~\textup{(i)}, the condition on components places each compatibility set in a single diagonal orbit, and invariance makes it a union of diagonal orbits. For connected ${\mathrm{G}}$, by~\textup{(i)}, infinitesimal completeness makes the connected components of the compatibility sets the diagonal orbits, which are the compatibility sets if and only if each compatibility set is connected.
        \textup{(iii)} By Definition~\ref{def:complete_relative_state_map}, each compatibility set of ${\bar{r}}$ is a diagonal orbit, on which each relative state map invariant under $( {\alpha} , {\beta} )$ is constant; ${\bar{r}}$, invariant by~\textup{(ii)}, is thus finest in the class, and so is $r$ if complete under $( {\alpha} , {\beta} )$. Conversely, if $r$ is finest in the class, then ${{\mathfrak{P}}_{r}} \preceq {{\mathfrak{P}}_{\bar{r}}} \preceq {{\mathfrak{P}}_{r}}$ (Definition~\ref{def:finest_and_coarsest_relative_state_map}), so that ${{\mathfrak{P}}_{r}} = {{\mathfrak{P}}_{\bar{r}}}$ and $r$ is complete under $( {\alpha} , {\beta} )$.
    \end{proof}

    \begin{corollary}[Infinitesimal completeness induces transitivity]
    \label{coro:infinitesimal_completeness_induces_transitivity}
        Let $r : {\mathcal{A}} \times {\mathcal{B}} \to {\mathcal{C}}$ be a relative state map (Definition~\ref{def:relative_state_map}) with $r$ infinitesimally complete under $( {\alpha} , {\beta} )$ (Definition~\ref{def:complete_relative_state_map}), including the complete case (Proposition~\ref{prop:infinitesimal_completeness_and_transitivity_on_components_characterize_completeness}). The orbit maps ${{\alpha}_{{\mathcal{X}}_{a}}} : {\mathrm{G}} \to {\mathcal{A}}$ and ${{\beta}_{{\mathcal{X}}_{b}}} : {\mathrm{G}} \to {\mathcal{B}}$ are submersions for all $( {{\mathcal{X}}_{a}} , {{\mathcal{X}}_{b}} ) \in {\mathcal{A}} \times {\mathcal{B}}$; and ${\alpha}$ and ${\beta}$ are then transitive if ${\mathcal{A}}$ and ${\mathcal{B}}$ are connected, respectively.
    \end{corollary}
    \begin{proof}
        Let $( {{\mathcal{X}}_{a}} , {{\mathcal{X}}_{b}} ) \in {\mathcal{A}} \times {\mathcal{B}}$. The compatibility projection from ${{\mathcal{P}}_{r}} ( r ( {{\mathcal{X}}_{a}} , {{\mathcal{X}}_{b}} ) )$ to ${\mathcal{A}}$ is a submersion (Corollary~\ref{coro:compatibility_projections_characterize_relative_state_map}); therefore its differential at $( {{\mathcal{X}}_{a}} , {{\mathcal{X}}_{b}} )$ maps $\ker {{\operatorname{d}} r}_{( {{\mathcal{X}}_{a}} , {{\mathcal{X}}_{b}} )} = {{\operatorname{d}} ( {{\delta}_{( {{\mathcal{X}}_{a}} , {{\mathcal{X}}_{b}} )}} )}_{\mathrm{I}} [ {\mathfrak{g}} ]$ onto ${\operatorname{T}}_{{\mathcal{X}}_{a}} {\mathcal{A}}$; the projection onto ${\mathcal{A}}$ composed with ${{\delta}_{( {{\mathcal{X}}_{a}} , {{\mathcal{X}}_{b}} )}}$ is ${{\alpha}_{{\mathcal{X}}_{a}}}$, whence ${{\operatorname{d}} ( {{\alpha}_{{\mathcal{X}}_{a}}} )}_{\mathrm{I}} [ {\mathfrak{g}} ] = {\operatorname{T}}_{{\mathcal{X}}_{a}} {\mathcal{A}}$. The orbit map at each ${{\alpha}_{\mathrm{X}}} ( {{\mathcal{X}}_{a}} )$ is ${{\alpha}_{{\mathcal{X}}_{a}}}$ composed with a translation of ${\mathrm{G}}$, so ${{\alpha}_{{\mathcal{X}}_{a}}}$ is a submersion, hence an open map. The orbits of ${\alpha}$ thus partition ${\mathcal{A}}$ into open, hence closed, subsets, giving transitivity for connected ${\mathcal{A}}$. The case of ${\beta}$ is analogous.
    \end{proof}
    
Completeness thus entails transitivity on connected spaces, hence homogeneity; each pair then moves over a base point, whose stabilizer is the only symmetry left: invariance on pairs compresses to stabilizer invariance of a chosen base slice, and completeness to its fibers being single stabilizer orbits.
\subsection{Invariant Relative State Extensions}
\label{subsec:inrse}

Invariance encodes intrinsic structures: an invariant map is encoded by its base slice and recovered by invariant extension.

    \begin{definition}[Equivariant Base Slice]
    \label{def:equivariant_base_slice}
        Let ${{\mathring{\mathcal{X}}}_{a}} \in {\mathcal{A}}$ be a base point. Let $r : {\mathcal{A}} \times {\mathcal{B}} \to {\mathcal{C}}$ be a smooth map. The chosen partial map of $r$, ${r_{{{\mathring{\mathcal{X}}}_{a}}}} : {\mathcal{B}} \to {\mathcal{C}} , {r_{{{\mathring{\mathcal{X}}}_{a}}}} ( {{\mathcal{X}}_{b}} ) \coloneqq r ( {{\mathring{\mathcal{X}}}_{a}} , {{\mathcal{X}}_{b}} )$, is termed the chosen {\emph{base slice}} of $r$ from ${\mathcal{B}}$ to ${\mathcal{C}}$ at ${{\mathring{\mathcal{X}}}_{a}}$; the collection ${\mathfrak{P}}_{r_{{\mathring{\mathcal{X}}}_{a}}} \coloneqq \{ r_{{\mathring{\mathcal{X}}}_{a}}^{-1} ( \{ {{\mathcal{X}}_{c}} \} ) \mid {{\mathcal{X}}_{c}} \in {\operatorname{im} r_{{\mathring{\mathcal{X}}}_{a}}} \}$ is termed the chosen {\emph{base slice partition}} of $r$ at ${{\mathring{\mathcal{X}}}_{a}}$ on ${\mathcal{B}}$, or the {\emph{fiber partition}} of ${r_{{{\mathring{\mathcal{X}}}_{a}}}}$ on ${\mathcal{B}}$. Let ${\mathrm{G}}$ be a Lie group with smooth actions ${\beta} : {\mathrm{G}} \times {\mathcal{B}} \to {\mathcal{B}}$ and ${\gamma} : {\mathrm{G}} \times {\mathcal{C}} \to {\mathcal{C}}$. A base slice ${r_{{{\mathring{\mathcal{X}}}_{a}}}}$ is termed {\emph{equivariant}} under $( {\beta} , {\gamma} )$ if
        \begin{equation}
        \label{eq:equivariant_base_slice}
            {r_{{\mathring{\mathcal{X}}}_{a}}} \circ {{\beta}_{\mathrm{X}}} = {{\gamma}_{\mathrm{X}}} \circ {r_{{\mathring{\mathcal{X}}}_{a}}} , \quad \text{for all } {\mathrm{X}} \in {\mathrm{G}} ;
        \end{equation}
        ${r_{{{\mathring{\mathcal{X}}}_{a}}}}$ is termed {\emph{invariant}} under ${\beta}$ if ${r_{{\mathring{\mathcal{X}}}_{a}}} \circ {{\beta}_{\mathrm{X}}} = {r_{{\mathring{\mathcal{X}}}_{a}}}$ for all ${\mathrm{X}} \in {\mathrm{G}}$, equivalently, if \eqref{eq:equivariant_base_slice} holds with ${\gamma}$ trivial on the right side. The same terms apply to another base slice of $r$ from ${\mathcal{A}}$ to ${\mathcal{C}}$ at the base point ${{\mathring{\mathcal{X}}}_{b}} \in {\mathcal{B}}$ with the chosen partial map of $r$, ${r_{{{\mathring{\mathcal{X}}}_{b}}}} : {\mathcal{A}} \to {\mathcal{C}} , {r_{{{\mathring{\mathcal{X}}}_{b}}}} ( {{\mathcal{X}}_{a}} ) \coloneqq r ( {{\mathcal{X}}_{a}} , {{\mathring{\mathcal{X}}}_{b}} )$.
    \end{definition}

    \begin{definition}[Equivariant Relative State Extension]
    \label{def:equivariant_relative_state_extension}
        Let ${{\mathring{\mathcal{X}}}_{a}} \in {\mathcal{A}}$ be a base point. Let ${r_{{{\mathring{\mathcal{X}}}_{a}}}} : {\mathcal{B}} \to {\mathcal{C}}$ be a smooth map. A smooth map $r : {\mathcal{A}} \times {\mathcal{B}} \to {\mathcal{C}}$ is termed a {\emph{smooth extension}} of ${r_{{{\mathring{\mathcal{X}}}_{a}}}}$ from $\{ {{\mathring{\mathcal{X}}}_{a}} \} \times {\mathcal{B}}$ to ${\mathcal{A}} \times {\mathcal{B}}$ if ${r_{{{\mathring{\mathcal{X}}}_{a}}}}$ is the base slice of $r$ from ${\mathcal{B}}$ to ${\mathcal{C}}$ at ${{\mathring{\mathcal{X}}}_{a}}$ (Definition~\ref{def:equivariant_base_slice}), that is, $r ( {{\mathring{\mathcal{X}}}_{a}} , {{\mathcal{X}}_{b}} ) = {r_{{{\mathring{\mathcal{X}}}_{a}}}} ( {{\mathcal{X}}_{b}} )$ for all ${{\mathcal{X}}_{b}} \in {\mathcal{B}}$; then $r$ is termed a {\emph{relative state extension}} of ${r_{{{\mathring{\mathcal{X}}}_{a}}}}$ from $\{ {{\mathring{\mathcal{X}}}_{a}} \} \times {\mathcal{B}}$ to ${\mathcal{A}} \times {\mathcal{B}}$ if $r$ is a relative state map (Definition~\ref{def:relative_state_map}). Let ${\mathrm{G}}$ be a Lie group with smooth actions ${\alpha} : {\mathrm{G}} \times {\mathcal{A}} \to {\mathcal{A}}$, ${\beta} : {\mathrm{G}} \times {\mathcal{B}} \to {\mathcal{B}}$, and ${\gamma} : {\mathrm{G}} \times {\mathcal{C}} \to {\mathcal{C}}$. A relative state extension $r$ is termed {\emph{equivariant}} under $( {\alpha} , {\beta} , {\gamma} )$ or {\emph{invariant}} under $( {\alpha} , {\beta} )$ if $r$ satisfies Definition~\ref{def:equivariant_relative_state_map} under the corresponding actions $( {\alpha} , {\beta} , {\gamma} )$ or $( {\alpha} , {\beta} )$.
    \end{definition}
    
Fundamentally, the compatibility partition encodes the relative geometry (Theorem~\ref{thm:compatibility_partitions_characterize_relative_state_map_factorization} and Remark~\ref{rem:compatibility_partition_and_relative_info}), yet the stabilizer governs constructions under symmetries. On homogeneous spaces, each diagonal orbit meets $\{ {{\mathring{\mathcal{X}}}_{a}} \} \times {\mathcal{B}}$ in a single orbit of the stabilizer of ${{\mathring{\mathcal{X}}}_{a}}$: diagonal geometry on ${\mathcal{A}} \times {\mathcal{B}}$ is stabilizer geometry on ${\mathcal{B}}$, so existence, completeness, and refinement of invariant extensions are decided on the base slice alone (Theorem~\ref{thm:stabilizer_invariance_characterizes_unique_invariant_relative_state_extension} and Propositions~\ref{prop:stabilizer_orbits_characterize_completeness_of_invariant_relative_state_extension} and~\ref{prop:refinement_of_base_slice_partitions_characterizes_factorization_of_invariant_relative_state_extensions}).

    \begin{theorem}[Stabilizer invariance characterizes the unique invariant relative state extension]
    \label{thm:stabilizer_invariance_characterizes_unique_invariant_relative_state_extension}
        Let ${{\mathring{\mathcal{X}}}_{a}} \in {\mathcal{A}}$ be a base point. Let ${\mathrm{G}}$ be a Lie group with smooth, transitive actions ${\phi} : {\mathrm{G}} \times {\mathcal{A}} \to {\mathcal{A}}$ and ${\varphi} : {\mathrm{G}} \times {\mathcal{B}} \to {\mathcal{B}}$. Let ${r_{{{\mathring{\mathcal{X}}}_{a}}}} : {\mathcal{B}} \to {\mathcal{C}}$ be a smooth map. There exists an invariant relative state extension $r$ of ${r_{{{\mathring{\mathcal{X}}}_{a}}}}$ from $\{ {{\mathring{\mathcal{X}}}_{a}} \} \times {\mathcal{B}}$ to ${\mathcal{A}} \times {\mathcal{B}}$ under $( {\phi} , {\varphi} )$ (Definition~\ref{def:equivariant_relative_state_extension}) if and only if ${r_{{{\mathring{\mathcal{X}}}_{a}}}}$ is a submersion satisfying the {\emph{stabilizer invariance}}
        \begin{equation}
        \label{eq:stabilizer_invariant_base_slice}
            {r_{{{\mathring{\mathcal{X}}}_{a}}}} \circ {{\varphi}_{\mathrm{S}}} = {r_{{{\mathring{\mathcal{X}}}_{a}}}} , \quad \text{for all } {\mathrm{S}} \in {\operatorname{Stab}_{\phi}} \left( {{\mathring{\mathcal{X}}}_{a}} \right) ;
        \end{equation}
        and $r$ is then unique and is given by
        \begin{equation}
        \label{eq:invariant_relative_state_extension}
            r \left( {\phi}_{\mathrm{X}} \left( {{\mathring{\mathcal{X}}}_{a}} \right) , {{\mathcal{X}}_{b}} \right) = {r_{{{\mathring{\mathcal{X}}}_{a}}}} \left( {\varphi}_{{\mathrm{X}}^{-1}} \left( {{\mathcal{X}}_{b}} \right) \right) ,
        \end{equation}
        for all ${\mathrm{X}} \in {\mathrm{G}}$, ${{\mathcal{X}}_{b}} \in {\mathcal{B}}$; and ${\operatorname{im} r} = {\operatorname{im} r_{{\mathcal{X}}_{a}}}$ for all ${{\mathcal{X}}_{a}} \in {\mathcal{A}}$.
    \end{theorem}
    \begin{proof}
        The proof is given for the left-action case; the right-action case is analogous under the mirrored composition.
        {\emph{Necessity}}. The base slice is a submersion by Definition~\ref{def:relative_state_map}. Invariance $r \circ {{\delta}_{\mathrm{X}}} = r$ at $( {{\mathring{\mathcal{X}}}_{a}} , {\varphi}_{{\mathrm{X}}^{-1}} ( {{\mathcal{X}}_{b}} ) )$ gives \eqref{eq:invariant_relative_state_extension}, which at ${\mathrm{X}} = {{\mathrm{S}}^{-1}}$, ${\mathrm{S}} \in {\operatorname{Stab}_{\phi}} ( {{\mathring{\mathcal{X}}}_{a}} )$, reduces to \eqref{eq:stabilizer_invariant_base_slice}.
        {\emph{Sufficiency}}. Since ${\phi}_{\mathrm{X}} ( {{\mathring{\mathcal{X}}}_{a}} ) = {\phi}_{{\mathrm{X}} {\mathrm{S}}} ( {{\mathring{\mathcal{X}}}_{a}} )$ and ${\varphi}_{( {\mathrm{X}} {\mathrm{S}} )^{-1}} = {\varphi}_{{\mathrm{S}}^{-1}} \circ {\varphi}_{{\mathrm{X}}^{-1}}$ for ${\mathrm{S}} \in {\operatorname{Stab}_{\phi}} ( {{\mathring{\mathcal{X}}}_{a}} )$, \eqref{eq:invariant_relative_state_extension} defines $r$ independently of the representative ${\mathrm{X}}$; $r$ is invariant under $( {\phi} , {\varphi} )$ and smooth by descent along the surjective submersion ${{\phi}_{{{\mathring{\mathcal{X}}}_{a}}}} \times {\operatorname{id}}_{\mathcal{B}}$. Each $r_{{\phi}_{\mathrm{X}} ( {{\mathring{\mathcal{X}}}_{a}} )} = {r_{{{\mathring{\mathcal{X}}}_{a}}}} \circ {\varphi}_{{\mathrm{X}}^{-1}}$ is a submersion with image ${\operatorname{im} r_{{{\mathring{\mathcal{X}}}_{a}}}} = {\operatorname{im} r}$, and $r_{{\mathcal{X}}_{b}}$ is a submersion since $r_{{\mathcal{X}}_{b}} \circ {{\phi}_{{{\mathring{\mathcal{X}}}_{a}}}} : {\mathrm{X}} \mapsto {r_{{{\mathring{\mathcal{X}}}_{a}}}} ( {{\varphi}_{{\mathcal{X}}_{b}}} ( {{\mathrm{X}}^{-1}} ) )$ is a composition of submersions and ${{\phi}_{{{\mathring{\mathcal{X}}}_{a}}}}$ is a surjective submersion.
        {\emph{Uniqueness}}. Invariance gives \eqref{eq:invariant_relative_state_extension}, which determines $r$.
    \end{proof}
    
Stabilizer invariance makes each base slice fiber a union of orbits of ${\operatorname{Stab}_{\phi}} ( {{\mathring{\mathcal{X}}}_{a}} )$ under ${\varphi}$, and completeness further makes each fiber a single orbit: the relative state between ${{\mathring{\mathcal{X}}}_{a}}$ and ${{\mathcal{X}}_{b}}$ then retains all information of ${{\mathcal{X}}_{b}}$ invariant under ${\operatorname{Stab}_{\phi}} ( {{\mathring{\mathcal{X}}}_{a}} )$, and ${\operatorname{im} r}$ realizes the orbit space of ${\mathcal{B}}$ under this stabilizer.

    \begin{proposition}[Stabilizer orbits characterize completeness of invariant relative state extension]
    \label{prop:stabilizer_orbits_characterize_completeness_of_invariant_relative_state_extension}
        Let $r : {\mathcal{A}} \times {\mathcal{B}} \to {\mathcal{C}}$ be the invariant relative state extension of its base slice ${r_{{{\mathring{\mathcal{X}}}_{a}}}} : {\mathcal{B}} \to {\mathcal{C}}$ from $\{ {{\mathring{\mathcal{X}}}_{a}} \} \times {\mathcal{B}}$ to ${\mathcal{A}} \times {\mathcal{B}}$ under transitive actions $( {\phi} , {\varphi} )$ (Definitions~\ref{def:equivariant_base_slice} and~\ref{def:equivariant_relative_state_extension}, and Theorem~\ref{thm:stabilizer_invariance_characterizes_unique_invariant_relative_state_extension}). Then $r$ is complete under $( {\phi} , {\varphi} )$ (Definition~\ref{def:complete_relative_state_map}) if and only if the base slice partition ${\mathfrak{P}}_{r_{{\mathring{\mathcal{X}}}_{a}}}$ (Definition~\ref{def:equivariant_base_slice}) is the collection of all orbits of ${\operatorname{Stab}_{\phi}} ( {{\mathring{\mathcal{X}}}_{a}} )$ under ${\varphi}$, that is,
        \begin{equation*}
            {\mathfrak{P}}_{r_{{\mathring{\mathcal{X}}}_{a}}} = \left\{ \left\{ {{\varphi}_{\mathrm{S}}} \left( {{\mathcal{X}}_{b}} \right) \mid {\mathrm{S}} \in {\operatorname{Stab}_{\phi}} \left( {{\mathring{\mathcal{X}}}_{a}} \right) \right\} \mid {{\mathcal{X}}_{b}} \in {\mathcal{B}} \right\} .
        \end{equation*}
    \end{proposition}
    \begin{proof}
        {\emph{Necessity}}. Let ${{\mathcal{X}}_{b}} \in {\mathcal{B}}$, ${\mathrm{Y}} \in {\mathrm{G}}$, with ${r_{{{\mathring{\mathcal{X}}}_{a}}}} ( {{\varphi}_{\mathrm{Y}}} ( {{\mathcal{X}}_{b}} ) ) = {r_{{{\mathring{\mathcal{X}}}_{a}}}} ( {{\mathcal{X}}_{b}} )$. The pairs $( {{\mathring{\mathcal{X}}}_{a}} , {{\mathcal{X}}_{b}} )$ and $( {{\mathring{\mathcal{X}}}_{a}} , {{\varphi}_{\mathrm{Y}}} ( {{\mathcal{X}}_{b}} ) )$ then share a compatibility set, a single diagonal orbit by completeness, so ${{\delta}_{\mathrm{S}}}$ maps one to the other for some ${\mathrm{S}} \in {\operatorname{Stab}_{\phi}} ( {{\mathring{\mathcal{X}}}_{a}} )$. By transitivity of ${\varphi}$ and by \eqref{eq:stabilizer_invariant_base_slice}, each fiber of ${r_{{{\mathring{\mathcal{X}}}_{a}}}}$ is thus a single orbit of ${\operatorname{Stab}_{\phi}} ( {{\mathring{\mathcal{X}}}_{a}} )$.
        {\emph{Sufficiency}}. By transitivity of ${\phi}$, each diagonal orbit meets $\{ {{\mathring{\mathcal{X}}}_{a}} \} \times {\mathcal{B}}$. If $( {{\mathring{\mathcal{X}}}_{a}} , {{\mathcal{X}}_{b}} )$ and $( {{\mathring{\mathcal{X}}}_{a}} , {{\varphi}_{\mathrm{Y}}} ( {{\mathcal{X}}_{b}} ) )$ share a compatibility set, then ${{\mathcal{X}}_{b}}$ and ${{\varphi}_{\mathrm{Y}}} ( {{\mathcal{X}}_{b}} )$ share a fiber of ${r_{{{\mathring{\mathcal{X}}}_{a}}}}$, a single orbit of ${\operatorname{Stab}_{\phi}} ( {{\mathring{\mathcal{X}}}_{a}} )$, so ${{\delta}_{\mathrm{S}}}$ maps one pair to the other for some ${\mathrm{S}} \in {\operatorname{Stab}_{\phi}} ( {{\mathring{\mathcal{X}}}_{a}} )$. Each compatibility set thus lies in, and by invariance is, a single diagonal orbit.
    \end{proof}
    
    \begin{proposition}[Refinement of base slice partitions characterizes factorization of invariant relative state extensions]
    \label{prop:refinement_of_base_slice_partitions_characterizes_factorization_of_invariant_relative_state_extensions}
        Let $r : {\mathcal{A}} \times {\mathcal{B}} \to {\mathcal{C}}$ and ${\bar{r}} : {\mathcal{A}} \times {\mathcal{B}} \to {\bar{\mathcal{C}}}$ be invariant relative state extensions of their base slices ${r_{{{\mathring{\mathcal{X}}}_{a}}}} : {\mathcal{B}} \to {\mathcal{C}}$ and ${{\bar{r}}_{{{\mathring{\mathcal{X}}}_{a}}}} : {\mathcal{B}} \to {\bar{\mathcal{C}}}$ from $\{ {{\mathring{\mathcal{X}}}_{a}} \} \times {\mathcal{B}}$ to ${\mathcal{A}} \times {\mathcal{B}}$ under transitive actions $( {\phi} , {\varphi} )$ (Definitions~\ref{def:equivariant_base_slice} and~\ref{def:equivariant_relative_state_extension}, and Theorem~\ref{thm:stabilizer_invariance_characterizes_unique_invariant_relative_state_extension}), onto their effective relative state spaces (Remark~\ref{rem:effective_codomain_C}), with compatibility partitions ${{\mathfrak{P}}_{r}}$ and ${{\mathfrak{P}}_{\bar{r}}}$ (Definition~\ref{def:compatibility_partition}). Then ${{\mathfrak{P}}_{r}}$ is a refinement of ${{\mathfrak{P}}_{\bar{r}}}$, that is, ${{\mathfrak{P}}_{r}} \preceq {{\mathfrak{P}}_{\bar{r}}}$, if and only if ${\mathfrak{P}}_{r_{{\mathring{\mathcal{X}}}_{a}}} \preceq {\mathfrak{P}}_{{\bar{r}}_{{\mathring{\mathcal{X}}}_{a}}}$ (Definition~\ref{def:equivariant_base_slice}); and then there exists a unique surjective submersion $q : {\mathcal{C}} \to {\bar{\mathcal{C}}}$ such that ${\bar{r}} = q \circ r$ (Theorem~\ref{thm:compatibility_partitions_characterize_relative_state_map_factorization}), given by ${\bar{r}}_{{\mathring{\mathcal{X}}}_{a}} = q \circ r_{{\mathring{\mathcal{X}}}_{a}}$. That is, refinement of full compatibility partitions and factorization of the extensions are characterized by refinement of base slice partitions.
    \end{proposition}
    \begin{proof}
        {\emph{Necessity}}. Restriction to base slices gives refinement of base slice partitions.
        {\emph{Sufficiency}}. For each ${{\mathcal{X}}_{c}} \in {\mathcal{C}}$, invariance and transitivity of ${\phi}$ give ${\bar{r}} ( {{\mathcal{P}}_{r}} ( {{\mathcal{X}}_{c}} ) ) = {\bar{r}}_{{\mathring{\mathcal{X}}}_{a}} ( r_{{\mathring{\mathcal{X}}}_{a}}^{-1} ( \{ {{\mathcal{X}}_{c}} \} ) )$. Base slice refinement above makes this image a singleton, so Theorem~\ref{thm:compatibility_partitions_characterize_relative_state_map_factorization} gives full refinement and a surjective submersion $q$ such that ${\bar{r}} = q \circ r$.
        {\emph{Uniqueness}}. Restriction gives ${\bar{r}}_{{\mathring{\mathcal{X}}}_{a}} = q \circ r_{{\mathring{\mathcal{X}}}_{a}}$, determining $q$ since $r_{{\mathring{\mathcal{X}}}_{a}}$ is onto ${\mathcal{C}}$.
    \end{proof}

Compatible actions descend along the base slice as in Theorem~\ref{thm:preservation_of_compatibility_partition_characterizes_unique_equivariant_action}, yet invariance need not yield one (Example~\ref{ex:invariant_relative_state_extension_on_heisenberg_group}).

    \begin{theorem}[Preservation of base slice partition characterizes the unique compatible action]
    \label{thm:preservation_of_base_slice_partition_characterizes_unique_compatible_action}
        Let $r : {\mathcal{A}} \times {\mathcal{B}} \to {\mathcal{C}}$ be the invariant relative state extension of its base slice ${r_{{{\mathring{\mathcal{X}}}_{a}}}} : {\mathcal{B}} \to {\mathcal{C}}$ from $\{ {{\mathring{\mathcal{X}}}_{a}} \} \times {\mathcal{B}}$ to ${\mathcal{A}} \times {\mathcal{B}}$ under transitive actions $( {\phi} , {\varphi} )$ (Definitions~\ref{def:equivariant_base_slice} and~\ref{def:equivariant_relative_state_extension}, and Theorem~\ref{thm:stabilizer_invariance_characterizes_unique_invariant_relative_state_extension}), onto its effective relative state space (Remark~\ref{rem:effective_codomain_C}). There exists a smooth action ${\psi} : {\mathrm{G}} \times {\mathcal{C}} \to {\mathcal{C}}$ with ${r_{{{\mathring{\mathcal{X}}}_{a}}}}$ equivariant under $( {\varphi} , {\psi} )$ (Definition~\ref{def:equivariant_base_slice}), termed the {\emph{compatible action}} of ${r_{{{\mathring{\mathcal{X}}}_{a}}}}$ on ${\mathcal{C}}$, if and only if ${r_{{{\mathring{\mathcal{X}}}_{a}}}} ( {{\varphi}_{\mathrm{X}}} ( {r_{{\mathring{\mathcal{X}}}_{a}}^{-1}} ( \{ {{\mathcal{X}}_{c}} \} ) ) )$ is a singleton for all ${\mathrm{X}} \in {\mathrm{G}}$, ${{\mathcal{X}}_{c}} \in {\mathcal{C}}$, equivalently, ${\varphi}_{\mathrm{X}} ( {\mathfrak{P}}_{r_{{\mathring{\mathcal{X}}}_{a}}} ) = {\mathfrak{P}}_{r_{{\mathring{\mathcal{X}}}_{a}}}$ for all ${\mathrm{X}} \in {\mathrm{G}}$ (equivalently, ${\mathfrak{P}}_{r_{{\mathcal{X}}_{a}}} = {\mathfrak{P}}_{r_{{\mathring{\mathcal{X}}}_{a}}}$ for all ${{\mathcal{X}}_{a}} \in {\mathcal{A}}$); and ${\psi}$ is then transitive and unique, and is given by
        \begin{equation}
        \label{eq:preservation_of_base_slice_partition_characterizes_unique_compatible_action}
            \left\{ {{\psi}_{\mathrm{X}}} \left( {{\mathcal{X}}_{c}} \right) \right\} = {r_{{{\mathring{\mathcal{X}}}_{a}}}} \left( {{\varphi}_{\mathrm{X}}} \left( {r_{{\mathring{\mathcal{X}}}_{a}}^{-1}} \left( \left\{ {{\mathcal{X}}_{c}} \right\} \right) \right) \right) ,
        \end{equation}
        for all ${\mathrm{X}} \in {\mathrm{G}}$, ${{\mathcal{X}}_{c}} \in {\mathcal{C}}$. If $r$ is ${\mathcal{B}}$-faithful (Definition~\ref{def:faithful_relative_state_map}), then the above singleton condition holds and ${{\psi}_{\mathrm{X}}} = {r_{{{\mathring{\mathcal{X}}}_{a}}}} \circ {{\varphi}_{\mathrm{X}}} \circ {r_{{\mathring{\mathcal{X}}}_{a}}^{-1}}$.
    \end{theorem}
    \begin{proof}
        By Theorem~\ref{thm:stabilizer_invariance_characterizes_unique_invariant_relative_state_extension}, ${r_{{\mathring{\mathcal{X}}}_{a}}}$ is a surjective submersion onto ${\operatorname{im} r} = {\mathcal{C}}$.
        {\emph{Necessity}}. Base slice equivariance \eqref{eq:equivariant_base_slice} gives ${r_{{\mathring{\mathcal{X}}}_{a}}} ( {{\varphi}_{\mathrm{X}}} ( {r_{{\mathring{\mathcal{X}}}_{a}}^{-1}} ( \{ {{\mathcal{X}}_{c}} \} ) ) ) = \{ {{\psi}_{\mathrm{X}}} ( {{\mathcal{X}}_{c}} ) \}$.
        {\emph{Sufficiency}}. The singleton defines ${{\psi}_{\mathrm{X}}}$ with \eqref{eq:preservation_of_base_slice_partition_characterizes_unique_compatible_action}. Smooth local sections ${\sigma}$ of $r_{{\mathring{\mathcal{X}}}_{a}}$ give locally ${\psi} = r_{{\mathring{\mathcal{X}}}_{a}} \circ {\varphi} \circ ( {\operatorname{id}}_{\mathrm{G}} \times {\sigma} )$, proving smoothness. The action axioms and transitivity follow from those of ${\varphi}$ via surjectivity of $r_{{\mathring{\mathcal{X}}}_{a}}$. Applied to ${\mathrm{X}}$ and ${\mathrm{X}}^{-1}$, the singleton condition and \eqref{eq:invariant_relative_state_extension} give both partition forms. Under ${\mathcal{B}}$-faithfulness, $r_{{\mathring{\mathcal{X}}}_{a}}$ is a diffeomorphism, giving the condition and the conjugation.
        {\emph{Uniqueness}}. Equivariance and surjectivity of $r_{{\mathring{\mathcal{X}}}_{a}}$ give ${\psi}$.
    \end{proof}
    
    \begin{example}[Invariant Relative State Extension on the Heisenberg Group]
    \label{ex:invariant_relative_state_extension_on_heisenberg_group}
        Let ${\mathrm{G}}$ be the 3D Heisenberg group with multiplication $( x , y , z ) ( {\bar{x}} , {\bar{y}} , {\bar{z}} ) \coloneqq ( x + {\bar{x}} , y + {\bar{y}} , z + {\bar{z}} + x {\bar{y}} )$. Choose ${\mathcal{A}} = {\mathcal{B}} = {{\mathbb{R}}^{2}}$, ${\mathcal{C}} = {\mathbb{R}}$, ${{\mathring{\mathcal{X}}}_{a}} = 0$, and the transitive left actions ${\phi} : ( ( x , y , z ) , ( s , t ) ) \mapsto ( s + y , t + z + x s )$ and ${\varphi} : ( ( x , y , z ) , ( u , v ) ) \mapsto ( u + x , v + z - y ( u + x ) )$, with ${\operatorname{Stab}_{\phi}} ( 0 ) = \{ ( x , 0 , 0 ) \mid x \in {\mathbb{R}} \}$. Define ${r_{0}} ( u , v ) \coloneqq v$, satisfying the stabilizer invariance \eqref{eq:stabilizer_invariant_base_slice} since ${{\varphi}_{( x , 0 , 0 )}} ( u , v ) = ( u + x , v )$; as ${\phi}_{( 0 , s , t )} ( 0 ) = ( s , t )$ and ${\varphi}_{( 0 , s , t )^{-1}} ( u , v ) = ( u , v - t + s u )$, Theorem~\ref{thm:stabilizer_invariance_characterizes_unique_invariant_relative_state_extension} yields the unique invariant relative state extension $r ( ( s , t ) , ( u , v ) ) = v - t + s u$, which is complete under $( {\phi} , {\varphi} )$ (Definition~\ref{def:complete_relative_state_map}), as ${{\delta}_{( u , s , t )}} ( ( 0 , 0 ) , ( 0 , v - t + s u ) ) = ( ( s , t ) , ( u , v ) )$. However, ${r_{0}} ( {{\varphi}_{( 0 , 1 , 0 )}} ( {r_{0}^{-1}} ( \{ v \} ) ) ) = \{ v - u \mid u \in {\mathbb{R}} \} = {\mathbb{R}}$, as ${{\varphi}_{( 0 , 1 , 0 )}} ( u , v ) = ( u , v - u )$; by Theorem~\ref{thm:preservation_of_base_slice_partition_characterizes_unique_compatible_action}, no compatible action on ${\mathcal{C}}$ makes the base slice equivariant. In fact, ${\mathrm{G}} \simeq {{\mathrm{SG}}(1)}$, with translation $z$, velocity boost $x$, and time shift $y$; $r$ is the displacement of the trajectory $s \mapsto u s + v$ from the spacetime event $( s , t )$ with time $s$ and position $t$.
    \end{example}

Therefore, the existence of the invariant relative state extension, even when complete (Example~\ref{ex:invariant_relative_state_extension_on_heisenberg_group}), does not imply the existence of a compatible action ${\psi}$ on ${\mathcal{C}}$: {\emph{invariant extendability}} (Theorem~\ref{thm:stabilizer_invariance_characterizes_unique_invariant_relative_state_extension}) requires ${\varphi}$ to preserve each base slice fiber under ${\operatorname{Stab}_{\phi}} ( {{\mathring{\mathcal{X}}}_{a}} )$, while {\emph{action compatibility}} (Theorem~\ref{thm:preservation_of_base_slice_partition_characterizes_unique_compatible_action}) requires ${\varphi}$ to preserve the full base slice partition under ${\mathrm{G}}$. Diagonal invariance does not prevent the relative state from depending on distinctions discarded by the chosen base slice.
\subsection{Canonical Relative State Maps on Homogeneous Spaces}
\label{subsec:canrsm}

Equivariance transports and organizes the intrinsic structures of relative state maps (Sections~\ref{subsec:eqrsm} and~\ref{subsec:inrse}), yet canonicity (Definition~\ref{def:canonical_relative_state_map}) asks when the chosen symmetries and the base points inherently privilege a unique one, simultaneously admitting invariant extendability (Theorem~\ref{thm:stabilizer_invariance_characterizes_unique_invariant_relative_state_extension}) and action compatibility (Theorem~\ref{thm:preservation_of_base_slice_partition_characterizes_unique_compatible_action}) on homogeneous spaces.

    \begin{definition}[Canonical Relative State Map]
    \label{def:canonical_relative_state_map}
        Let ${\mathrm{G}}$ be a Lie group with smooth, transitive actions ${\phi} : {\mathrm{G}} \times {\mathcal{A}} \to {\mathcal{A}}$, ${\varphi} : {\mathrm{G}} \times {\mathcal{B}} \to {\mathcal{B}}$, and ${\psi} : {\mathrm{G}} \times {\mathcal{C}} \to {\mathcal{C}}$. Let ${{\mathring{\mathcal{X}}}_{a}} \in {\mathcal{A}}$, ${{\mathring{\mathcal{X}}}_{b}} \in {\mathcal{B}}$, and ${{\mathring{\mathcal{X}}}_{c}} \in {\mathcal{C}}$ be base points. A relative state map $r : {\mathcal{A}} \times {\mathcal{B}} \to {\mathcal{C}}$ (Definition~\ref{def:relative_state_map}) is termed a ${\mathcal{C}}$-valued {\emph{canonical relative state map}} of ${\mathcal{B}}$ relative to ${\mathcal{A}}$ under $( ( {\phi} , {{\mathring{\mathcal{X}}}_{a}} ) , ( {\varphi} , {{\mathring{\mathcal{X}}}_{b}} ) , ( {\psi} , {{\mathring{\mathcal{X}}}_{c}} ) )$ if
        \begin{enumerate}[label={\textup{(\roman*)}}]
            \item {\emph{Base Point Compatibility}} (Definition~\ref{def:pointed_relative_state_map_and_compatibility_set}):
            \begin{equation}
            \label{eq:base_point_compatibility}
                r \left( {{\mathring{\mathcal{X}}}_{a}} , {{\mathring{\mathcal{X}}}_{b}} \right) = {{\mathring{\mathcal{X}}}_{c}} ;
            \end{equation}
            
            \item {\emph{Diagonal Action Invariance}} (Definition~\ref{def:equivariant_relative_state_map}):
            \begin{equation}
            \label{eq:diagonal_action_invariance}
                r \circ {{\delta}_{\mathrm{X}}} = r , \quad \text{for all } {\mathrm{X}} \in {\mathrm{G}} ;
            \end{equation}
            
            \item {\emph{Base Slice Equivariance}} (Definition~\ref{def:equivariant_base_slice}):
            \begin{equation}
            \label{eq:base_slice_equivariance}
                {r_{{{\mathring{\mathcal{X}}}_{a}}}} \circ {{\varphi}_{\mathrm{X}}} = {{\psi}_{\mathrm{X}}} \circ {r_{{{\mathring{\mathcal{X}}}_{a}}}} , \quad \text{for all } {\mathrm{X}} \in {\mathrm{G}} .
            \end{equation}
        \end{enumerate}
        Here ${{\delta}_{\mathrm{X}}} \coloneqq {{\phi}_{\mathrm{X}}} \times {{\varphi}_{\mathrm{X}}}$ is the diagonal action of ${\phi}$ and ${\varphi}$.
    \end{definition}
    
Notably, canonicity is one-sided, depending on the choice of a base slice with equivariance (condition~\textup{(iii)} in Definition~\ref{def:canonical_relative_state_map}) that possesses a compatible action on the relative state space ${\mathcal{C}}$ (Theorem~\ref{thm:preservation_of_base_slice_partition_characterizes_unique_compatible_action}). This choice reflects a preference to impose symmetry rigidity on ${\mathcal{C}}$ that allows global transport. The side of canonicity is the choice of which base slice is equivariant: that from ${\mathcal{A}}$, that from ${\mathcal{B}}$, or both.

    \begin{definition}[Bi-Canonical Relative State Map]
    \label{def:bi_canonical_relative_state_map}
        With Definition~\ref{def:canonical_relative_state_map}, let ${\chi} : {\mathrm{G}} \times {\mathcal{C}} \to {\mathcal{C}}$ be a smooth, transitive action. A relative state map $r : {\mathcal{A}} \times {\mathcal{B}} \to {\mathcal{C}}$ (Definition~\ref{def:relative_state_map}) satisfying conditions~\textup{(i)} and~\textup{(ii)} in Definition~\ref{def:canonical_relative_state_map} is termed
        \begin{enumerate}[label={\textup{(\alph*)}}]
            \item {\emph{${\mathcal{A}}$-canonical}} under $( ( {\phi} , {{\mathring{\mathcal{X}}}_{a}} ) , ( {\varphi} , {{\mathring{\mathcal{X}}}_{b}} ) , ( {\chi} , {{\mathring{\mathcal{X}}}_{c}} ) )$: the base slice ${r_{{{\mathring{\mathcal{X}}}_{b}}}} : {\mathcal{A}} \to {\mathcal{C}}$ is equivariant under $( {\phi} , {\chi} )$ (Definition~\ref{def:equivariant_base_slice}); equivalently, $( {{\mathcal{X}}_{b}} , {{\mathcal{X}}_{a}} ) \mapsto r ( {{\mathcal{X}}_{a}} , {{\mathcal{X}}_{b}} )$ is a ${\mathcal{C}}$-valued canonical relative state map of ${\mathcal{A}}$ relative to ${\mathcal{B}}$ under $( ( {\varphi} , {{\mathring{\mathcal{X}}}_{b}} ) , ( {\phi} , {{\mathring{\mathcal{X}}}_{a}} ) , ( {\chi} , {{\mathring{\mathcal{X}}}_{c}} ) )$ (Definition~\ref{def:canonical_relative_state_map});
            
            \item {\emph{${\mathcal{B}}$-canonical}} under $( ( {\phi} , {{\mathring{\mathcal{X}}}_{a}} ) , ( {\varphi} , {{\mathring{\mathcal{X}}}_{b}} ) , ( {\psi} , {{\mathring{\mathcal{X}}}_{c}} ) )$: the base slice ${r_{{{\mathring{\mathcal{X}}}_{a}}}} : {\mathcal{B}} \to {\mathcal{C}}$ is equivariant under $( {\varphi} , {\psi} )$ (Definition~\ref{def:equivariant_base_slice}); equivalently, $r$ satisfies Definition~\ref{def:canonical_relative_state_map};
            
            \item {\emph{bi-canonical}} under $( ( {\phi} , {{\mathring{\mathcal{X}}}_{a}} ) , ( {\varphi} , {{\mathring{\mathcal{X}}}_{b}} ) , ( {\chi} , {\psi} , {{\mathring{\mathcal{X}}}_{c}} ) )$: $r$ is both ${\mathcal{A}}$-canonical under $( ( {\phi} , {{\mathring{\mathcal{X}}}_{a}} ) , ( {\varphi} , {{\mathring{\mathcal{X}}}_{b}} ) , ( {\chi} , {{\mathring{\mathcal{X}}}_{c}} ) )$ and ${\mathcal{B}}$-canonical under $( ( {\phi} , {{\mathring{\mathcal{X}}}_{a}} ) , ( {\varphi} , {{\mathring{\mathcal{X}}}_{b}} ) , ( {\psi} , {{\mathring{\mathcal{X}}}_{c}} ) )$.
        \end{enumerate}
    \end{definition}
    
Canonicity indeed embodies structural rigidity: symmetries and base points determine global relative geometry, reducing presentation arbitrariness to the choice of symmetries and base points. The canonical relative state map is, in fact, the unique diagonal invariant extension of a pointed equivariant base slice.

    \begin{theorem}[Stabilizer compatibilities characterize the unique canonical relative state map]
    \label{thm:stabilizer_compatibilities_characterize_canonical_relative_state_map}
        There exists a ${\mathcal{C}}$-valued canonical relative state map $r : {\mathcal{A}} \times {\mathcal{B}} \to {\mathcal{C}}$ of ${\mathcal{B}}$ relative to ${\mathcal{A}}$ under $( ( {\phi} , {{\mathring{\mathcal{X}}}_{a}} ) , ( {\varphi} , {{\mathring{\mathcal{X}}}_{b}} ) , ( {\psi} , {{\mathring{\mathcal{X}}}_{c}} ) )$ (Definition~\ref{def:canonical_relative_state_map}) if and only if the actions satisfy the {\emph{stabilizer compatibilities}}
        \begin{enumerate}[label={\textup{(\roman*)}}]
            \item ${\operatorname{Stab}_{\varphi}} ( {{\mathring{\mathcal{X}}}_{b}} ) \subseteq {\operatorname{Stab}_{\psi}} ( {{\mathring{\mathcal{X}}}_{c}} )$ and
            
            \item ${\operatorname{Stab}_{\phi}} ( {{\mathring{\mathcal{X}}}_{a}} ) \subseteq \ker {\psi}$;
        \end{enumerate}
        and $r$ is then unique and is given by
        \begin{equation}
        \label{eq:canonical_relative_state_map}
            r \left( {\phi}_{\mathrm{X}} \left( {{\mathring{\mathcal{X}}}_{a}} \right) , {\varphi}_{\mathrm{Y}} \left( {{\mathring{\mathcal{X}}}_{b}} \right) \right) = \left( {{\psi}_{{\mathrm{X}}^{-1}}} \circ {{\psi}_{\mathrm{Y}}} \right) \left( {{\mathring{\mathcal{X}}}_{c}} \right) ,
        \end{equation}
        for all ${\mathrm{X}} , {\mathrm{Y}} \in {\mathrm{G}}$.
    \end{theorem}
    \begin{proof}
        The proof is given for the left-action case; the right-action case is analogous under the mirrored composition.
        {\emph{Necessity}}. Conditions~\textup{(i)} and~\textup{(iii)} in Definition~\ref{def:canonical_relative_state_map} give ${r_{{{\mathring{\mathcal{X}}}_{a}}}} ( {{\varphi}_{\mathrm{X}}} ( {{\mathring{\mathcal{X}}}_{b}} ) ) = {{\psi}_{\mathrm{X}}} ( {{\mathring{\mathcal{X}}}_{c}} )$ for all ${\mathrm{X}} \in {\mathrm{G}}$; hence ${\operatorname{Stab}_{\varphi}} ( {{\mathring{\mathcal{X}}}_{b}} ) \subseteq {\operatorname{Stab}_{\psi}} ( {{\mathring{\mathcal{X}}}_{c}} )$, and ${r_{{{\mathring{\mathcal{X}}}_{a}}}}$ is onto ${\mathcal{C}}$ by transitivity of ${\psi}$. Condition~\textup{(ii)} in Definition~\ref{def:canonical_relative_state_map} gives the stabilizer invariance \eqref{eq:stabilizer_invariant_base_slice} in Theorem~\ref{thm:stabilizer_invariance_characterizes_unique_invariant_relative_state_extension}, which with condition~\textup{(iii)} gives ${{\psi}_{\mathrm{S}}} \circ {r_{{{\mathring{\mathcal{X}}}_{a}}}} = {r_{{{\mathring{\mathcal{X}}}_{a}}}}$, whence ${{\psi}_{\mathrm{S}}} = {\operatorname{id}}_{\mathcal{C}}$ for all ${\mathrm{S}} \in {\operatorname{Stab}_{\phi}} ( {{\mathring{\mathcal{X}}}_{a}} )$.
        {\emph{Sufficiency}}. Under~\textup{(i)}, ${{\varphi}_{\mathrm{X}}} ( {{\mathring{\mathcal{X}}}_{b}} ) \mapsto {{\psi}_{\mathrm{X}}} ( {{\mathring{\mathcal{X}}}_{c}} )$ is a well-defined map ${\mathcal{B}} \to {\mathcal{C}}$, since ${\varphi}_{\mathrm{X}} ( {{\mathring{\mathcal{X}}}_{b}} ) = {\varphi}_{{\mathrm{X}} {\mathrm{S}}} ( {{\mathring{\mathcal{X}}}_{b}} )$ for ${\mathrm{S}} \in {\operatorname{Stab}_{\varphi}} ( {{\mathring{\mathcal{X}}}_{b}} ) \subseteq {\operatorname{Stab}_{\psi}} ( {{\mathring{\mathcal{X}}}_{c}} )$, and smooth by descent along the surjective submersion ${{\varphi}_{{\mathring{\mathcal{X}}}_{b}}}$; composed with ${{\varphi}_{{\mathring{\mathcal{X}}}_{b}}}$ it equals the surjective submersion ${{\psi}_{{\mathring{\mathcal{X}}}_{c}}}$, so it is a surjective submersion; it is equivariant under $( {\varphi} , {\psi} )$ by the action axioms; under~\textup{(ii)} it satisfies \eqref{eq:stabilizer_invariant_base_slice}, as ${{\psi}_{\mathrm{S}}} = {\operatorname{id}}_{\mathcal{C}}$ for ${\mathrm{S}} \in \ker {\psi}$. By Theorem~\ref{thm:stabilizer_invariance_characterizes_unique_invariant_relative_state_extension}, its invariant relative state extension \eqref{eq:invariant_relative_state_extension} exists, satisfies conditions~\textup{(i)}-\textup{(iii)} in Definition~\ref{def:canonical_relative_state_map} by construction, and equals \eqref{eq:canonical_relative_state_map} upon substitution.
        {\emph{Uniqueness}}. The base slice is determined as in Necessity, and its invariant relative state extension by Theorem~\ref{thm:stabilizer_invariance_characterizes_unique_invariant_relative_state_extension}.
    \end{proof}

Canonicity basically constitutes an information compression dictated by symmetries: a chosen distinguished representative can, via symmetries, unfold the full structure and information.

    \begin{proposition}[Distinguished compatibility sets and stabilizers characterize canonical partition refinement]
    \label{prop:distinguished_compatibility_sets_and_stabilizers_characterize_canonical_partition_refinement}
        Let $r : {\mathcal{A}} \times {\mathcal{B}} \to {\mathcal{C}}$ and ${\bar{r}} : {\mathcal{A}} \times {\mathcal{B}} \to {\bar{\mathcal{C}}}$ be canonical relative state maps under $( ( {\phi} , {{\mathring{\mathcal{X}}}_{a}} ) , ( {\varphi} , {{\mathring{\mathcal{X}}}_{b}} ) , ( {\psi} , {{\mathring{\mathcal{X}}}_{c}} ) )$ and $( ( {\phi} , {{\mathring{\mathcal{X}}}_{a}} ) , ( {\varphi} , {{\mathring{\mathcal{X}}}_{b}} ) , ( {\bar{\psi}} , {{\mathring{\mathcal{X}}}_{\bar{c}}} ) )$ (Definition~\ref{def:canonical_relative_state_map}), with compatibility partitions ${{\mathfrak{P}}_{r}}$ and ${{\mathfrak{P}}_{\bar{r}}}$ (Definition~\ref{def:compatibility_partition}). Then ${{\mathfrak{P}}_{r}}$ is a refinement of ${{\mathfrak{P}}_{\bar{r}}}$, that is, ${{\mathfrak{P}}_{r}} \preceq {{\mathfrak{P}}_{\bar{r}}}$, if and only if ${{\mathcal{P}}_{r}} ( {{\mathring{\mathcal{X}}}_{c}} ) \subseteq {{\mathcal{P}}_{\bar{r}}} ( {{\mathring{\mathcal{X}}}_{\bar{c}}} )$, and if and only if ${\operatorname{Stab}_{\psi}} ( {{\mathring{\mathcal{X}}}_{c}} ) \subseteq {\operatorname{Stab}_{\bar{\psi}}} ( {{\mathring{\mathcal{X}}}_{\bar{c}}} )$; and then there exists a unique surjective submersion $q : {\mathcal{C}} \to {\bar{\mathcal{C}}}$ such that ${\bar{r}} = q \circ r$ (Theorem~\ref{thm:compatibility_partitions_characterize_relative_state_map_factorization}) with $q$ equivariant under $( {\psi} , {\bar{\psi}} )$, given by
        \begin{equation}
            q \left( {\psi}_{\mathrm{X}} \left( {{\mathring{\mathcal{X}}}_{c}} \right) \right) = {\bar{\psi}}_{\mathrm{X}} \left( {{\mathring{\mathcal{X}}}_{\bar{c}}} \right) , \quad \text{for all } {\mathrm{X}} \in {\mathrm{G}} .
        \end{equation}
        That is, distinguished compatibility sets and stabilizers of ${\psi}$ and ${\bar{\psi}}$ with their inclusions determine full canonical compatibility partitions and canonical partition refinement.
    \end{proposition}
    \begin{proof}
        {\emph{Necessity}}. Refinement at $( {{\mathring{\mathcal{X}}}_{a}} , {{\mathring{\mathcal{X}}}_{b}} )$ and base slice equivariance give the two inclusions in turn.
        {\emph{Sufficiency}}. Stabilizer inclusion makes $q$ well defined, and base slice equivariance with transitivity of ${\varphi}$ gives ${\bar{r}}_{{\mathring{\mathcal{X}}}_{a}} = q \circ r_{{\mathring{\mathcal{X}}}_{a}}$, hence ${\bar{r}} = q \circ r$ by Proposition~\ref{prop:refinement_of_base_slice_partitions_characterizes_factorization_of_invariant_relative_state_extensions}; the action axioms give $q \circ {\psi}_{\mathrm{X}} = {\bar{\psi}}_{\mathrm{X}} \circ q$.
        {\emph{Uniqueness}}. Surjectivity of $r$ determines $q$.
    \end{proof}

Stabilizer inclusion thus orders relative information: equality, product, and minimality respectively characterize faithfulness, completeness, and finest canonicity, one forcing the next.
    
    \begin{proposition}[Stabilizer equality characterizes canonical faithfulness]
    \label{prop:stabilizer_equality_characterizes_canonical_faithfulness}
        The canonical relative state map $r : {\mathcal{A}} \times {\mathcal{B}} \to {\mathcal{C}}$ (Definition~\ref{def:canonical_relative_state_map} and Theorem~\ref{thm:stabilizer_compatibilities_characterize_canonical_relative_state_map}) is
        \begin{enumerate}[label={\textup{(\alph*)}}]
            \item ${\mathcal{A}}$-faithful (type~\textup{(a)} in Definition~\ref{def:faithful_relative_state_map}) if and only if
            \begin{equation}
                {{\operatorname{Stab}_{\psi}} \left( {{\mathring{\mathcal{X}}}_{c}} \right)} = {{\operatorname{Stab}_{\phi}} \left( {{\mathring{\mathcal{X}}}_{a}} \right)} = {\ker {\psi}} ,
            \end{equation}
            in which case ${\Psi}_{{\mathring{\mathcal{X}}}_{c}} \circ {{\varphi}_{{\mathring{\mathcal{X}}}_{b}}} = {{\phi}_{{\mathring{\mathcal{X}}}_{a}}}$;
            
            \item ${\mathcal{B}}$-faithful (type~\textup{(b)} in Definition~\ref{def:faithful_relative_state_map}) if and only if
            \begin{equation}
                {{\operatorname{Stab}_{\psi}} \left( {{\mathring{\mathcal{X}}}_{c}} \right)} = {{\operatorname{Stab}_{\varphi}} \left( {{\mathring{\mathcal{X}}}_{b}} \right)} ,
            \end{equation}
            in which case ${\Phi}_{{\mathring{\mathcal{X}}}_{c}} \circ {{\phi}_{{\mathring{\mathcal{X}}}_{a}}} = {{\varphi}_{{\mathring{\mathcal{X}}}_{b}}}$;
            
            \item bi-faithful (type~\textup{(c)} in Definition~\ref{def:faithful_relative_state_map}) if and only if
            \begin{equation}
            \fulldisplay
                {{\operatorname{Stab}_{\psi}} \left( {{\mathring{\mathcal{X}}}_{c}} \right)} = {{\operatorname{Stab}_{\phi}} \left( {{\mathring{\mathcal{X}}}_{a}} \right)} = {{\operatorname{Stab}_{\varphi}} \left( {{\mathring{\mathcal{X}}}_{b}} \right)} = {\ker {\psi}} ,
            \end{equation}
            in which case ${\Psi}_{{\mathring{\mathcal{X}}}_{c}} = {\Phi}_{{\mathring{\mathcal{X}}}_{c}}^{-1}$ (Corollary~\ref{coro:bi_faithfulness_induces_inverse_compatibility_maps_and_diff}).
        \end{enumerate}
        Here ${\Psi}_{{\mathring{\mathcal{X}}}_{c}}$ and ${\Phi}_{{\mathring{\mathcal{X}}}_{c}}$ are the compatibility maps from ${\mathcal{B}}$ to ${\mathcal{A}}$ and from ${\mathcal{A}}$ to ${\mathcal{B}}$ under $( r , {{\mathring{\mathcal{X}}}_{c}} )$ (Theorem~\ref{thm:faithfulness_induces_reciprocal_map_compatibility_graph}), respectively.
    \end{proposition}
    \begin{proof}
        The proof is given for the left-action case; the right-action case is analogous under the mirrored composition.
        \textup{(a)} Injectivity of $r_{{\mathring{\mathcal{X}}}_{b}}$, \eqref{eq:canonical_relative_state_map}, and Theorem~\ref{thm:stabilizer_compatibilities_characterize_canonical_relative_state_map} give ${\operatorname{Stab}_{\psi}} ( {{\mathring{\mathcal{X}}}_{c}} ) \subseteq {\operatorname{Stab}_{\phi}} ( {{\mathring{\mathcal{X}}}_{a}} ) \subseteq \ker {\psi} \subseteq {\operatorname{Stab}_{\psi}} ( {{\mathring{\mathcal{X}}}_{c}} )$, whence the equalities, under which each $r_{{\varphi}_{\mathrm{Y}} ( {{\mathring{\mathcal{X}}}_{b}} )}$ is the diffeomorphism ${\mathrm{X}} \ker {\psi} \mapsto {{\mathrm{X}}^{-1}} {\mathrm{Y}} \ker {\psi}$ of the Lie group ${\mathrm{G}} / \ker {\psi}$.
        \textup{(b)} Each $r_{{\mathcal{X}}_{a}}$ is a translation followed by the quotient map ${\mathrm{G}} / {\operatorname{Stab}_{\varphi}} ( {{\mathring{\mathcal{X}}}_{b}} ) \to {\mathrm{G}} / {\operatorname{Stab}_{\psi}} ( {{\mathring{\mathcal{X}}}_{c}} )$, a diffeomorphism iff the stabilizers coincide.
        \textup{(c)} follows from~\textup{(a)} and~\textup{(b)}; invariance with Theorem~\ref{thm:faithfulness_induces_reciprocal_map_compatibility_graph} and Corollary~\ref{coro:bi_faithfulness_induces_inverse_compatibility_maps_and_diff} gives the compatibility map identities.
    \end{proof}
    
    \begin{proposition}[Stabilizer product characterizes canonical completeness]
    \label{prop:stabilizer_product_characterizes_canonical_completeness}
        The canonical relative state map $r : {\mathcal{A}} \times {\mathcal{B}} \to {\mathcal{C}}$ (Definition~\ref{def:canonical_relative_state_map} and Theorem~\ref{thm:stabilizer_compatibilities_characterize_canonical_relative_state_map}) is complete under $( {\phi} , {\varphi} )$ (Definition~\ref{def:complete_relative_state_map}) if and only if
        \begin{equation}
        \label{eq:stabilizer_product_characterizes_canonical_completeness}
            {\operatorname{Stab}_{\psi}} \left( {{\mathring{\mathcal{X}}}_{c}} \right) = {\operatorname{Stab}_{\phi}} \left( {{\mathcal{X}}_{a}} \right) {\operatorname{Stab}_{\varphi}} \left( {{\mathring{\mathcal{X}}}_{b}} \right) ,
        \end{equation}
        for all ${{\mathcal{X}}_{a}} \in {\mathcal{A}}$, where ${\operatorname{Stab}_{\phi}} ( {{\mathcal{X}}_{a}} ) {\operatorname{Stab}_{\varphi}} ( {{\mathring{\mathcal{X}}}_{b}} ) \coloneqq \{ {\mathrm{X}} {\mathrm{Y}} \mid {\mathrm{X}} \in {\operatorname{Stab}_{\phi}} ( {{\mathcal{X}}_{a}} ) , {\mathrm{Y}} \in {\operatorname{Stab}_{\varphi}} ( {{\mathring{\mathcal{X}}}_{b}} ) \}$ is the elementwise product. If $r$ is ${\mathcal{A}}$- or ${\mathcal{B}}$-faithful (Definition~\ref{def:faithful_relative_state_map}), then $r$ is complete under $( {\phi} , {\varphi} )$. Moreover, $r$ is infinitesimally complete under $( {\phi} , {\varphi} )$ if and only if the Lie algebra of ${\operatorname{Stab}_{\psi}} ( {{\mathring{\mathcal{X}}}_{c}} )$ is the sum of those of ${\operatorname{Stab}_{\phi}} ( {{\mathcal{X}}_{a}} )$ and ${\operatorname{Stab}_{\varphi}} ( {{\mathring{\mathcal{X}}}_{b}} )$ for all ${{\mathcal{X}}_{a}} \in {\mathcal{A}}$, that is,
        \begin{equation}
        \label{eq:stabilizer_lie_algebra_sum_characterizes_canonical_infinitesimal_completeness}
            \ker {{\operatorname{d}} \left( {{\psi}_{{\mathring{\mathcal{X}}}_{c}}} \right)}_{\mathrm{I}} = \ker {{\operatorname{d}} \left( {{\phi}_{{\mathcal{X}}_{a}}} \right)}_{\mathrm{I}} + \ker {{\operatorname{d}} \left( {{\varphi}_{{\mathring{\mathcal{X}}}_{b}}} \right)}_{\mathrm{I}} ,
        \end{equation}
        for all ${{\mathcal{X}}_{a}} \in {\mathcal{A}}$.
    \end{proposition}
    \begin{proof}
        The proof is given for the left-action case; the right-action case is analogous under the mirrored composition.
        Each ${\operatorname{Stab}_{\phi}} ( {{\mathcal{X}}_{a}} )$, a conjugate of ${\operatorname{Stab}_{\phi}} ( {{\mathring{\mathcal{X}}}_{a}} )$, lies in the normal subgroup $\ker {\psi}$, and ${\operatorname{Stab}_{\varphi}} ( {{\mathring{\mathcal{X}}}_{b}} ) \subseteq {\operatorname{Stab}_{\psi}} ( {{\mathring{\mathcal{X}}}_{c}} )$ (Theorem~\ref{thm:stabilizer_compatibilities_characterize_canonical_relative_state_map}); hence the elementwise product lies in ${\operatorname{Stab}_{\psi}} ( {{\mathring{\mathcal{X}}}_{c}} )$. Inversion preserves all three, so \eqref{eq:stabilizer_product_characterizes_canonical_completeness} is unchanged under reversal of the factors.
        {\emph{Completeness}}. Let ${\mathrm{X}} \in {\mathrm{G}}$. By conditions~\textup{(i)} and~\textup{(iii)} in Definition~\ref{def:canonical_relative_state_map}, the fiber of ${r_{{{\mathring{\mathcal{X}}}_{a}}}}$ through ${{\varphi}_{\mathrm{X}}} ( {{\mathring{\mathcal{X}}}_{b}} )$ comprises all ${{\varphi}_{{\mathrm{X}} {\mathrm{Z}}}} ( {{\mathring{\mathcal{X}}}_{b}} )$ with ${\mathrm{Z}} \in {\operatorname{Stab}_{\psi}} ( {{\mathring{\mathcal{X}}}_{c}} )$, and its orbit of ${\operatorname{Stab}_{\phi}} ( {{\mathring{\mathcal{X}}}_{a}} )$ all ${{\varphi}_{{\mathrm{S}} {\mathrm{X}}}} ( {{\mathring{\mathcal{X}}}_{b}} ) = {{\varphi}_{{\mathrm{X}} {{\mathrm{X}}^{-1}} {\mathrm{S}} {\mathrm{X}}}} ( {{\mathring{\mathcal{X}}}_{b}} )$, where ${{\mathrm{X}}^{-1}} {\mathrm{S}} {\mathrm{X}}$ ranges over ${\operatorname{Stab}_{\phi}} ( {\phi}_{{\mathrm{X}}^{-1}} ( {{\mathring{\mathcal{X}}}_{a}} ) )$. As ${{\varphi}_{\mathrm{Y}}} ( {{\mathring{\mathcal{X}}}_{b}} )$ determines ${\mathrm{Y}}$ up to right multiplication by ${\operatorname{Stab}_{\varphi}} ( {{\mathring{\mathcal{X}}}_{b}} ) \subseteq {\operatorname{Stab}_{\psi}} ( {{\mathring{\mathcal{X}}}_{c}} )$, the two coincide if and only if \eqref{eq:stabilizer_product_characterizes_canonical_completeness} holds at ${\phi}_{{\mathrm{X}}^{-1}} ( {{\mathring{\mathcal{X}}}_{a}} )$; transitivity of ${\phi}$ and ${\varphi}$ and Proposition~\ref{prop:stabilizer_orbits_characterize_completeness_of_invariant_relative_state_extension} give the equivalence.
        {\emph{Infinitesimal Completeness}}. Invariance places the image of the infinitesimal diagonal action at $( {{\mathcal{X}}_{a}} , {{\mathring{\mathcal{X}}}_{b}} )$ in $\ker {{\operatorname{d}} r}_{( {{\mathcal{X}}_{a}} , {{\mathring{\mathcal{X}}}_{b}} )}$, and counting dimensions on the homogeneous spaces (Lemma~\ref{lem:compatibility_set_submanifold}) shows equality if and only if \eqref{eq:stabilizer_lie_algebra_sum_characterizes_canonical_infinitesimal_completeness} holds at ${{\mathcal{X}}_{a}}$, its kernels inheriting the stabilizer inclusions \cite{lee2012smooth}; invariance and transitivity of ${\varphi}$ reduce each pair to such $( {{\mathcal{X}}_{a}} , {{\mathring{\mathcal{X}}}_{b}} )$.
        Finally, by Proposition~\ref{prop:stabilizer_equality_characterizes_canonical_faithfulness} and normality, ${\mathcal{A}}$- or ${\mathcal{B}}$-faithfulness makes a factor in \eqref{eq:stabilizer_product_characterizes_canonical_completeness} equal to ${\operatorname{Stab}_{\psi}} ( {{\mathring{\mathcal{X}}}_{c}} )$, hence completeness.
    \end{proof}
    
The symmetries and base points determine canonicity up to coarsening: each canonical $r$ factors via the finest one, whose stabilizer is the smallest the stabilizer compatibilities admit.

    \begin{proposition}[Stabilizer minimality characterizes the finest canonical relative state map]
    \label{prop:stabilizer_minimality_characterizes_finest_canonical_relative_state_map}
        The canonical relative state map $r : {\mathcal{A}} \times {\mathcal{B}} \to {\mathcal{C}}$ (Definition~\ref{def:canonical_relative_state_map} and Theorem~\ref{thm:stabilizer_compatibilities_characterize_canonical_relative_state_map}) is finest in the class of canonical relative state maps under the same $( ( {\phi} , {{\mathring{\mathcal{X}}}_{a}} ) , ( {\varphi} , {{\mathring{\mathcal{X}}}_{b}} ) )$ (Definition~\ref{def:finest_and_coarsest_relative_state_map}) if and only if ${\operatorname{Stab}_{\psi}} ( {{\mathring{\mathcal{X}}}_{c}} )$ is the smallest closed subgroup of ${\mathrm{G}}$ containing ${\operatorname{Stab}_{\phi}} ( {{\mathcal{X}}_{a}} )$ and ${\operatorname{Stab}_{\varphi}} ( {{\mathring{\mathcal{X}}}_{b}} )$ for all ${{\mathcal{X}}_{a}} \in {\mathcal{A}}$, that is,
        \begin{equation}
        \label{eq:stabilizer_minimality_characterizes_finest_canonical_relative_state_map}
            {\operatorname{Stab}_{\psi}} \left( {{\mathring{\mathcal{X}}}_{c}} \right) = \overline{ \left\langle {\bigcup_{{{\mathcal{X}}_{a}} \in {\mathcal{A}}} {\operatorname{Stab}_{\phi}} \left( {{\mathcal{X}}_{a}} \right)} \cup {{\operatorname{Stab}_{\varphi}} \left( {{\mathring{\mathcal{X}}}_{b}} \right)} \right\rangle } ,
        \end{equation}
        where $\overline{ \langle {\cdot} \rangle }$ denotes the closure of the generated subgroup in ${\mathrm{G}}$. Moreover, such $( {\psi} , {{\mathring{\mathcal{X}}}_{c}} )$ exists for all $( ( {\phi} , {{\mathring{\mathcal{X}}}_{a}} ) , ( {\varphi} , {{\mathring{\mathcal{X}}}_{b}} ) )$.
    \end{proposition}
    \begin{proof}
        The proof is given for the left-action case; the right-action case is analogous under the mirrored composition.
        By transitivity, the stabilizers ${\operatorname{Stab}_{\phi}} ( {{\mathcal{X}}_{a}} )$, ${{\mathcal{X}}_{a}} \in {\mathcal{A}}$, are the conjugates of ${\operatorname{Stab}_{\phi}} ( {{\mathring{\mathcal{X}}}_{a}} )$, and $\ker {\psi}$ is the intersection of those of ${\psi}$; hence the stabilizer compatibilities (Theorem~\ref{thm:stabilizer_compatibilities_characterize_canonical_relative_state_map}) hold if and only if ${\operatorname{Stab}_{\psi}} ( {{\mathring{\mathcal{X}}}_{c}} )$ contains ${\operatorname{Stab}_{\varphi}} ( {{\mathring{\mathcal{X}}}_{b}} )$ and ${\operatorname{Stab}_{\phi}} ( {{\mathcal{X}}_{a}} )$ for all ${{\mathcal{X}}_{a}} \in {\mathcal{A}}$. The right side of \eqref{eq:stabilizer_minimality_characterizes_finest_canonical_relative_state_map} is the stabilizer of its identity coset under the smooth, transitive action of ${\mathrm{G}}$ on its left cosets \cite{lee2012smooth}; this action and coset thus admit a canonical relative state map.
        {\emph{Necessity}}. For a finest $r$, Proposition~\ref{prop:distinguished_compatibility_sets_and_stabilizers_characterize_canonical_partition_refinement} places ${\operatorname{Stab}_{\psi}} ( {{\mathring{\mathcal{X}}}_{c}} )$ in the right side of \eqref{eq:stabilizer_minimality_characterizes_finest_canonical_relative_state_map}, which it contains.
        {\emph{Sufficiency}}. For each canonical relative state map ${\bar{r}}$ under $( ( {\phi} , {{\mathring{\mathcal{X}}}_{a}} ) , ( {\varphi} , {{\mathring{\mathcal{X}}}_{b}} ) , ( {\bar{\psi}} , {{\mathring{\mathcal{X}}}_{\bar{c}}} ) )$, the closed subgroup ${\operatorname{Stab}_{\bar{\psi}}} ( {{\mathring{\mathcal{X}}}_{\bar{c}}} )$ contains these stabilizers, hence ${\operatorname{Stab}_{\psi}} ( {{\mathring{\mathcal{X}}}_{c}} )$, and Proposition~\ref{prop:distinguished_compatibility_sets_and_stabilizers_characterize_canonical_partition_refinement} gives ${{\mathfrak{P}}_{r}} \preceq {{\mathfrak{P}}_{\bar{r}}}$; the canonical relative state map on the left cosets is thus finest, giving existence.
    \end{proof}
    
Classical errors underlying geometric observers and tracking controllers \cite{bullo1995proportional, bonnabel2009non, lee2010geometric, mahony2013observers, mahony2020equivariant, van2022equivariant, hampsey2023exploiting, hampsey2023tracking} arise as, or via, canonical relative state maps (Definition~\ref{def:canonical_relative_state_map}). Under specific design choices, the canonicity axioms uniquely induce their forms. Meanwhile, the invariant Lie group error and the intrinsic EqF/EqR error below are faithful, hence complete (Proposition~\ref{prop:stabilizer_product_characterizes_canonical_completeness}) and thereby the finest in the class of relative state maps invariant under the same actions (Propositions~\ref{prop:infinitesimal_completeness_and_transitivity_on_components_characterize_completeness} and~\ref{prop:stabilizer_minimality_characterizes_finest_canonical_relative_state_map}): each such relative state map, canonical or not, factors through the corresponding form, and no such invariant relative state map retains more relative information.

    \begin{proposition}[Canonicity induces the invariant Lie group errors]
    \label{prop:canonicity_induces_lie_group_error}
        Let ${\mathrm{G}}$ be a Lie group. Choose ${\mathcal{A}} = {\mathcal{B}} = {\mathcal{C}} = {\mathcal{G}}$ (${\mathrm{G}}$-torsor), ${{\mathring{\mathcal{X}}}_{a}} = {{\mathring{\mathcal{X}}}_{b}} = {{\mathring{\mathcal{X}}}_{c}} = {\mathrm{I}}$ (identity), and ${\phi} = {\varphi} = {\psi} = L$ (left translation). The ${\mathcal{G}}$-valued canonical relative state map of ${\mathcal{G}}$ relative to ${\mathcal{G}}$ under $( ( L , {\mathrm{I}} ) , ( L , {\mathrm{I}} ) , ( L , {\mathrm{I}} ) )$ (Definition~\ref{def:canonical_relative_state_map}), ${{r}^{L}} : {\mathcal{G}} \times {\mathcal{G}} \to {\mathcal{G}}$, exists, is bi-faithful (Definition~\ref{def:faithful_relative_state_map}), is unique and is given by ${{r}^{L}} ( {{\mathrm{X}}_{a}} , {{\mathrm{X}}_{b}} ) = {{\mathrm{X}}_{a}^{-1}} {{\mathrm{X}}_{b}}$; the right-translation case is analogous, yielding ${{r}^{R}} ( {{\mathrm{X}}_{a}} , {{\mathrm{X}}_{b}} ) = {{\mathrm{X}}_{b}} {{\mathrm{X}}_{a}^{-1}}$.
    \end{proposition}
    \begin{proof}
        Both stabilizer compatibilities in Theorem~\ref{thm:stabilizer_compatibilities_characterize_canonical_relative_state_map} hold trivially, since translations are free, whence existence. For the left-translation case, conditions~\textup{(i)}, \textup{(ii)}, and~\textup{(iii)} in Definition~\ref{def:canonical_relative_state_map} force: ${{r}^{L}} ( {\mathrm{I}} , {\mathrm{I}} ) = {\mathrm{I}}$, ${{r}^{L}} ( L_{\mathrm{Z}} ( {{\mathrm{X}}_{a}} ) , L_{\mathrm{Z}} ( {{\mathrm{X}}_{b}} ) ) = {{r}^{L}} ( {{\mathrm{X}}_{a}} , {{\mathrm{X}}_{b}} )$, and ${{r}^{L}} ( {\mathrm{I}} , L_{\mathrm{Z}} ( {{\mathrm{X}}_{b}} ) ) = L_{\mathrm{Z}} ( {{r}^{L}} ( {\mathrm{I}} , {{\mathrm{X}}_{b}} ) )$. Setting ${{\mathrm{X}}_{b}} = {\mathrm{I}}$ then yields ${{r}^{L}} ( {\mathrm{I}} , {\mathrm{Z}} ) = L_{\mathrm{Z}} ( {{r}^{L}} ( {\mathrm{I}} , {\mathrm{I}} ) ) = {\mathrm{Z}}$. Condition~\textup{(ii)} in Definition~\ref{def:canonical_relative_state_map}, applied with the unique ${\mathrm{Z}} \in {\mathrm{G}}$ such that $L_{\mathrm{Z}} ( {{\mathrm{X}}_{a}} ) = {\mathrm{I}}$, namely ${\mathrm{Z}} = {{\mathrm{X}}_{a}^{-1}}$ (as a group element under the torsor action), and the above equalities, forces ${{r}^{L}} ( {{\mathrm{X}}_{a}} , {{\mathrm{X}}_{b}} ) = {{r}^{L}} ( L_{{\mathrm{X}}_{a}^{-1}} ( {{\mathrm{X}}_{a}} ) , L_{{\mathrm{X}}_{a}^{-1}} ( {{\mathrm{X}}_{b}} ) ) = {{r}^{L}} ( {\mathrm{I}} , {{\mathrm{X}}_{a}^{-1}} {{\mathrm{X}}_{b}} ) = {{\mathrm{X}}_{a}^{-1}} {{\mathrm{X}}_{b}}$. Faithfulness follows from Proposition~\ref{prop:stabilizer_equality_characterizes_canonical_faithfulness}. The right-translation case follows analogously, giving ${{r}^{R}} ( {{\mathrm{X}}_{a}} , {{\mathrm{X}}_{b}} ) = {{\mathrm{X}}_{b}} {{\mathrm{X}}_{a}^{-1}}$.
    \end{proof}
    
    \begin{proposition}[Canonicity induces the intrinsic EqF/EqR errors]
    \label{prop:canonicity_induces_eqf_error}
        Let ${\mathrm{G}}$ be a Lie group. Choose ${\mathcal{A}} = {\mathcal{G}}$ (${\mathrm{G}}$-torsor), ${\mathcal{B}} = {\mathcal{C}} = {\mathcal{M}}$ (homogeneous space), ${{\mathring{\mathcal{X}}}_{a}} = {\mathrm{I}}$ (identity), ${{\mathring{\mathcal{X}}}_{b}} = {{\mathring{\mathcal{X}}}_{c}} = {\mathring{\xi}}$ (origin), and ${\phi} = {R}$ (right translation), ${\varphi} = {\psi}$ (transitive right action). The ${\mathcal{M}}$-valued canonical relative state map of ${\mathcal{M}}$ relative to ${\mathcal{G}}$ under $( ( R , {\mathrm{I}} ) , ( {\varphi} , {\mathring{\xi}} ) , ( {\varphi} , {\mathring{\xi}} ) )$ (Definition~\ref{def:canonical_relative_state_map}), $r : {\mathcal{G}} \times {\mathcal{M}} \to {\mathcal{M}}$, exists, is ${\mathcal{B}}$-faithful (Definition~\ref{def:faithful_relative_state_map}), is unique and is given by $r ( {{\mathrm{X}}_{a}} , {\xi} ) = {\varphi}_{{\mathrm{X}}_{a}^{-1}} ( {\xi} )$; the left-action case is analogous, also yielding $r ( {{\mathrm{X}}_{a}} , {\xi} ) = {\varphi}_{{\mathrm{X}}_{a}^{-1}} ( {\xi} )$.
    \end{proposition}
    \begin{proof}
        Both stabilizer compatibilities in Theorem~\ref{thm:stabilizer_compatibilities_characterize_canonical_relative_state_map} hold, the second since the right translation ${R}$ is free, and the first with equality since ${\varphi} = {\psi}$ with the common origin ${\mathring{\xi}}$, whence existence. For the right-action case, conditions~\textup{(i)}, \textup{(ii)}, and~\textup{(iii)} in Definition~\ref{def:canonical_relative_state_map} force: $r ( {\mathrm{I}} , {\mathring{\xi}} ) = {\mathring{\xi}}$, $r ( R_{\mathrm{Z}} ( {{\mathrm{X}}_{a}} ) , {\varphi}_{\mathrm{Z}} ( {\xi} ) ) = r ( {{\mathrm{X}}_{a}} , {\xi} )$, and $r ( {\mathrm{I}} , {\varphi}_{\mathrm{Z}} ( {\xi} ) ) = {\varphi}_{\mathrm{Z}} ( r ( {\mathrm{I}} , {\xi} ) )$. Setting ${\xi} = {\mathring{\xi}}$ then yields $r ( {\mathrm{I}} , {\varphi}_{\mathrm{Z}} ( {\mathring{\xi}} ) ) = {\varphi}_{\mathrm{Z}} ( r ( {\mathrm{I}} , {\mathring{\xi}} ) ) = {\varphi}_{\mathrm{Z}} ( {\mathring{\xi}} )$, then $r ( {\mathrm{I}} , {\xi} ) = {\xi}$ for all ${\xi} \in {\mathcal{M}}$ by transitivity of ${\varphi}$. Condition~\textup{(ii)} in Definition~\ref{def:canonical_relative_state_map}, applied with the unique ${\mathrm{Z}} \in {\mathrm{G}}$ such that $R_{\mathrm{Z}} ( {{\mathrm{X}}_{a}} ) = {\mathrm{I}}$, namely ${\mathrm{Z}} = {{\mathrm{X}}_{a}^{-1}}$ (as a group element under the torsor action), and the above equalities, forces $r ( {{\mathrm{X}}_{a}} , {\xi} ) = r ( R_{{\mathrm{X}}_{a}^{-1}} ( {{\mathrm{X}}_{a}} ) , {\varphi}_{{\mathrm{X}}_{a}^{-1}} ( {\xi} ) ) = r ( {\mathrm{I}} , {\varphi}_{{\mathrm{X}}_{a}^{-1}} ( {\xi} ) ) = {\varphi}_{{\mathrm{X}}_{a}^{-1}} ( {\xi} )$. Faithfulness follows from Proposition~\ref{prop:stabilizer_equality_characterizes_canonical_faithfulness}. The left-action case follows analogously, also giving $r ( {{\mathrm{X}}_{a}} , {\xi} ) = {\varphi}_{{\mathrm{X}}_{a}^{-1}} ( {\xi} )$.
    \end{proof}

Canonicity may discard relative information: once the stabilizer of ${{\mathring{\mathcal{X}}}_{c}}$ exceeds its minimal choice (Proposition~\ref{prop:stabilizer_minimality_characterizes_finest_canonical_relative_state_map}), faithfulness, completeness, and finest canonicity all fail.
    
    \begin{example}[Canonical Relative Boresight]
    \label{ex:canonical_relative_boresight}
        Let ${\mathrm{G}} = {{\mathrm{SE}}(3)} \ni ( {\mathrm{R}} , {\mathrm{t}} )$, ${\mathrm{N}} \coloneqq \{ ( {\mathrm{I}} , {\mathrm{t}} ) \mid {\mathrm{t}} \in {{\mathbb{R}}^{3}} \}$, and ${\mathrm{K}} \coloneqq \{ ( {\mathrm{R}} , {\mathrm{t}} ) \mid {\mathrm{R}} {\bm{e}}_{3} = {\bm{e}}_{3} \}$. Choose ${\mathcal{A}} = {\mathcal{B}} = {{\mathcal{SO}}(3)}$ (attitude), ${\mathcal{C}} = {{\mathcal{S}}^{2}}$ (boresight), ${{\mathring{\mathcal{X}}}_{a}} = {{\mathring{\mathcal{X}}}_{b}} = {\mathrm{I}}$ (identity), ${{\mathring{\mathcal{X}}}_{c}} = {\bm{e}}_{3}$ (reference axis), and ${\phi} = {\varphi} : {{\mathrm{SE}}(3)} \times {{\mathcal{SO}}(3)} \to {{\mathcal{SO}}(3)} , ( ( {\mathrm{R}} , {\mathrm{t}} ) , {\bm{\mathcal{R}}} ) \mapsto {\mathrm{R}} {\bm{\mathcal{R}}}$ and ${\psi} : {{\mathrm{SE}}(3)} \times {{\mathcal{S}}^{2}} \to {{\mathcal{S}}^{2}} , ( ( {\mathrm{R}} , {\mathrm{t}} ) , {\bm{\eta}} ) \mapsto {\mathrm{R}} {\bm{\eta}}$. Both conditions of Theorem~\ref{thm:stabilizer_compatibilities_characterize_canonical_relative_state_map} hold: ${\operatorname{Stab}_{\phi}} ( {{\mathring{\mathcal{X}}}_{a}} ) = {\operatorname{Stab}_{\varphi}} ( {{\mathring{\mathcal{X}}}_{b}} ) = \ker {\psi} = {\mathrm{N}} \subsetneq {\mathrm{K}} = {\operatorname{Stab}_{\psi}} ( {{\mathring{\mathcal{X}}}_{c}} )$. The ${{\mathcal{S}}^{2}}$-valued canonical relative state map of ${{\mathcal{SO}}(3)}$ relative to ${{\mathcal{SO}}(3)}$ under $( ( {\phi} , {\mathrm{I}} ) , ( {\phi} , {\mathrm{I}} ) , ( {\psi} , {\bm{e}}_{3} ) )$ (Definition~\ref{def:canonical_relative_state_map}), $r : {{\mathcal{SO}}(3)} \times {{\mathcal{SO}}(3)} \to {{\mathcal{S}}^{2}}$, exists, is neither ${\mathcal{A}}$- nor ${\mathcal{B}}$-faithful (Proposition~\ref{prop:stabilizer_equality_characterizes_canonical_faithfulness}), is unique and is given by $r ( {{\bm{\mathcal{R}}}_{a}} , {{\bm{\mathcal{R}}}_{b}} ) = {{\bm{\mathcal{R}}}_{a}^{\top}} {{\bm{\mathcal{R}}}_{b}} {\bm{e}}_{3}$, the boresight of frame $b$ in frame $a$. Both ${\phi}$ and ${\varphi}$ are nonfree through their common ineffective translation kernel ${\mathrm{N}}$. Moreover, $r = q \circ {\bar{r}}$ factors through the relative attitude ${\bar{r}} ( {{\bm{\mathcal{R}}}_{a}} , {{\bm{\mathcal{R}}}_{b}} ) = {{\bm{\mathcal{R}}}_{a}^{\top}} {{\bm{\mathcal{R}}}_{b}}$ (Proposition~\ref{prop:canonicity_induces_lie_group_error}) and the noninjective submersion factor $q ( {\bm{\mathcal{R}}} ) = {\bm{\mathcal{R}}} {\bm{e}}_{3}$ onto ${{\mathrm{SO}}(3)} / {{\mathrm{SO}}(2)} \simeq {{\mathcal{S}}^{2}}$. The inclusion ${\mathrm{N}} \subsetneq {\mathrm{K}}$ induces the strict refinement ${{\mathfrak{P}}_{\bar{r}}} \prec {{\mathfrak{P}}_{r}}$ (Theorem~\ref{thm:compatibility_partitions_characterize_relative_state_map_factorization} and Proposition~\ref{prop:distinguished_compatibility_sets_and_stabilizers_characterize_canonical_partition_refinement}); the fibers of $q$ and of both partial maps of $r$ are diffeomorphic to ${\mathrm{K}} / {\mathrm{N}} \simeq {{\mathcal{SO}}(2)}$. Accordingly, ${\bar{r}}$, canonical under $( ( {\phi} , {\mathrm{I}} ) , ( {\phi} , {\mathrm{I}} ) , ( {\phi} , {\mathrm{I}} ) )$, is complete under $( {\phi} , {\varphi} )$ and finest in the class of canonical relative state maps under $( ( {\phi} , {\mathrm{I}} ) , ( {\phi} , {\mathrm{I}} ) )$ (Propositions~\ref{prop:stabilizer_product_characterizes_canonical_completeness} and~\ref{prop:stabilizer_minimality_characterizes_finest_canonical_relative_state_map}), whereas $r$ is neither, since ${\mathrm{N}} {\mathrm{N}} = {\mathrm{N}} \subsetneq {\mathrm{K}}$. Here ${\mathrm{N}}$ represents redundant symmetry parameters, and ${\mathrm{K}} / {\mathrm{N}}$ represents the freedom of relative attitude discarded by the boresight (Remark~\ref{rem:compatibility_partition_and_relative_info}).
    \end{example}
    
Handedness is no mere convention for relative states: left and right canonical Lie group errors (Proposition~\ref{prop:canonicity_induces_lie_group_error}) are comparable only when they coincide, that is, for Abelian ${\mathrm{G}}$.
    
    \begin{corollary}[Bilateral Lie group canonicity and Abelianity characterize compatibility partition coincidence]
    \label{coro:bilateral_Lie_group_canonicity_and_Abelianity_characterize_compatibility_partition_coincidence}
        Let ${{r}^{L}}$ and ${{r}^{R}}$ be the canonical relative state maps under the left and right translations (Definition~\ref{def:canonical_relative_state_map} and Proposition~\ref{prop:canonicity_induces_lie_group_error}), with compatibility partitions ${{\mathfrak{P}}_{{r}^{L}}}$ and ${{\mathfrak{P}}_{{r}^{R}}}$ (Definition~\ref{def:compatibility_partition}). Then ${{\mathfrak{P}}_{{r}^{L}}}$ and ${{\mathfrak{P}}_{{r}^{R}}}$ are coincident, that is, ${{\mathfrak{P}}_{{r}^{L}}} = {{\mathfrak{P}}_{{r}^{R}}}$, if and only if ${{r}^{L}} = {{r}^{R}}$, equivalently, ${\mathrm{G}}$ is Abelian; otherwise, ${{\mathfrak{P}}_{{r}^{L}}}$ and ${{\mathfrak{P}}_{{r}^{R}}}$ are incomparable, that is, ${{\mathfrak{P}}_{{r}^{L}}} \parallel {{\mathfrak{P}}_{{r}^{R}}}$.
    \end{corollary}
    \begin{proof}
        {\emph{Necessity}}. Coincidence gives ${{r}^{R}} = q \circ {{r}^{L}}$ by Theorem~\ref{thm:compatibility_partitions_characterize_relative_state_map_factorization}. Since ${{r}^{L}} ( {\mathrm{I}} , {\mathrm{X}} ) = {{r}^{R}} ( {\mathrm{I}} , {\mathrm{X}} ) = {\mathrm{X}}$ for all ${\mathrm{X}} \in {\mathrm{G}}$, $q = {\operatorname{id}}_{\mathcal{G}}$; hence ${{r}^{L}} = {{r}^{R}}$. By Proposition~\ref{prop:canonicity_induces_lie_group_error}, this equality holds if and only if ${{\mathrm{X}}_{a}^{-1}} {{\mathrm{X}}_{b}} = {{\mathrm{X}}_{b}} {{\mathrm{X}}_{a}^{-1}}$ for all ${{\mathrm{X}}_{a}} , {{\mathrm{X}}_{b}} \in {\mathrm{G}}$, that is, ${\mathrm{G}}$ is Abelian.
        {\emph{Sufficiency}}. Abelianity gives ${{r}^{L}} = {{r}^{R}}$ and coincident compatibility partitions.
        Finally, for non-Abelian ${\mathrm{G}}$, bi-faithfulness and Proposition~\ref{prop:same_side_faithfulness_precludes_strict_refinement} give incomparability.
    \end{proof}

Swapping the side of canonicity inverts the symmetry: the base slice from ${\mathcal{A}}$ of a ${\mathcal{B}}$-canonical $r$ is ${\phi}_{\mathrm{X}} ( {{\mathring{\mathcal{X}}}_{a}} ) \mapsto {{\psi}_{{\mathrm{X}}^{-1}}} ( {{\mathring{\mathcal{X}}}_{c}} )$ (Theorem~\ref{thm:stabilizer_compatibilities_characterize_canonical_relative_state_map}), so that bi-canonicity (Definition~\ref{def:bi_canonical_relative_state_map}) holds just when inversion descends from ${\mathrm{G}}$ to ${\mathcal{C}}$ along the orbit map ${{\psi}_{{\mathring{\mathcal{X}}}_{c}}}$, that is, when ${\operatorname{Stab}_{\psi}} ( {{\mathring{\mathcal{X}}}_{c}} )$ is normal. Both sides then act on ${\mathcal{C}}$ by commuting translations, as ${\mathrm{G}}$ acts on itself.

    \begin{theorem}[Stabilizer normality characterizes bi-canonicity]
    \label{thm:stabilizer_normality_characterizes_bi_canonicity}
        Let $r : {\mathcal{A}} \times {\mathcal{B}} \to {\mathcal{C}}$ be the canonical relative state map (Definition~\ref{def:canonical_relative_state_map} and Theorem~\ref{thm:stabilizer_compatibilities_characterize_canonical_relative_state_map}). There exists a smooth, transitive action ${\chi} : {\mathrm{G}} \times {\mathcal{C}} \to {\mathcal{C}}$, termed the {\emph{contragredient action}} of ${\psi}$ at ${{\mathring{\mathcal{X}}}_{c}}$, such that $r$ is bi-canonical under $( ( {\phi} , {{\mathring{\mathcal{X}}}_{a}} ) , ( {\varphi} , {{\mathring{\mathcal{X}}}_{b}} ) , ( {\chi} , {\psi} , {{\mathring{\mathcal{X}}}_{c}} ) )$ (Definition~\ref{def:bi_canonical_relative_state_map}) if and only if ${\operatorname{Stab}_{\psi}} ( {{\mathring{\mathcal{X}}}_{c}} )$ is a normal subgroup of ${\mathrm{G}}$, that is, ${\operatorname{Stab}_{\psi}} ( {{\mathring{\mathcal{X}}}_{c}} ) \trianglelefteq {\mathrm{G}}$, and if and only if ${\operatorname{Stab}_{\psi}} ( {{\mathring{\mathcal{X}}}_{c}} ) = \ker {\psi}$; and ${\chi}$ is then unique, commutes with ${\psi}$, and is given by
        \begin{equation}
        \label{eq:contragredient_action}
            {{\chi}_{\mathrm{X}}} \left( {{\psi}_{\mathrm{Y}}} \left( {{\mathring{\mathcal{X}}}_{c}} \right) \right) = \left( {{\psi}_{\mathrm{Y}}} \circ {{\psi}_{{\mathrm{X}}^{-1}}} \right) \left( {{\mathring{\mathcal{X}}}_{c}} \right) ,
        \end{equation}
        for all ${\mathrm{X}} , {\mathrm{Y}} \in {\mathrm{G}}$. If $r$ is ${\mathcal{A}}$-faithful (Definition~\ref{def:faithful_relative_state_map}), then the above normality holds and ${{\chi}_{\mathrm{X}}} = {r_{{{\mathring{\mathcal{X}}}_{b}}}} \circ {{\phi}_{\mathrm{X}}} \circ {r_{{\mathring{\mathcal{X}}}_{b}}^{-1}}$.
    \end{theorem}
    \begin{proof}
        The proof is given for the left-action case; the right-action case is analogous under the mirrored composition.
        By transitivity of ${\psi}$, $\ker {\psi}$ is the intersection of the conjugates of ${\operatorname{Stab}_{\psi}} ( {{\mathring{\mathcal{X}}}_{c}} )$; hence ${\operatorname{Stab}_{\psi}} ( {{\mathring{\mathcal{X}}}_{c}} ) \trianglelefteq {\mathrm{G}}$ if and only if ${\operatorname{Stab}_{\psi}} ( {{\mathring{\mathcal{X}}}_{c}} ) = \ker {\psi}$. By \eqref{eq:canonical_relative_state_map}, ${r_{{{\mathring{\mathcal{X}}}_{b}}}} ( {\phi}_{{\mathrm{Y}}^{-1}} ( {{\mathring{\mathcal{X}}}_{a}} ) ) = {{\psi}_{\mathrm{Y}}} ( {{\mathring{\mathcal{X}}}_{c}} )$ and ${r_{{{\mathring{\mathcal{X}}}_{b}}}} ( {\phi}_{\mathrm{X}} ( {\phi}_{{\mathrm{Y}}^{-1}} ( {{\mathring{\mathcal{X}}}_{a}} ) ) ) = {{\psi}_{\mathrm{Y}}} ( {{\psi}_{{\mathrm{X}}^{-1}}} ( {{\mathring{\mathcal{X}}}_{c}} ) )$ for all ${\mathrm{X}} , {\mathrm{Y}} \in {\mathrm{G}}$; by transitivity of ${\phi}$, the ${\mathcal{B}}$-canonical $r$ is thus bi-canonical under a smooth, transitive action ${\chi}$ if and only if ${\chi}$ satisfies \eqref{eq:contragredient_action}.
        {\emph{Necessity}}. For ${\mathrm{S}} \in {\operatorname{Stab}_{\psi}} ( {{\mathring{\mathcal{X}}}_{c}} )$, \eqref{eq:contragredient_action} at ${\mathrm{Y}} = {\mathrm{S}}$ and at ${\mathrm{Y}} = {\mathrm{I}}$ gives ${{\psi}_{\mathrm{S}}} ( {{\psi}_{{\mathrm{X}}^{-1}}} ( {{\mathring{\mathcal{X}}}_{c}} ) ) = {{\chi}_{\mathrm{X}}} ( {{\mathring{\mathcal{X}}}_{c}} ) = {{\psi}_{{\mathrm{X}}^{-1}}} ( {{\mathring{\mathcal{X}}}_{c}} )$ for all ${\mathrm{X}} \in {\mathrm{G}}$, whence ${{\psi}_{\mathrm{S}}} = {\operatorname{id}}_{\mathcal{C}}$ by transitivity of ${\psi}$; hence ${\operatorname{Stab}_{\psi}} ( {{\mathring{\mathcal{X}}}_{c}} ) = \ker {\psi}$.
        {\emph{Sufficiency}}. If ${{\psi}_{\mathrm{Y}}} ( {{\mathring{\mathcal{X}}}_{c}} ) = {{\psi}_{\bar{\mathrm{Y}}}} ( {{\mathring{\mathcal{X}}}_{c}} )$, then ${{\mathrm{Y}}^{-1}} {\bar{\mathrm{Y}}} \in {\operatorname{Stab}_{\psi}} ( {{\mathring{\mathcal{X}}}_{c}} ) = \ker {\psi}$ and ${{\psi}_{\bar{\mathrm{Y}}}} = {{\psi}_{\mathrm{Y}}}$, so \eqref{eq:contragredient_action} defines ${\chi}$ independently of the representative ${\mathrm{Y}}$; ${\chi}$ is smooth by descent along the surjective submersion ${\operatorname{id}}_{\mathrm{G}} \times {{\psi}_{{\mathring{\mathcal{X}}}_{c}}}$, inherits the action axioms, handedness, and transitivity from ${\psi}$, and commutes with ${\psi}$.
        {\emph{Uniqueness}}. Transitivity of ${\psi}$ and \eqref{eq:contragredient_action} give ${\chi}$.
        Finally, ${\mathcal{A}}$-faithfulness gives ${\operatorname{Stab}_{\psi}} ( {{\mathring{\mathcal{X}}}_{c}} ) = \ker {\psi}$ (Proposition~\ref{prop:stabilizer_equality_characterizes_canonical_faithfulness}) and makes ${r_{{{\mathring{\mathcal{X}}}_{b}}}}$ a diffeomorphism, giving the conjugation.
    \end{proof}
    
Bi-canonicity ultimately equips ${\mathcal{C}}$ with a quotient Lie group structure: $r$ is the invariant Lie group error ${{r}^{L}}$ or ${{r}^{R}}$ (Proposition~\ref{prop:canonicity_induces_lie_group_error}) on ${\mathcal{C}}$ between the images $r ( {{\mathcal{X}}_{a}} , {{\mathring{\mathcal{X}}}_{b}} )^{-1}$ and $r ( {{\mathring{\mathcal{X}}}_{a}} , {{\mathcal{X}}_{b}} )$ of the two states, and base points merely translate it, while nonnormal stabilizers preclude this structure.

    \begin{corollary}[Bi-canonicity induces Lie group structure on ${\mathcal{C}}$]
    \label{coro:bi_canonicity_induces_lie_group_structure_on_relative_state_space}
        Let $r : {\mathcal{A}} \times {\mathcal{B}} \to {\mathcal{C}}$ be a bi-canonical relative state map under $( ( {\phi} , {{\mathring{\mathcal{X}}}_{a}} ) , ( {\varphi} , {{\mathring{\mathcal{X}}}_{b}} ) , ( {\chi} , {\psi} , {{\mathring{\mathcal{X}}}_{c}} ) )$ (Definition~\ref{def:bi_canonical_relative_state_map}). Then ${\mathcal{C}}$ is a Lie group with identity ${{\mathring{\mathcal{X}}}_{c}}$ under multiplication ${{\psi}_{\mathrm{X}}} ( {{\mathring{\mathcal{X}}}_{c}} ) {{\psi}_{\mathrm{Y}}} ( {{\mathring{\mathcal{X}}}_{c}} ) \coloneqq {{\psi}_{{\mathrm{X}} {\mathrm{Y}}}} ( {{\mathring{\mathcal{X}}}_{c}} )$, in which, for left (or right) actions, ${{\psi}_{\mathrm{X}}}$ is the left (or right) translation by ${{\psi}_{\mathrm{X}}} ( {{\mathring{\mathcal{X}}}_{c}} )$ and ${{\chi}_{\mathrm{X}}}$ is the right (or left) translation by ${{\psi}_{\mathrm{X}}} ( {{\mathring{\mathcal{X}}}_{c}} )^{-1}$; and then
        \begin{enumerate}[label={\textup{(\roman*)}}]
            \item {\emph{Inversion}}: $( {{\mathcal{X}}_{a}} , {{\mathcal{X}}_{b}} ) \mapsto r ( {{\mathcal{X}}_{a}} , {{\mathcal{X}}_{b}} )^{-1}$ is also bi-canonical under $( ( {\phi} , {{\mathring{\mathcal{X}}}_{a}} ) , ( {\varphi} , {{\mathring{\mathcal{X}}}_{b}} ) , ( {\psi} , {\chi} , {{\mathring{\mathcal{X}}}_{c}} ) )$;

            \item {\emph{Composition}}: for each compatible pair $( {{\bar{\mathcal{X}}}_{a}} , {{\bar{\mathcal{X}}}_{b}} )$ under $( r , {{\mathring{\mathcal{X}}}_{c}} )$ (Definition~\ref{def:pointed_relative_state_map_and_compatibility_set}), in the left-action case,
            \begin{equation}
            \label{eq:composition_of_bi_canonical_relative_states}
                r \left( {{\mathcal{X}}_{a}} , {{\mathcal{X}}_{b}} \right) = r \left( {{\mathcal{X}}_{a}} , {{\bar{\mathcal{X}}}_{b}} \right) r \left( {{\bar{\mathcal{X}}}_{a}} , {{\mathcal{X}}_{b}} \right) ,
            \end{equation}
            for all $( {{\mathcal{X}}_{a}} , {{\mathcal{X}}_{b}} ) \in {\mathcal{A}} \times {\mathcal{B}}$; the right-action case is analogous under reversal of the factors;

            \item {\emph{Base Point Transport}}: ${{\psi}_{\mathrm{X}}} \circ {{\chi}_{\mathrm{Y}}} \circ r$ is bi-canonical under $( ( {\phi} , {\phi}_{\mathrm{X}} ( {{\mathring{\mathcal{X}}}_{a}} ) ) , ( {\varphi} , {\varphi}_{\mathrm{Y}} ( {{\mathring{\mathcal{X}}}_{b}} ) ) , ( {\chi} , {\psi} , {{\mathring{\mathcal{X}}}_{c}} ) )$ for all ${\mathrm{X}} , {\mathrm{Y}} \in {\mathrm{G}}$.
        \end{enumerate}
    \end{corollary}
    \begin{proof}
        The proof is given for the left-action case; the right-action case is analogous under the mirrored composition.
        By Theorem~\ref{thm:stabilizer_normality_characterizes_bi_canonicity}, ${\operatorname{Stab}_{\psi}} ( {{\mathring{\mathcal{X}}}_{c}} ) = \ker {\psi}$, a closed normal subgroup of ${\mathrm{G}}$, so ${{\psi}_{{\mathring{\mathcal{X}}}_{c}}}$ induces a diffeomorphism from the Lie group ${\mathrm{G}} / \ker {\psi}$ onto ${\mathcal{C}}$ \cite{lee2012smooth}, under which the stated multiplication is that of ${\mathrm{G}} / \ker {\psi}$. Then ${{\psi}_{\mathrm{X}}} ( {{\psi}_{\mathrm{Y}}} ( {{\mathring{\mathcal{X}}}_{c}} ) ) = {{\psi}_{\mathrm{X}}} ( {{\mathring{\mathcal{X}}}_{c}} ) {{\psi}_{\mathrm{Y}}} ( {{\mathring{\mathcal{X}}}_{c}} )$ and, by identity \eqref{eq:contragredient_action}, ${{\chi}_{\mathrm{X}}} ( {{\psi}_{\mathrm{Y}}} ( {{\mathring{\mathcal{X}}}_{c}} ) ) = {{\psi}_{\mathrm{Y}}} ( {{\mathring{\mathcal{X}}}_{c}} ) {{\psi}_{\mathrm{X}}} ( {{\mathring{\mathcal{X}}}_{c}} )^{-1}$ for all ${\mathrm{X}} , {\mathrm{Y}} \in {\mathrm{G}}$, so inversion interchanges ${\chi}$ and ${\psi}$, and \eqref{eq:canonical_relative_state_map} gives $r ( {\phi}_{\mathrm{X}} ( {{\mathring{\mathcal{X}}}_{a}} ) , {\varphi}_{\mathrm{Y}} ( {{\mathring{\mathcal{X}}}_{b}} ) ) = {{\psi}_{\mathrm{X}}} ( {{\mathring{\mathcal{X}}}_{c}} )^{-1} {{\psi}_{\mathrm{Y}}} ( {{\mathring{\mathcal{X}}}_{c}} )$.
        \textup{(i)} Composed with inversion, a diffeomorphism fixing ${{\mathring{\mathcal{X}}}_{c}}$, $r$ remains a relative state map satisfying conditions~\textup{(i)} and~\textup{(ii)} in Definition~\ref{def:canonical_relative_state_map}, and its base slices from ${\mathcal{A}}$ and ${\mathcal{B}}$ become equivariant under $( {\phi} , {\psi} )$ and $( {\varphi} , {\chi} )$.
        \textup{(ii)} A pair $( {\phi}_{\bar{\mathrm{X}}} ( {{\mathring{\mathcal{X}}}_{a}} ) , {\varphi}_{\bar{\mathrm{Y}}} ( {{\mathring{\mathcal{X}}}_{b}} ) )$ is compatible if and only if ${{\psi}_{\bar{\mathrm{X}}}} ( {{\mathring{\mathcal{X}}}_{c}} ) = {{\psi}_{\bar{\mathrm{Y}}}} ( {{\mathring{\mathcal{X}}}_{c}} )$, whence the inner factors in \eqref{eq:composition_of_bi_canonical_relative_states} cancel.
        \textup{(iii)} Composed with the diffeomorphism ${{\psi}_{\mathrm{X}}} \circ {{\chi}_{\mathrm{Y}}}$, $r$ remains a relative state map invariant under $( {\phi} , {\varphi} )$, and maps $( {\phi}_{\mathrm{X}} ( {{\mathring{\mathcal{X}}}_{a}} ) , {\varphi}_{\mathrm{Y}} ( {{\mathring{\mathcal{X}}}_{b}} ) )$ to ${{\mathring{\mathcal{X}}}_{c}}$ by the above translations. Invariance and base slice equivariance give $r_{{\phi}_{\mathrm{X}} ( {{\mathring{\mathcal{X}}}_{a}} )} = {{\psi}_{{\mathrm{X}}^{-1}}} \circ {r_{{{\mathring{\mathcal{X}}}_{a}}}}$ and $r_{{\varphi}_{\mathrm{Y}} ( {{\mathring{\mathcal{X}}}_{b}} )} = {{\chi}_{{\mathrm{Y}}^{-1}}} \circ {r_{{{\mathring{\mathcal{X}}}_{b}}}}$, so ${{\psi}_{\mathrm{X}}} \circ {{\chi}_{\mathrm{Y}}} \circ r$ has transported base slices ${{\chi}_{\mathrm{Y}}} \circ {r_{{{\mathring{\mathcal{X}}}_{a}}}}$ and ${{\psi}_{\mathrm{X}}} \circ {r_{{{\mathring{\mathcal{X}}}_{b}}}}$, equivariant under $( {\varphi} , {\psi} )$ and $( {\phi} , {\chi} )$ by commutativity.
    \end{proof}
    
    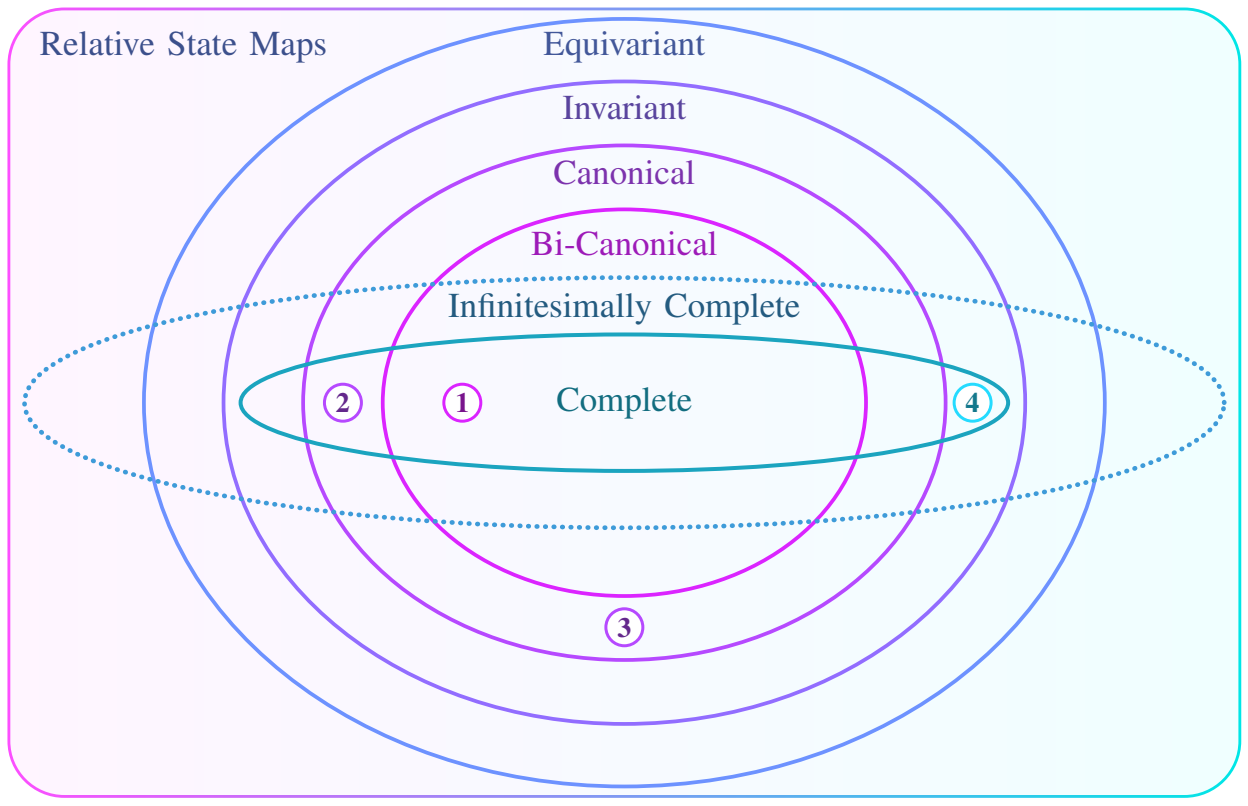
\begin{figure}[!t]
        \centerline{\resizebox{0.45\textwidth}{!}{\input{fig/venn_diag_rsm}}}
        \caption{Classes of relative state maps. Nesting is implication (Definitions~\ref{def:equivariant_relative_state_map}, \ref{def:canonical_relative_state_map}, and~\ref{def:bi_canonical_relative_state_map}, and Proposition~\ref{prop:infinitesimal_completeness_and_transitivity_on_components_characterize_completeness}); infinitesimal completeness forces invariance only under the identity component, leaking out for disconnected Lie groups. Pins mark \ding{172}: the invariant Lie group errors (Proposition~\ref{prop:canonicity_induces_lie_group_error}), \ding{173}: the intrinsic EqF/EqR errors with nonnormal stabilizers (Proposition~\ref{prop:canonicity_induces_eqf_error}), \ding{174}: the canonical relative boresight (Example~\ref{ex:canonical_relative_boresight}), and \ding{175}: the complete invariant relative state extension on the Heisenberg group (Example~\ref{ex:invariant_relative_state_extension_on_heisenberg_group}).}
        \label{fig:venn_diag_rsm}
    \end{figure}
    
Overall, at the state level (Fig.~\ref{fig:venn_diag_rsm}), everything hinges on the compatibility partition: a relative state map is its partition up to reparameterization (Theorem~\ref{thm:compatibility_partitions_characterize_relative_state_map_factorization}), symmetries descend exactly when they preserve the partition (Theorem~\ref{thm:preservation_of_compatibility_partition_characterizes_unique_equivariant_action}), and completeness makes it the finest under invariance (Proposition~\ref{prop:infinitesimal_completeness_and_transitivity_on_components_characterize_completeness}). On homogeneous spaces, invariance packs it down into a stabilizer-invariant base slice (Theorem~\ref{thm:stabilizer_invariance_characterizes_unique_invariant_relative_state_extension}), and canonicity reduces the rest to relations among ${\operatorname{Stab}_{\phi}} ( {{\mathring{\mathcal{X}}}_{a}} )$ (or ${\operatorname{Stab}_{\phi}} ( {{\mathcal{X}}_{a}} )$), ${\operatorname{Stab}_{\varphi}} ( {{\mathring{\mathcal{X}}}_{b}} )$, ${\operatorname{Stab}_{\psi}} ( {{\mathring{\mathcal{X}}}_{c}} )$, and $\ker {\psi}$: inclusion for existence and refinement, equality for faithfulness, product for completeness, Lie algebra sum for infinitesimal completeness, minimality for the finest map, and normality for bi-canonicity (Theorems~\ref{thm:stabilizer_compatibilities_characterize_canonical_relative_state_map} and~\ref{thm:stabilizer_normality_characterizes_bi_canonicity}, and Propositions~\ref{prop:distinguished_compatibility_sets_and_stabilizers_characterize_canonical_partition_refinement}-\ref{prop:stabilizer_minimality_characterizes_finest_canonical_relative_state_map}).

In essence, canonical relative geometry on homogeneous spaces is subgroup geometry, with classical geometric errors as its faithful, hence complete and finest, instances, induced rather than postulated (Propositions~\ref{prop:canonicity_induces_lie_group_error} and~\ref{prop:canonicity_induces_eqf_error}, and Fig.~\ref{fig:venn_diag_rsm}). Symmetries have defined the relative state; the relative system follows from the same compatibility partition coupled with the paired kinematics: relative motion is paired motion modulo the compatibility tangent space (Proposition~\ref{prop:quotient_by_compatibility_tangent_space_characterizes_relative_state_tangent}).
\subsection{Relative Systems and Relative Kinematics}
\label{subsec:rsrk}

The relative structure is set in motion: kinematic systems induce relative kinematics through the differential of $r$, precisely the coupling of the relative state map with paired kinematics.

    \begin{definition}[Relative System and Relative Kinematics]
    \label{def:relative_system_and_kinematics}
        Let $r : {\mathcal{A}} \times {\mathcal{B}} \to {\mathcal{C}}$ be a relative state map (Definition~\ref{def:relative_state_map}). Let $a \coloneqq ( {{\mathbb{R}}_{\geq 0}} , {{\operatorname{T}}{\mathcal{A}}} , {{\mathfrak{B}}^{a}} )$ and $b \coloneqq ( {{\mathbb{R}}_{\geq 0}} , {{\operatorname{T}}{\mathcal{B}}} , {{\mathfrak{B}}^{b}} )$ be two behavioral systems with kinematic models ${f^{a}} : {{\mathcal{U}}^{a}} \to {{\mathfrak{X}} ({\mathcal{A}})} , {u_{a}} \mapsto {f^{a}_{u_{a}}}$, and ${f^{b}} : {{\mathcal{U}}^{b}} \to {{\mathfrak{X}} ({\mathcal{B}})} , {u_{b}} \mapsto {f^{b}_{u_{b}}}$, respectively \cite{mahony2020equivariant}, whose state trajectories ${{\mathcal{X}}_{a}} : {{\mathbb{R}}_{\geq 0}} \to {\mathcal{A}}$ and ${{\mathcal{X}}_{b}} : {{\mathbb{R}}_{\geq 0}} \to {\mathcal{B}}$ under input trajectories ${u_{a}} : {{\mathbb{R}}_{\geq 0}} \to {{\mathcal{U}}^{a}}$ and ${u_{b}} : {{\mathbb{R}}_{\geq 0}} \to {{\mathcal{U}}^{b}}$ satisfy
        \begin{equation*}
            {{\dot{\mathcal{X}}}}_{a} \left( t \right) = {{f^{a}_{u_{a} \left( t \right)}} \left( {{\mathcal{X}}_{a}} \left( t \right) \right)} , \quad {{\dot{\mathcal{X}}}}_{b} \left( t \right) = {{f^{b}_{u_{b} \left( t \right)}} \left( {{\mathcal{X}}_{b}} \left( t \right) \right)} ,
        \end{equation*}
        for all $t \in {{\mathbb{R}}_{\geq 0}}$ (the single parameter $t$ is omitted below). Let ${u_c} \coloneqq ( {u_a} , {u_b} ) \in {{\mathcal{U}}^{c}} \subseteq {{\mathcal{U}}^{a}} \times {{\mathcal{U}}^{b}}$ be {\emph{admissible product inputs}}. The {\emph{relative system}} $c$ induced by $( a , b , r )$ on the relative-state tangent bundle ${{\operatorname{T}} ( {\operatorname{im} r} )}$ of $r$ (Proposition~\ref{prop:quotient_by_compatibility_tangent_space_characterizes_relative_state_tangent}) is the triple
        \begin{equation}
            c \coloneqq \left( {{\mathbb{R}}_{\geq 0}} , {{\operatorname{T}} \left( {\operatorname{im} r} \right)} , {{\mathfrak{B}}^{c}} \right) ,
        \end{equation}
        where the behavior ${{\mathfrak{B}}^{c}}$ comprises all {\emph{relative-state tangent trajectories}} ${{\dot{\mathcal{X}}}_{c}} : {{\mathbb{R}}_{\geq 0}} \to {{\operatorname{T}} ( {\operatorname{im} r} )}$ along {\emph{relative state trajectories}}
        \begin{equation}
            {{\mathcal{X}}_{c}} \coloneqq r \circ \left( {{\mathcal{X}}_{a}} , {{\mathcal{X}}_{b}} \right) : {{\mathbb{R}}_{\geq 0}} \to {\operatorname{im} r}
        \end{equation}
        of all paired state trajectories $( {{\mathcal{X}}_{a}} , {{\mathcal{X}}_{b}} )$ of $a$ and $b$ under input trajectories ${u_c} : {{\mathbb{R}}_{\geq 0}} \to {{\mathcal{U}}^{c}}$. The {\emph{relative kinematics}} induced by $( {f^{a}} , {f^{b}} , r )$ are, pointwise,
        \begin{equation}
        \begin{aligned}
            {{\dot{\mathcal{X}}}_{c}} &= {{\operatorname{d}} r}_{\left( {{\mathcal{X}}_{a}} , {{\mathcal{X}}_{b}} \right)} \left[ \left( {f^{a}_{u_a}} \left( {{\mathcal{X}}_{a}} \right) , {f^{b}_{u_b}} \left( {{\mathcal{X}}_{b}} \right) \right) \right] \\
            &= {{\operatorname{d}} \left( r_{{\mathcal{X}}_{b}} \right)}_{{\mathcal{X}}_{a}} \left[ {f^{a}_{u_{a}}} \left( {{\mathcal{X}}_{a}} \right) \right] + {{\operatorname{d}} \left( r_{{\mathcal{X}}_{a}} \right)}_{{\mathcal{X}}_{b}} \left[ {f^{b}_{u_{b}}} \left( {{\mathcal{X}}_{b}} \right) \right] .
        \end{aligned}
        \end{equation}
        The induced relative kinematics are termed to {\emph{descend}} if there exists a kinematic model ${f^{c}} : {{\mathcal{U}}^{c}} \to {{\mathfrak{X}} ( {\operatorname{im} r} )}$, termed a {\emph{closed relative kinematic model}}, such that
        \begin{equation}
            f^{c}_{u_c} \left( r \left( {{\mathcal{X}}_{a}} , {{\mathcal{X}}_{b}} \right) \right) = {{\operatorname{d}} r}_{\left( {{\mathcal{X}}_{a}} , {{\mathcal{X}}_{b}} \right)} \left[ \left( {f^{a}_{u_a}} \left( {{\mathcal{X}}_{a}} \right) , {f^{b}_{u_b}} \left( {{\mathcal{X}}_{b}} \right) \right) \right] ,
        \end{equation}
        for all $( {{\mathcal{X}}_{a}} , {{\mathcal{X}}_{b}} ) \in {\mathcal{A}} \times {\mathcal{B}}$ and ${u_c} \in {{\mathcal{U}}^{c}}$.
    \end{definition}
    
    \begin{remark}[Induced Relative Kinematics and Descent]
    \label{rem:induced_relative_kinematics_descent}
        The relative system (Definition~\ref{def:relative_system_and_kinematics}) is induced from $a$ and $b$ through $r$ in the behavioral framework \cite{polderman1998introduction, mahony2020equivariant}. In general, however, the induced relative kinematics may explicitly depend on the representative pair $( {{\mathcal{X}}_{a}} , {{\mathcal{X}}_{b}} )$ within the compatibility set ${{\mathcal{P}}_{r}} ( {{\mathcal{X}}_{c}} )$, and hence need not descend to a closed relative kinematic model on ${\operatorname{im} r}$. This is the coupling of relative state map and relative kinematics, as shown in Example~\ref{ex:coupling_of_relative_state_map_and_relative_kinematics}. A structural characterization of descent conditions and a more complete relative systems theory are left for future work.
    \end{remark}
    
Descent interlocks the paired kinematics into a vector field on ${\operatorname{im} r}$, and is thus determined by the compatibility partition, the paired kinematic models, and the admissible product inputs, independently of the parameterization by ${\operatorname{im} r}$.
    
    \begin{proposition}[Compatibility partition coincidence preserves descent]
    \label{prop:compatibility_partition_coincidence_preserves_descent}
        Let $r : {\mathcal{A}} \times {\mathcal{B}} \to {\mathcal{C}}$ and ${\bar{r}} : {\mathcal{A}} \times {\mathcal{B}} \to {\bar{\mathcal{C}}}$ be relative state maps (Definition~\ref{def:relative_state_map}), onto their effective relative state spaces (Remark~\ref{rem:effective_codomain_C}), with coincident compatibility partitions ${{\mathfrak{P}}_{r}}$ and ${{\mathfrak{P}}_{\bar{r}}}$, that is, ${{\mathfrak{P}}_{r}} = {{\mathfrak{P}}_{\bar{r}}}$ (Definition~\ref{def:compatibility_partition}). For the same paired kinematic models $( {f^{a}} , {f^{b}} )$ and admissible product inputs ${u_c} = ( {u_a} , {u_b} )$, the relative kinematics induced by $( {f^{a}} , {f^{b}} , {\bar{r}} )$ descend (Definition~\ref{def:relative_system_and_kinematics}) if and only if the relative kinematics induced by $( {f^{a}} , {f^{b}} , r )$ descend; and then the unique closed relative kinematic models ${f^{c}} : {{\mathcal{U}}^{c}} \to {{\mathfrak{X}} ( {\operatorname{im} r} )}$ and ${f^{\bar{c}}} : {{\mathcal{U}}^{c}} \to {{\mathfrak{X}} ( {\operatorname{im} {\bar{r}}} )}$ satisfy
        \begin{equation}
            f^{\bar{c}}_{u_c} = {{\operatorname{d}} q} \circ f^{c}_{u_c} \circ q^{-1} , \quad \text{for all } {u_c} \in {{\mathcal{U}}^{c}} ,
        \end{equation}
        where $q : {\mathcal{C}} \to {\bar{\mathcal{C}}}$ is the unique diffeomorphism such that ${\bar{r}} = q \circ r$ (Theorem~\ref{thm:compatibility_partitions_characterize_relative_state_map_factorization}). Moreover, for each paired state trajectory, independently of descent, the induced relative state trajectories and relative-state tangent trajectories satisfy
        \begin{equation}
            {{\mathcal{X}}_{\bar{c}}} = q \circ {{\mathcal{X}}_{c}} , \quad {{\dot{\mathcal{X}}}}_{\bar{c}} = {{\operatorname{d}} q} \circ {{\dot{\mathcal{X}}}_{c}} .
        \end{equation}
    \end{proposition}
    \begin{proof}
        Theorem~\ref{thm:compatibility_partitions_characterize_relative_state_map_factorization} gives $q$, and hence ${\operatorname{d}} {\bar{r}} = {\operatorname{d}} q \circ {\operatorname{d}} r$.
        {\emph{Necessity}}. Apply ${\operatorname{d}} ( q^{-1} ) = ( {\operatorname{d}} q )^{-1}$ to the descent identity under ${\bar{r}}$.
        {\emph{Sufficiency}}. Apply ${\operatorname{d}} q$ to that under $r$.
        {\emph{Uniqueness}}. Surjectivity determines both closed relative kinematic models.
        Finally, differentiation gives the trajectory identities.
    \end{proof}
    
    \begin{example}[Coupling of Relative State Map and Relative Kinematics]
    \label{ex:coupling_of_relative_state_map_and_relative_kinematics}
        Let ${\mathrm{G}}$ be the Heisenberg group of Example~\ref{ex:invariant_relative_state_extension_on_heisenberg_group}, with underlying manifold ${\mathcal{A}} = {\mathcal{B}} = {\mathcal{C}} = {{\mathbb{R}}^{3}}$ and identity $0$. Take ${{\mathcal{U}}^{a}} = {{\mathcal{U}}^{b}} = {\mathbb{R}}$ and ${{\mathcal{U}}^{c}} = {{\mathbb{R}}^{2}}$ with ${f^{a}_{u_a}} ( {{\mathcal{X}}_{a}} ) \coloneqq ( 0 , - {{\mathcal{X}}_{a 2}} , - {{\mathcal{X}}_{a 3}} + {{\mathcal{X}}_{a 1}^{2}} + {u_a} )$ and ${f^{b}_{u_b}} ( {{\mathcal{X}}_{b}} ) \coloneqq ( 0 , - {{\mathcal{X}}_{b 2}} , - {{\mathcal{X}}_{b 3}} + {{\mathcal{X}}_{b 1}^{2}} + {u_b} )$ (Definition~\ref{def:relative_system_and_kinematics}). The canonical relative state ${{\mathcal{X}}_{c}} = r ( {{\mathcal{X}}_{a}} , {{\mathcal{X}}_{b}} ) \coloneqq {{\mathcal{X}}_{a}^{-1}} {{\mathcal{X}}_{b}}$ (Proposition~\ref{prop:canonicity_induces_lie_group_error}) satisfies ${{\dot{\mathcal{X}}}_{c}} = ( 0 , - {{\mathcal{X}}_{c 2}} , - {{\mathcal{X}}_{c 3}} + ( 2 {{\mathcal{X}}_{a 1}} + {{\mathcal{X}}_{c 1}} ) {{\mathcal{X}}_{c 1}} + {u_b} - {u_a} )$, which depends on ${{\mathcal{X}}_{a}}$ and fails to descend even when ${u_a} = {u_b}$. Define ${\bar{r}} ( {{\mathcal{X}}_{a}} , {{\mathcal{X}}_{b}} ) \coloneqq {{\mathcal{X}}_{\bar{c}}}$ by ${{\mathcal{X}}_{{\bar{c}} 1}} = {{\mathcal{X}}_{c 1}}$, ${{\mathcal{X}}_{{\bar{c}} 2}} = {{\mathcal{X}}_{c 2}}$, ${{\mathcal{X}}_{{\bar{c}} 3}} = {{\mathcal{X}}_{c 3}} + {{\mathcal{X}}_{a 1}} {{\mathcal{X}}_{b 1}} {{\mathcal{X}}_{c 2}} - ( {{\mathcal{X}}_{a 1}} + {{\mathcal{X}}_{b 1}} ) {{\mathcal{X}}_{c 1}}$. Its partial maps are triangular polynomial diffeomorphisms, so ${\bar{r}}$ is bi-faithful. Its compatibility set ${{\mathcal{P}}_{\bar{r}}} ( 0 )$ is the diagonal, and ${\bar{r}} ( {{\mathcal{X}}_{b}} , {{\mathcal{X}}_{a}} ) = {\bar{r}} ( {{\mathcal{X}}_{a}} , {{\mathcal{X}}_{b}} )^{-1}$. Differentiation gives ${\dot{\mathcal{X}}}_{\bar{c}} = ( 0 , - {{\mathcal{X}}_{{\bar{c}} 2}} , - {{\mathcal{X}}_{{\bar{c}} 3}} + {u_b} - {u_a} )$. The relative kinematics descend to a closed model: the drift flow $( x , y , z ) \mapsto ( x , e^{-t} y , e^{-t} z )$ consists of group automorphisms; the input term is a central invariant vector field. However, ${\bar{r}}$ is invariant only under common $( y , z )$-translations, so no transitive actions make ${\bar{r}}$ diagonally invariant. Finally, both $r$ and ${\bar{r}}$ are bi-faithful with the same zero compatibility set ${{\mathcal{P}}_{r}} ( 0 ) = {{\mathcal{P}}_{\bar{r}}} ( 0 )$. Their different descent properties imply noncoincident compatibility partitions (Proposition~\ref{prop:compatibility_partition_coincidence_preserves_descent}), which are therefore incomparable (Theorem~\ref{thm:compatibility_partitions_characterize_relative_state_map_factorization}, Proposition~\ref{prop:same_side_faithfulness_precludes_strict_refinement}, and Remark~\ref{rem:compatibility_partition_and_relative_info}). The gain in descent and closure is thus structural, not a reparameterization alone: the design of relative state maps selects the compatibility partition, and its coupling with the paired kinematics determines descent.
    \end{example}

    \begin{corollary}[Compatibility tangent space characterizes constancy of relative state trajectory]
    \label{coro:compatibility_tangent_space_characterizes_constancy_of_relative_state_traj}
        Let $r : {\mathcal{A}} \times {\mathcal{B}} \to {\mathcal{C}}$ be a relative state map (Definition~\ref{def:relative_state_map}). A relative state trajectory ${{\mathcal{X}}_{c}}$ (Definition~\ref{def:relative_system_and_kinematics}) is constant if and only if, pointwise,
        \begin{equation*}
            \left( {f^{a}_{u_a}} \left( {{\mathcal{X}}_{a}} \right) , {f^{b}_{u_b}} \left( {{\mathcal{X}}_{b}} \right) \right) \in \ker {{\operatorname{d}} r}_{\left( {{\mathcal{X}}_{a}} , {{\mathcal{X}}_{b}} \right)} = {{\operatorname{T}}_{\left( {{\mathcal{X}}_{a}} , {{\mathcal{X}}_{b}} \right)}} {{\mathcal{P}}_{r}} \left( {{\mathcal{X}}_{c}} \right) ;
        \end{equation*}
        and if ${{\mathcal{X}}_{c}} ( 0 ) = {{\mathring{\mathcal{X}}}_{c}}$, then ${{\mathcal{X}}_{c}}$ is constant if and only if $( {{\mathcal{X}}_{a}} , {{\mathcal{X}}_{b}} )$ remains in the compatibility set ${{\mathcal{P}}_{r}} ( {{\mathring{\mathcal{X}}}_{c}} )$ (Definition~\ref{def:pointed_relative_state_map_and_compatibility_set}). If $r$ is ${\mathcal{B}}$-faithful (Definition~\ref{def:faithful_relative_state_map}) with the compatibility map ${\Phi}_{{\mathcal{X}}_{c}} : {\mathcal{A}} \to {\mathcal{B}}$ under $( r , {{\mathcal{X}}_{c}} )$ (Theorem~\ref{thm:faithfulness_induces_reciprocal_map_compatibility_graph}), then, pointwise,
        \begin{equation}
            {{\dot{\mathcal{X}}}_{c}} = {{\operatorname{d}} \left( r_{{\mathcal{X}}_{a}} \right)}_{{\mathcal{X}}_{b}} \left[ {f^{b}_{u_b}} \left( {{\mathcal{X}}_{b}} \right) - {{\operatorname{d}} \left( {\Phi}_{{\mathcal{X}}_{c}} \right)}_{{\mathcal{X}}_{a}} \left[ {f^{a}_{u_a}} \left( {{\mathcal{X}}_{a}} \right) \right] \right] ;
        \end{equation}
        and ${{\mathcal{X}}_{c}}$ is constant if and only if, pointwise,
        \begin{equation}
            {f^{b}_{u_b}} \left( {{\mathcal{X}}_{b}} \right) = {{\operatorname{d}} \left( {\Phi}_{{\mathcal{X}}_{c}} \right)}_{{\mathcal{X}}_{a}} \left[ {f^{a}_{u_a}} \left( {{\mathcal{X}}_{a}} \right) \right] .
        \end{equation}
    \end{corollary}
    \begin{proof}
        By Definition~\ref{def:relative_system_and_kinematics}, the induced relative state trajectory is constant, that is, ${{\dot{\mathcal{X}}}_{c}} = 0$, if and only if the paired kinematics $( {f^{a}_{u_a}} ( {{\mathcal{X}}_{a}} ) , {f^{b}_{u_b}} ( {{\mathcal{X}}_{b}} ) )$ belong to ${\ker {\operatorname{d}} r}$. Pointwise, $( {{\mathcal{X}}_{a}} , {{\mathcal{X}}_{b}} )$ is compatible under $( r , {{\mathcal{X}}_{c}} )$, so Proposition~\ref{prop:differential_kernel_of_relative_state_map_characterizes_compatibility_tangent} gives $\ker {{\operatorname{d}} r}_{( {{\mathcal{X}}_{a}} , {{\mathcal{X}}_{b}} )} = {{\operatorname{T}}_{( {{\mathcal{X}}_{a}} , {{\mathcal{X}}_{b}} )}} {{\mathcal{P}}_{r}} ( {{\mathcal{X}}_{c}} )$. Since ${{\mathbb{R}}_{\geq 0}}$ is connected, ${{\dot{\mathcal{X}}}_{c}} = 0$ for all $t \in {{\mathbb{R}}_{\geq 0}}$ if and only if ${{\mathcal{X}}_{c}}$ is constant; the compatibility set statement follows from Definition~\ref{def:pointed_relative_state_map_and_compatibility_set}. Under ${\mathcal{B}}$-faithfulness, Proposition~\ref{prop:differential_of_compatibility_map_characterizes_compatibility_tangent} gives ${{\operatorname{d}} ( r_{{\mathcal{X}}_{b}} )}_{{\mathcal{X}}_{a}} = - {{\operatorname{d}} ( r_{{\mathcal{X}}_{a}} )}_{{\mathcal{X}}_{b}} \circ {{\operatorname{d}} ( {\Phi}_{{\mathcal{X}}_{c}} )}_{{\mathcal{X}}_{a}}$; substitution into the relative kinematics gives the result, and ${{\operatorname{d}} ( r_{{\mathcal{X}}_{a}} )}_{{\mathcal{X}}_{b}}$ is an isomorphism.
    \end{proof}
    
    \begin{remark}[Constitutive RSRST Framework]
    \label{rem:constitutive_rsrst_framework}
        The {\emph{relative states and relative systems theory (RSRST)}} proposed here treats observer errors, tracking controller errors, relative navigation states, and coordination variables as manifestations of a unified relative structure with bipartite regularity whose induced evolution defines the corresponding relative system, providing a unified geometric language for estimation, control, coordination, and learning. Each target relation ${{\mathring{\mathcal{X}}}_{c}}$ is held exactly while the paired trajectory remains in ${{\mathcal{P}}_{r}} ( {{\mathring{\mathcal{X}}}_{c}} )$, which under ${\mathcal{B}}$-faithfulness reads ${{\mathcal{X}}_{b}} = {\Phi}_{{\mathring{\mathcal{X}}}_{c}} \circ {{\mathcal{X}}_{a}}$ (Theorem~\ref{thm:faithfulness_induces_reciprocal_map_compatibility_graph} and Corollary~\ref{coro:compatibility_tangent_space_characterizes_constancy_of_relative_state_traj}): estimation, tracking, and coordination aim at its forward invariance and attractivity. Relative states are therefore constitutive, rather than auxiliary, system variables: distinguished properties such as autonomy or linearity arise from the coupling of original kinematics with a chosen, often canonical, relative state map; the group-affine structure is a typical Lie group instance of this insight \cite{barrau2016invariant, welde2026weak1}. This motivates the guiding principle that {\emph{symmetry defines states and systems}}: symmetry selects the meaningful comparison and provides a constructive choice of relative state map, whose coupling with paired kinematics governs the induced relative system. Furthermore, under infinitesimal completeness (Definition~\ref{def:complete_relative_state_map}), that is, the Lie algebra sum \eqref{eq:stabilizer_lie_algebra_sum_characterizes_canonical_infinitesimal_completeness} for canonical $r$ (Proposition~\ref{prop:stabilizer_product_characterizes_canonical_completeness}), the relative state ${{\mathcal{X}}_{c}}$ is constant exactly when both systems move, pointwise, by a common infinitesimal symmetry, that is, $( {f^{a}_{u_a}} ( {{\mathcal{X}}_{a}} ) , {f^{b}_{u_b}} ( {{\mathcal{X}}_{b}} ) ) \in {{\operatorname{d}} ( {{\delta}_{( {{\mathcal{X}}_{a}} , {{\mathcal{X}}_{b}} )}} )}_{\mathrm{I}} [ {\mathfrak{g}} ]$; synchrony \cite{van2026synchronous} is the special case of descent to ${f^{c}} = 0$ under common inputs ${u_a} = {u_b}$. Hence, one compatibility partition governs both levels (Theorem~\ref{thm:compatibility_partitions_characterize_relative_state_map_factorization}): state symmetries (Theorem~\ref{thm:preservation_of_compatibility_partition_characterizes_unique_equivariant_action}) and paired kinematics descend exactly when they respect ${{\mathfrak{P}}_{r}}$, opening up the systems part of RSRST.
    \end{remark}


\section{Relative Navigation under Galilean Symmetry}
\label{sec:relative_navigation}

In this section, we instantiate the proposed RSRST framework in Section~\ref{sec:relative_states_systems_theory_part_i} in relative navigation and demonstrate the structural and practical benefits of a symmetry-intrinsic relative state representation, with frame $w$ chosen to be an inertial frame. A general discussion of equivariant non-inertial systems under Galilean symmetry and the choices of frame $w$ with different gravitational representations are given in \cite{zhao2025equivariant_non_inertial_workshop}.

\subsection{Canonical State Representations in Relative Navigation} \label{sec:nikt_canonical}

It is trivial to represent non-inertial kinematics between two arbitrary frames $a$ and $b$ on the direct product manifold ${\mathcal{M}} \coloneqq {{{\mathcal{SO}}(3)} \times {{\mathbb{R}}^{3}} \times {{\mathbb{R}}^{3}}}$. The state on ${\mathcal{M}}$ is defined as ${{\bm{\mathcal{T}}}_{a b}} \coloneqq {( {{\bm{\mathcal{R}}}_{a b}} , {^{a}{\bm{v}}_{a b}} , {^{a}{\bm{p}}_{a b}} )} \in {\mathcal{M}}$, where ${{\bm{\mathcal{R}}}_{a b}} \in {{\mathcal{SO}}(3)}$, ${^{a}{\bm{v}}_{a b}} \in {{\mathbb{R}}^{3}}$, and ${^{a}{\bm{p}}_{a b}} \in {{\mathbb{R}}^{3}}$ denote the relative rotation, relative velocity, and relative position of $b$ with respect to $a$, respectively. This definition is from the states of $a$ and $b$ with respect to the inertial world frame $w$, i.e., given ${{\bm{\mathcal{T}}}_{w a}} \coloneqq {( {{\bm{\mathcal{R}}}_{w a}} , {^{w}{\bm{v}}_{w a}} , {^{w}{\bm{p}}_{w a}} )} \in {\mathcal{M}}$ and ${{\bm{\mathcal{T}}}_{w b}} \coloneqq {( {{\bm{\mathcal{R}}}_{w b}} , {^{w}{\bm{v}}_{w b}} , {^{w}{\bm{p}}_{w b}} )} \in {\mathcal{M}}$, the conventional definition of the relative states of $b$ with respect to $a$ is:
    \begin{equation}
    \begin{aligned}
    \label{eq:direct_manifold}
        {{\bm{\mathcal{R}}}_{a b}} &\coloneqq {{\bm{\mathcal{R}}}_{w a}^{\top}} {{\bm{\mathcal{R}}}_{w b}}, \\
        {^{a}{\bm{p}}_{a b}} &\coloneqq {{\bm{\mathcal{R}}}_{w a}^{\top}} \left( {^{w}{\bm{p}}_{w b}} - {^{w}{\bm{p}}_{w a}} \right), \\
        {^{a}{\bm{v}}_{a b}} &\coloneqq {^{a}{\dot{\bm{p}}}_{a b}} .
    \end{aligned}
    \end{equation}

In the Galilean symmetry group, group elements can describe the relative transformation between inertial frames. A non-inertial frame can be regarded as an infinite set of inertial frames continuously defined at each time instant. Given frame $a$ defined at time ${{t}_{w a}}$ and frame $b$ defined at time ${{t}_{w b}}$, with respect to the chosen inertial world frame $w$, we can directly construct Galilean frames of $a$ and $b$ with their kinematic states with respect to $w$: ${\bm{{\mathcal{T}}}_{w a}} \coloneqq {( {\bm{{\mathcal{R}}}_{w a}} , {^{w}{\bm{v}}_{w a}} , {^{w}{\bm{p}}_{w a}} , {t_{w a}} )} \in {{\mathcal{SG}(3)}}$ and ${\bm{{\mathcal{T}}}_{w b}} \coloneqq {( {\bm{{\mathcal{R}}}_{w b}} , {^{w}{\bm{v}}_{w b}} , {^{w}{\bm{p}}_{w b}} , {t_{w b}} )} \in {{\mathcal{SG}(3)}}$. In this work, $a$ and $b$ are not necessarily isochronous, i.e., ${t_{w a}} \not\equiv {t_{w b}}$. Crucially, based on Definition~\ref{def:canonical_relative_state_map}, Theorem~\ref{thm:stabilizer_compatibilities_characterize_canonical_relative_state_map}, and Proposition~\ref{prop:canonicity_induces_lie_group_error}, it is natural and straightforward to leverage Galilean spacetime symmetry to represent the relative motion between two Galilean frames $a$ and $b$: choosing ${\mathcal{A}} = {\mathcal{B}} = {\mathcal{C}} = {{\mathcal{SG}}(3)}$, ${{\mathring{\mathcal{X}}}_{a}} = {{\mathring{\mathcal{X}}}_{b}} = {{\mathring{\mathcal{X}}}_{c}} = {\mathrm{I}}$, and ${\phi} = {\varphi} = {\psi} = L$, an ${{\mathcal{SG}}(3)}$-valued canonical relative state representation of ${{\mathcal{SG}}(3)}$ relative to ${{\mathcal{SG}}(3)}$ under $( ( L , {\mathrm{I}} ) , ( L , {\mathrm{I}} ) , ( L , {\mathrm{I}} ) )$ can be defined:
    \begin{equation}
    \label{eq:sg_transformation}
        {{\mathbf{T}}_{a b}} \coloneqq {{\mathbf{T}}_{w a}^{-1}} {{\mathbf{T}}_{w b}} = {\begin{bmatrix} {{\bm{\mathcal{R}}}_{a b}} & {^{a}{\bm{\mu}}_{a b}} & {^{a}{\bm{\eta}}_{a b}} \\ {{\mathbf{0}}^{\top}} & 1 & {t_{a b}} \\ {{\mathbf{0}}^{\top}} & 0 & 1 \end{bmatrix}} \in {{\mathrm{SG}}(3)} ,
    \end{equation}
where in the matrix Lie group form, the different states can be defined through the kinematic states on ${{{\mathcal{SO}}(3)} \times {{\mathbb{R}}^{3}} \times {{\mathbb{R}}^{3}}}$: 
    \begin{equation}
    \begin{aligned}
    \label{eq:sg_state_def}
        {{\bm{\mathcal{R}}}_{a b}} &\coloneqq {{\bm{\mathcal{R}}}_{w a}^{\top}} {{\bm{\mathcal{R}}}_{w b}} , \\
        {^{a}{\bm{\mu}}_{a b}} &\coloneqq {{\bm{\mathcal{R}}}_{w a}^{\top}} \left( {^{w}{\bm{v}}_{w b}} - {^{w}{\bm{v}}_{w a}} \right) , \\
        {^{a}{\bm{\eta}}_{a b}} &\coloneqq {{\bm{\mathcal{R}}}_{w a}^{\top}} \left( {^{w}{\bm{p}}_{w b}} - {^{w}{\bm{p}}_{w a}} - {^{w}{\bm{v}}_{w a}} \left( {t_{w b}} - {t_{w a}} \right) \right), \\
        {t_{a b}} &\coloneqq {t_{w b}} - {t_{w a}} .
    \end{aligned}
    \end{equation}

Notably, the relative states in \eqref{eq:sg_state_def} (i.e., ${^{a}{\bm{\mu}}_{a b}}$ and ${^{a}{\bm{\eta}}_{a b}}$) are different from the relative states in \eqref{eq:direct_manifold} (i.e., ${^{a}{\bm{v}}_{a b}}$ and ${^{a}{\bm{p}}_{a b}}$), stemming from the representation on ${{\mathcal{SG}}(3)}$. As in \cite{zhao2025equivariant_non_inertial_workshop}, we define ${^{a}{\bm{\mu}}_{a b}} \in {{\mathbb{R}}^{3}}$ and ${^{a}{\bm{\eta}}_{a b}} \in {{\mathbb{R}}^{3}}$ as the \textit{relative inertial velocity} and \textit{relative inertial position} of $b$ with respect to $a$, expressed in $a$. ${t_{a b}} \in {\mathbb{R}}$ is the \textit{relative time difference} of $b$ with respect to $a$. Therefore, we need to redefine the state representation on ${\mathcal{M}} \coloneqq {{\mathcal{SG}}(3)}$ as: ${{\bm{\mathcal{T}}}_{a b}} \coloneqq {( {{\bm{\mathcal{R}}}_{a b}} , {^{a}{\bm{\mu}}_{a b}} , {^{a}{\bm{\eta}}_{a b}} , {t_{a b }} )} \in {\mathcal{M}}$, as only relative inertial velocity and position can be represented via transformations on ${{\mathrm{SG}}(3)}$. In summary, ${{\bm{\mathcal{T}}}_{a b}}$ with \eqref{eq:sg_state_def} and ${{\mathbf{T}}_{a b}}$ in \eqref{eq:sg_transformation} are referred to as the \textit{canonical state and transformation representations} on ${{\mathcal{SG}}(3)}$ and ${{\mathrm{SG}}(3)}$.
    \begin{remark}[Canonical Representations on Lie Groups \cite{zhao2025equivariant_non_inertial_workshop}]
    \label{rem:canonical_representation}
        The state representation \eqref{eq:direct_manifold} defined on ${{{\mathcal{SO}}(3)} \times {{\mathbb{R}}^{3}} \times {{\mathbb{R}}^{3}}}$ corresponds to the classical definition of navigation states \cite{savage2000strapdown, groves2013principles}. In contrast, for general non-inertial systems on Lie groups, the canonical representations of relative states stem from well-defined group operations and corresponding group actions. In other words, for non-inertial systems on Lie groups, their state representations should originate from the well-defined group operations and group actions. That is, relative navigation states should be extracted and defined from symmetries, rather than using the predefined relative navigation states on ${{{\mathcal{SO}}(3)} \times {{\mathbb{R}}^{3}} \times {{\mathbb{R}}^{3}}}$ to assemble the corresponding transformations (especially conventional intuition, i.e., the differentiation operation ${\bm{v}} = {\dot{\bm{p}}}$, breaks the intrinsic system symmetry). Significantly, this is also the essential rationale why a ``nontrivial trick'' or an ``auxiliary variable'' must be introduced in \cite{barrau2020mathematical, brossard2021associating} to map the conventional ``relative coordinate velocity'' ${^{a}{\bm{v}}_{a b}}$ onto the ``relative inertial velocity'' ${^{a}{\bm{\mu}}_{a b}}$, which is the canonical representation on ${{\mathrm{SE}}_{2}(3)}$, thus enabling the group-affine kinematics on ${{\mathrm{SE}}_{2}(3)}$. Without such canonical representations, inconsistencies such as ${{\mathbf{T}}_{a b}^{-1}} \neq {{\mathbf{T}}_{b a}}$ or ${{\mathbf{T}}_{a c}} {{\mathbf{T}}_{c b}} \neq {{\mathbf{T}}_{a b}}$ may arise, rendering relative transformations invalid and inconsistent in representing relative motions between arbitrary frames. More critically, this can ultimately cause general systems on Lie groups to lose their intrinsic group-structure-induced linearity and symmetries.
    \end{remark}

Under a symmetry group, the frame state ${\bm{\mathcal{T}}}$ on the group torsor can be equivalently represented by the corresponding transformation ${\mathbf{T}}$ under the translation action. Thus, in the following, we do not explicitly distinguish them, using group elements to represent both states and transformations.
\subsection{Non-Inertial Kinematics and Kinematics Systems on ${{\mathrm{SG}}(3)}$} \label{sec:nikt_nikrt}

The zeroth-, first-, and second-order non-inertial kinematics between two frames on the state space ${{{\mathrm{SO}}(3)} \times {{\mathbb{R}}^{3}} \times {{\mathbb{R}}^{3}}}$ can be found in \cite{landau1976mechanics, goldstein2011classical, zhao2024free-init}. Here, for ${{\mathrm{SG}}(3)}$, we only discuss the case where both frames are non-inertial, as the case where one frame is inertial is relatively trivial and can be included later. The transformation kinematics equations of $a$ and $b$ with respect to $w$ are, respectively: 
    \begin{equation}
    \begin{aligned}
    \label{eq:sg_trans_kinematics1}
        {\dot{\mathbf{T}}_{w a}} = {\mathbf{T}_{w a}} {\mathbf{U}_{w a}} , \quad {\dot{\mathbf{T}}_{w b}} = {\mathbf{T}_{w b}} {\mathbf{U}_{w b}}
    \end{aligned}
    \end{equation}
where ${\mathbf{U}_{w a}} \! = \! {{\bm{u}}_{w a}^{\wedge}} \! = \! ( {[ {^{a}{\bm{\omega}}_{w a}^{\top}} \quad  {^{a}{\bm{a}}_{w a}^{\top}} \quad {\mathbf{0}}^{\top} \quad 1 ]}^{\top} ) ^{\wedge} \! \in \! {{\mathfrak{sg}}(3)}$ and similarly for ${\mathbf{U}_{w b}} \! = \! {{\bm{u}}_{w b}^{\wedge}} \! \in \! {{\mathfrak{sg}}(3)}$. Then the relative spacetime transformation kinematics between $a$ and $b$ is given by \eqref{eq:sg_transformation}:
    \begin{equation}
    \begin{aligned}
    \label{eq:sg_trans_kinematics2}
        {\dot{\mathbf{T}}_{a b}} = {\dot{ \left( {{\mathbf{T}}_{w a}^{-1}} {{\mathbf{T}}_{w b}} \right) }} = {\mathbf{W}} {\mathbf{T}_{a b}} + {\mathbf{T}_{a b}} {\mathbf{U}}
    \end{aligned}
    \end{equation}
where ${\mathbf{W}} \! = \! {\bm{w}}^{\wedge} \! = \! - {\mathbf{U}_{w a}} \! \in \! {{\mathfrak{sg}}(3)}$ and ${\mathbf{U}} \! = \! {\bm{u}}^{\wedge} \! = \! {\mathbf{U}_{w b}} \! \in \! {{\mathfrak{sg}}(3)}$ denote the system inputs. In particular, when frame $a$ or $b$ is inertial, the corresponding input matrix ${\mathbf{W}}$ or ${\mathbf{U}}$ reduces to the zero matrix. Based on \cite{barrau2016invariant} and \cite{barrau2019linear}, the kinematics of the non-inertial system on ${{\mathrm{SG}}(3)}$ in \eqref{eq:sg_trans_kinematics2} is group-affine and exhibits a symmetric and concise structure. Importantly, the kinematics systems on ${{\mathrm{SG}}(3)}$ in \eqref{eq:sg_trans_kinematics1} and \eqref{eq:sg_trans_kinematics2} constitute the left and right trivialization forms, which can directly lead to local vector kinematics in the corresponding vector space ${{\mathbb{R}}^{10}}$ of the Lie algebra ${{\mathfrak{sg}}(3)}$ with simplified forms for integration:
    \begin{lemma}[Local Vector Kinematics of ${{\mathfrak{sg}}(3)}$ \cite{zhao2025equivariant_non_inertial_workshop}]
    \label{lemma:vector_kinematics_sg3}
        The corresponding local vector kinematics on ${{\mathbb{R}}^{10}}$ of the non-inertial systems on ${{\mathrm{SG}}(3)}$ in \eqref{eq:sg_trans_kinematics1} and \eqref{eq:sg_trans_kinematics2} are given by
        \begin{equation}
        \begin{aligned}
        \label{eq:lie_algebra_vector_ode}
            {{\dot{\bm{\xi}}}_{a b}} = {{\mathbf{J}}_{l}^{-1}} \left( {{\bm{\xi}}_{a b}} \right) {\bm{w}} + {{\mathbf{J}}_{r}^{-1}} \left( {{\bm{\xi}}_{a b}} \right) {\bm{u}} 
        \end{aligned}
        \end{equation}
        where $\mathbf{T}_{ab}=\exp(\boldsymbol{\xi}_{ab}^{\wedge})$ on a local logarithm chart, $\mathbf{J}_{l}(\boldsymbol{\xi}_{ab})$ and $\mathbf{J}_{r}(\boldsymbol{\xi}_{ab})$ are the left and right Jacobians of ${{\mathrm{SG}}(3)}$ at ${{\bm{\xi}}_{a b}}$.
    \end{lemma}
    
Based on \cite{barrau2016invariant} and \cite{barrau2019linear}, we have the following:
    \begin{proposition}[Group-Affine Kinematics on ${{\mathrm{SG}}(3)}$ \cite{zhao2025equivariant_non_inertial_workshop}]
    \label{prop:group-affine_kinematics_systems} 
        The non-inertial kinematics \eqref{eq:sg_trans_kinematics2} on ${{\mathrm{SG}}(3)}$ between two non-inertial frames conform to group-affine kinematics. 
    \end{proposition}
\subsection{Inertial Navigation Systems on ${{\mathrm{SG}}(3)}$} \label{sec:nikt_imu}

Unlike Newton-Euler kinematics in Section \ref{sec:nikt_nikrt}, the strapdown Inertial Measurement Unit (IMU) sensor cannot directly measure acceleration relative to the inertial world frame $w$; instead, it can only measure \textit{specific force} \cite{savage2000strapdown}, expressed in the IMU body frame (assuming $b$ here), represented as ${^{b}{\bm{f}}_{w b}}$. Thus, from \eqref{eq:sg_trans_kinematics1}, the kinematics of $a$ and $b$ relative to $w$ are: 
    \begin{equation}
    \begin{aligned}
    \label{eq:sg_imu_kinematics}
        {\dot{\mathbf{T}}_{w a}} = {\mathbf{T}_{w a}} {\mathbf{U}_{w a}} , \quad {\dot{\mathbf{T}}_{w b}} = {{\mathbf{T}}_{w b}} {{\mathbf{U}}_{w b}} + {{\mathbf{G}}_{w b}} 
    \end{aligned}
    \end{equation}
where ${\mathbf{U}_{w a}} \! = \! {{\bm{u}}_{w a}^{\wedge}} \! = \! ( {[ {^{a}{\bm{\omega}}_{w a}^{\top}} \quad {^{a}{\bm{a}}_{w a}^{\top}} \quad {\mathbf{0}}^{\top} \quad 1 ]}^{\top} ) ^{\wedge} \! \in \! {{\mathfrak{sg}}(3)}$, ${{\mathbf{U}}_{w b}} \! = \! {{\bm{u}}_{w b}^{\wedge}} \! = \! ( {[ {^{b}{\bm{\omega}}_{w b}^{\top}} \quad {^{b}{\bm{f}}_{w b}^{\top}} \quad {\mathbf{0}}^{\top} \quad 1 ]}^{\top} )^{\wedge} \! \in \! {{\mathfrak{sg}}(3)}$, and ${{\mathbf{G}}_{w b}} \! = \! ( {[ {{\mathbf{0}}^{\top}} \quad {^{w}{\bm{g}}_{w b}^{\top}} \quad {{\mathbf{0}}^{\top}} \quad 0 ]}^{\top} )^{\wedge} \! \in \! {{\mathfrak{sg}}(3)}$. Here, we assume that the input ${{\bm{u}}_{w a}}$ of frame $a$ is known, a common scenario in practical applications, such as in inertial navigation problems with respect to a rotating planet \cite{savage2000strapdown, groves2013principles}. Then the non-inertial spacetime transformation kinematics of the inertial navigation system between two arbitrary frames $a$ and $b$ is as follows: 
    \begin{equation}
    \label{eq:sg_inertial_navigation}
        {\dot{\mathbf{T}}_{a b}} = \left( {\mathbf{W}} - {{\mathbf{S}}_{a b}} \right) {\mathbf{T}_{a b}} + {\mathbf{T}_{a b}} {\mathbf{U}}
    \end{equation}
where ${\mathbf{W}} \! = \! ( { [ - {^{a}{\bm{\omega}}_{w a}^{\top}} \quad {{( {^{a}{\bm{g}}_{w b}} \! - \! {^{a}{\bm{a}}_{w a}} )}^{\top}} \quad {\mathbf{0}}^{\top} \quad -1 ]}^{\top} )^{\wedge}$, ${\mathbf{U}} \! = \! {{\mathbf{U}}_{w b}}$, ${{\mathbf{S}}_{a b}} \! = \! ( {[ {\mathbf{0}}^{\top} \  {\mathbf{0}}^{\top} \  {^{a}{\bm{g}}_{w b}^{\top}} {{t}_{a b}} \  0 ]}^{\top} )^{\wedge}$, and ${{t}_{a b}} \! = \! {{t}_{w b}} \! - \! {{t}_{w a}}$. It can be found from \eqref{eq:sg_inertial_navigation} that the kinematics of the inertial navigation system on ${{\mathrm{SG}}(3)}$ between two \textit{isochronous} non-inertial frames is also group-affine.

It can be observed that the input ${\mathbf{U}}$ in the second term on the right side of \eqref{eq:sg_inertial_navigation} depends solely on IMU. Therefore, the IMU preintegration ${\mathbf{\Upsilon}}$ can be defined on ${{\mathrm{SG}}(3)}$ \cite{barrau2019linear, delama2024equivariant, zhao2025equivariant_non_inertial_workshop}. Note that Galilean frames $a$ and $b$ are not necessarily isochronous. Then, given the integration time ${\Delta t}$, the solution ${{\mathbf{T}}_{a b}}$ can always be factorized into a series of spacetime transformations among these frames through the definitions and the canonical representation in Section \ref{sec:nikt_canonical} \cite{zhao2025equivariant_non_inertial_workshop}: 
    \begin{equation}
    \begin{aligned}
    \label{eq:sg_decomposition}
        {\mathbf{T}_{a b}} = \left( {\mathbf{T}_{a f_b}} {\mathbf{T}_{w_a w_b}^{-1}} \right) {\mathbf{T}_{w_a w_b}} {\mathbf{T}_{f_b b}} = {\mathbf{\Gamma}} {\mathbf{\Phi}} {\mathbf{\Upsilon}} 
    \end{aligned}
    \end{equation}
where $w_a$, $w_b$, and $f_b$ are virtual frames defined with specific physical meanings \cite{zhao2025equivariant_non_inertial_workshop}, and ${\mathbf{\Gamma}} \coloneqq {{\mathbf{T}}_{a f_b}} {{\mathbf{T}}_{w_a w_b}^{-1}}$, ${\mathbf{\Phi}} \coloneqq {{\mathbf{T}}_{w_a w_b}}$, and ${\mathbf{\Upsilon}} \coloneqq {{\mathbf{T}}_{f_b b}}$. By ${\dot{\mathbf{T}}_{w b}}$ in \eqref{eq:sg_imu_kinematics} and ${{\dot{\mathbf{T}}}_{f_b b}}$ above, kinematics of the virtual frame $f_b$ with respect to $w$, ${\dot{\mathbf{T}}_{w f_b}}$, can be directly obtained via ${\dot{\mathbf{T}}_{w f_b}} = \dot{ ( {{\mathbf{T}}_{w b}} {{\mathbf{T}}_{f_b b}^{-1}} )}$, possessing a clear physical meaning of relative spacetime transformations. Consequently, the kinematics of each factor of ${{\mathbf{T}}_{a b}}$ in \eqref{eq:sg_decomposition} can be derived: 
    \begin{equation}
    \begin{aligned}
    \label{eq:sg_components_kinematics}
        {\dot{\mathbf{\Gamma}}} = {\left( {\mathbf{W}} - {{\mathbf{S}}_{a b}} \right)} {\mathbf{\Gamma}} , \quad {\dot{\mathbf{\Phi}}} = {{\mathbf{0}}_{5 \times 5}} , \quad {\dot{\mathbf{\Upsilon}}} = {\mathbf{\Upsilon}} {\mathbf{U}} .
    \end{aligned}
    \end{equation}
The boundary conditions are: ${{\mathbf{\Gamma}}_{0}} = {{\mathbf{I}}_{5}}$, ${{\mathbf{\Phi}}_{0}} = {{\mathbf{T}}_{w_a w_b}}$, and ${{\mathbf{\Upsilon}}_{0}} = {{\mathbf{I}}_{5}}$. Notably, since inertial navigation problems typically are \textit{isochronous}, ${{\mathbf{S}}_{a b}}$ reduces to zero and all kinematics equations in \eqref{eq:sg_components_kinematics} become left or right trivialized forms, which can simplify the integration via vector kinematics \eqref{eq:lie_algebra_vector_ode}. When frame $a$ is also equipped with an IMU, the two-IMU system can be derived from \eqref{eq:sg_inertial_navigation}, \eqref{eq:sg_decomposition}, and \eqref{eq:sg_components_kinematics}. However, the \textit{relative gravitational difference} ${{^{a}}{\delta \bm{g}}_{a b}} \coloneqq {^{a}}{\bm{g}}_{w b} - {^{a}}{\bm{g}}_{w a} \in {{\mathbb{R}}^{3}}$ must be considered in this system, as it indicates the difference in gravitational accelerations at the positions of frames $a$ and $b$.

    \begin{proposition}[Linear Kinematics and Inertial Navigation Systems \cite{zhao2025equivariant_non_inertial_workshop}] 
    \label{prop:linear_inertial_navigation_systems} 
        The kinematics systems \eqref{eq:sg_trans_kinematics2} and inertial navigation systems \eqref{eq:sg_inertial_navigation} on ${{\mathrm{SG}}(3)}$ between two arbitrary non-inertial frames, including all preintegrations in \eqref{eq:sg_decomposition} and \eqref{eq:sg_components_kinematics}, conform to group-affine kinematics. With proper observations, the kinematics systems and inertial navigation systems between two frames constitute linear systems on ${{\mathrm{SG}}(3)}$. 
    \end{proposition}


\section{Experiments}
\label{sec:experiment} 

\subsection{Experiment Design}

\begin{figure}[!t] 
        \centerline{\includegraphics[width=0.28\textwidth]{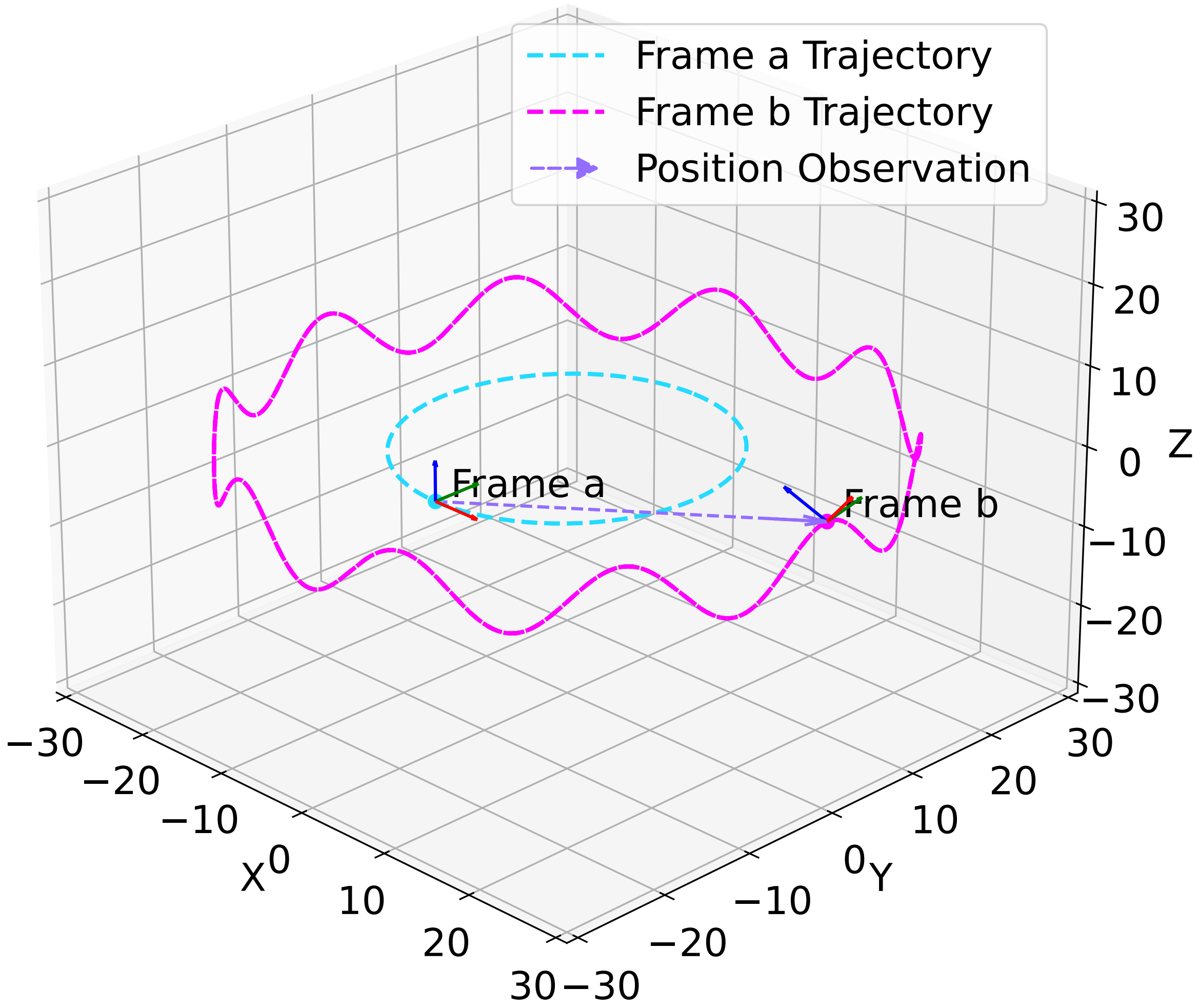}} 
        \caption{Simulation environment. The \textcolor{cyan}{cyan} and \textcolor{magenta}{magenta} dashed curves respectively represent the trajectories of frames $a$ and $b$.}
        \label{fig:simulation_scene}
    \end{figure}

We generate a simulation consisting of two isochronous non-inertial frames, as in Fig.~\ref{fig:simulation_scene}. Assume that the angular velocity ${^{a}{\bm{\omega}}_{w a}}$ and acceleration ${^{a}{\bm{a}}_{w a}}$ of frame $a$ are measurable, and frame $b$ is equipped with a bias-free IMU that outputs angular velocity ${^{b}{\bm{\omega}}_{w b}}$ and specific force ${^{b}{\bm{f}}_{w b}}$ at $200$ Hz. The measurement noises are summarized in Table~\ref{tab:tab_noises}.

    \input{tab/tab_noises}

We consider two different formulations of the relative system. The first is based on the conventional state definition on ${\mathcal{SO}} (3) \times {\mathbb{R}^{3}} \times {\mathbb{R}^{3}}$, while the second adopts the proposed canonical state representation on ${\mathrm{SG}}(3)$. Specifically, the system kinematics of the relative non-inertial system with states defined on ${\mathcal{SO}} (3) \times {\mathbb{R}^{3}} \times {\mathbb{R}^{3}}$ \eqref{eq:direct_manifold} is given by \cite{titterton2004strapdown, zhao2024free-init}:
    \begin{equation}
    \begin{aligned}
    \label{eq:eskf_kinematics}
        {{\dot{\bm{\mathcal{R}}}}_{a b}} &= -{\left[ {^{a}{\bm{\omega}}_{w a}} \right]_{\times}} {{\bm{\mathcal{R}}}_{a b}} + {{\bm{\mathcal{R}}}_{a b}} {\left[ {^{b}{\bm{\omega}}_{w b}} \right]_{\times}} , \\
        {^{a}{\dot{\bm{p}}}_{a b}} &= {^{a}{\bm{v}}_{a b}} , \\
        {^{a}{\dot{\bm{v}}}_{a b}} &= {{\bm{\mathcal{R}}}_{a b}} {^{b}{\bm{f}}_{w b}} + {^{a}\bm{g}_{w b}} - {^{a}{\bm{a}}_{w a}} - {\left[ {^{a}{\bm{\omega}}_{w a}} \right]^{2}_{\times}} {^{a}{\bm{p}}_{a b}} \\
        &\quad \  - 2 {\left[ {^{a}{\bm{\omega}}_{w a}} \right]_{\times}} {^{a}{\bm{v}}_{a b}} - \left[ {^{a}{\dot{\bm{\omega}}}_{w a}} \right]_{\times} {^{a}{\bm{p}}_{a b}} .
    \end{aligned}
    \end{equation}
The relative system evolved on ${\mathrm{SG}}(3)$ can be derived directly from inertial navigation systems in Section~\ref{sec:nikt_imu} and \cite{zhao2025equivariant_non_inertial_workshop}.
    \begin{figure}[!t]
        \centering
        \subfloat[Position RPE results over different integration time intervals.]{%
            \includegraphics[width=0.48\linewidth]{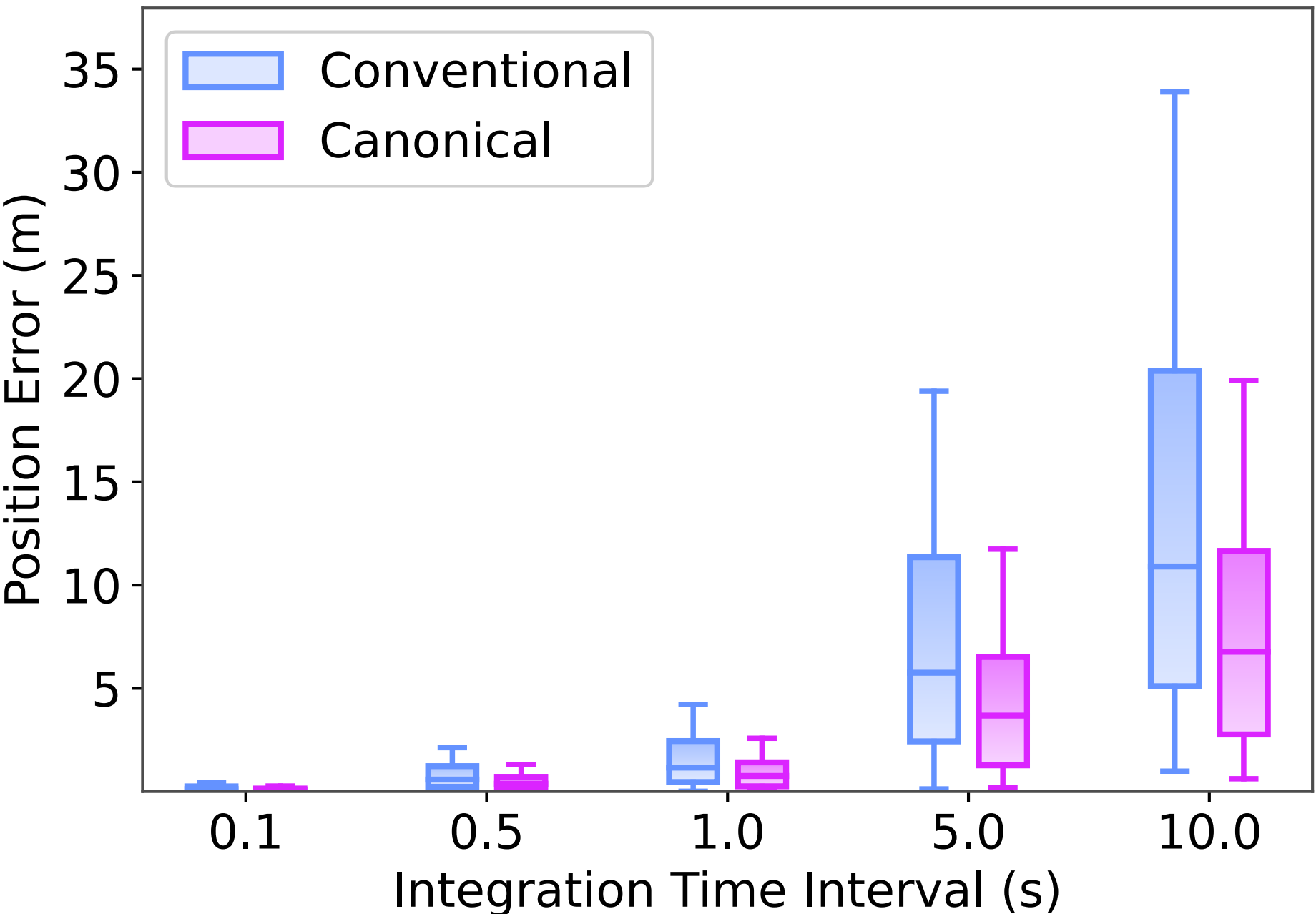}
            \label{fig:rpe_integration}
        }
        \hfill
        \subfloat[ANEES curves for the simulated trajectory.]{%
            \includegraphics[width=0.48\linewidth]{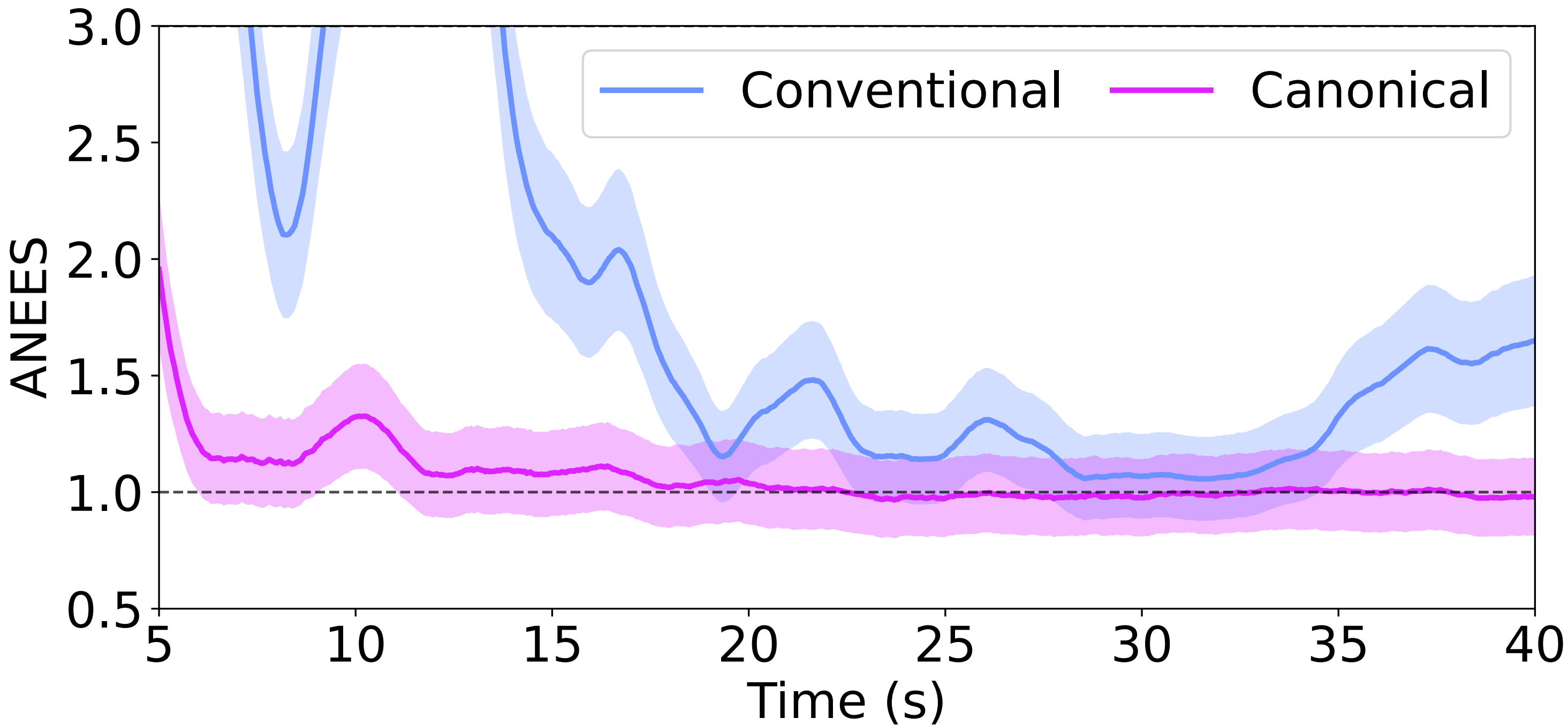}
            \label{fig:anees}
        }
        \caption{Evaluation results of position RPE and ANEES.}
        \label{fig:rpe_and_anees}
    \end{figure}
\subsection{Experiment Analysis}

We first present the Relative Pose Error (RPE) results of the two systems under propagation. From the comparison in Fig.~\ref{fig:rpe_integration}, it can be observed that the canonical state representation significantly reduces drift during the integration process. The improved integration accuracy arises from canonicity on ${\mathrm{SG}}(3)$ and the injected linearity from the symmetry-defined state representation. In comparison, the conventional state defined on ${\mathcal{SO}} (3) \times {\mathbb{R}^{3}} \times {{\mathbb{R}}^{3}}$ induces more nonlinear and coupled terms into the system kinematics, leading to degraded accuracy. In addition, we further compare the Average Normalized Estimation Error Squared (ANEES) \cite{delama2024equivariant} curves of the two systems based on 1000 independent noise realizations, as shown in Fig.~\ref{fig:anees}. For a rigorous comparison, the error-state dimension is restricted to 9, including only navigation states. Due to isochronism and the symmetry of the underlying system, the error state propagation matrix can be considered to be independent of the state estimate, leading to improved consistency during propagation on ${\mathrm{SG}}(3)$. It can be observed that symmetry-intrinsic relative systems based on the canonical state representation exhibit a smaller value. Overall, these results suggest that the observed gains are structural: symmetry-intrinsic structures and the induced equivariant relative inertial navigation systems under Galilean symmetry \cite{zhao2025equivariant_non_inertial_workshop} yield improved linearity, consistency, and accuracy over conventionally formulated relative systems. This also indicates promising potential for practical applications in real-world relative navigation and multi-sensor state estimation.


\section{Conclusion}
\label{sec:conclusion}

This work establishes the {\emph{relative states and relative systems theory (RSRST)}}, a unified and foundational framework for relative comparison between heterogeneous state spaces. Fundamentally, a relative state map is determined, up to reparameterization, by what it cannot distinguish: its compatibility partition of the paired state spaces is the comparison itself, and both symmetries and paired kinematics descend exactly when they respect the compatibility partition. Equivariance transports this compatibility geometry, and canonicity on homogeneous spaces reduces it to the subgroup geometry of stabilizers. Relative states are thus constitutive, rather than auxiliary, system variables. Future work will develop a more complete theory at the systems level of RSRST, structurally characterizing the relative kinematics and relative systems.








\bibliographystyle{IEEEtran}
\bibliography{ref}

\end{document}

%% file: fig/venn_diag_rsm.tex
    \begin{tikzpicture}[x=1cm, y=1cm, line cap=round,
        lbl/.style={font=\scriptsize, inner sep=0.6pt},
        pin/.style={circle, fill=white, draw=#1, line width=0.6pt, inner sep=0pt, minimum size=7.4pt, font=\fontsize{5.6}{5.6}\selectfont\bfseries, text=#1!55!black}]
        \definecolor{spec1}{rgb}{1.000,0.000,1.000}
        \definecolor{spec2}{rgb}{0.857,0.143,1.000}
        \definecolor{spec3}{rgb}{0.714,0.286,1.000}
        \definecolor{spec4}{rgb}{0.571,0.429,1.000}
        \definecolor{spec5}{rgb}{0.429,0.571,1.000}
        \definecolor{spec6}{rgb}{0.286,0.714,1.000}
        \definecolor{spec7}{rgb}{0.143,0.857,1.000}
        \definecolor{spec8}{rgb}{0.000,1.000,1.000}
        \useasboundingbox (-4.34,-2.78) rectangle (4.34,2.78);
        \shade[left color=spec1!4, right color=spec8!6, rounded corners=0.4cm] (-4.34,-2.78) rectangle (4.34,2.78);
        \shade[left color=spec1!70, right color=spec8!90!black, even odd rule, rounded corners=0.4cm] (-4.34,-2.78) rectangle (4.34,2.78) [rounded corners=0.38cm] (-4.32,-2.76) rectangle (4.32,2.76);
        \draw[spec5, line width=0.75pt] (0,0) ellipse (3.38 and 2.70);
        \draw[spec4, line width=0.75pt] (0,0) ellipse (2.82 and 2.26);
        \draw[spec3, line width=0.75pt] (0,0) ellipse (2.26 and 1.81);
        \draw[spec2, line width=0.75pt] (0,0) ellipse (1.70 and 1.36);
        \draw[spec7!75!black, line width=0.8pt] (0,0) ellipse (2.70 and 0.48);
        \draw[spec6!85!black, line width=0.95pt, dash pattern=on 0pt off 1.6pt] (0,0) ellipse (4.22 and 0.88);
        \node[lbl, anchor=north west, text=spec5!55!black] at (-4.14,2.64) {Relative State Maps};
        \node[lbl, text=spec5!60!black] at (0,2.50) {Equivariant};
        \node[lbl, text=spec4!62!black] at (0,2.08) {Invariant};
        \node[lbl, text=spec3!68!black] at (0,1.62) {Canonical};
        \node[lbl, text=spec2!72!black] at (0,1.12) {Bi-Canonical};
        \node[lbl, text=spec7!50!black] at (0,0) {Complete};
        \node[lbl, text=spec6!50!black] at (0,0.66) {Infinitesimally Complete};
        \node[pin=spec2] at (-1.14,0) {1};
        \node[pin=spec3] at (-1.98,0) {2};
        \node[pin=spec3] at (0,-1.58) {3};
        \node[pin=spec7] at (2.45,0) {4};
    \end{tikzpicture}%
    

%% file: tab/tab_noises.tex
    \begin{table}[!t] 
        \caption{Configuration of Measurement Noises} 
        \label{tab:tab_noises} 
        \begin{center} 
            \begin{tabular}{c|c} 
                \toprule 
                Measurement & Discrete Noise Standard Deviation \\
                \midrule
                Angular Velocity ${^{a}{\bm{\omega}}_{w a}}$ & $1.0 \times {{10}^{-3}}$ rad/s \\
                Acceleration ${^{a}{\bm{a}}_{w a}}$ & $1.0 \times {{10}^{-2}}$ m/s\textsuperscript{2} \\
                Angular Velocity ${^{b}{\bm{\omega}}_{w b}}$ & $1.0 \times {{10}^{-2}}$ rad/s \\
                Specific Force ${^{b}{\bm{f}}_{w b}}$ & $1.0 \times {{10}^{-1}}$ m/s\textsuperscript{2} \\
                Relative Position ${\tilde{\bm{\eta}}}$ & $1.0 \times {{10}^{-1}}$ m \\
                \bottomrule 
            \end{tabular}
        \end{center}
    \end{table}